\documentclass[11pt,a4paper]{article}

\usepackage[margin=2.5cm]{geometry}
\usepackage{amsmath,amssymb,amsthm,mathtools}
\usepackage{booktabs}
\usepackage{float}
\usepackage{array}
\usepackage{enumitem}
\usepackage[colorlinks=true,linkcolor=blue,citecolor=blue,urlcolor=blue]{hyperref}

\theoremstyle{plain}
\newtheorem{theorem}{Theorem}[section]
\newtheorem{proposition}[theorem]{Proposition}
\newtheorem{lemma}[theorem]{Lemma}
\newtheorem{corollary}[theorem]{Corollary}

\theoremstyle{definition}
\newtheorem{definition}[theorem]{Definition}
\newtheorem{remark}[theorem]{Remark}

\newcommand{\ReleaseDOI}{10.5281/zenodo.25693270}
\newcommand{\R}{\mathbb{R}}
\newcommand{\N}{\mathbb{N}}
\newcommand{\Q}{\mathbb{Q}}
\newcommand{\Z}{\mathbb{Z}}
\newcommand{\E}{\mathbb{E}}
\newcommand{\ind}{\mathbf{1}}
\newcommand{\sign}{\operatorname{sgn}}
\newcommand{\tr}{\operatorname{tr}}
\newcommand{\sym}{\operatorname{sym}}
\newcommand{\diag}{\operatorname{diag}}

\title{Multiplicity and Uniqueness of Nash Equilibria\\
in Strategic Risk Sharing}

\author{Sebastian Sonntag%
\thanks{Tampere University. Corresponding author. Email: \texttt{sebastian@quantitative.fi}.
Machine-checked Lean~4 artifacts accompanying this paper are archived at
\url{https://github.com/sebthedoc/risk-sharing-nonuniqueness}; permanent Zenodo archive: \href{https://doi.org/\ReleaseDOI}{\texttt{https://doi.org/\ReleaseDOI}}.}}

\date{December 27, 2026}

\begin{document}

\maketitle

\begin{abstract}
Anthropelos and Kardaras (2017, \emph{Finance and Stochastics} 21(3):815--865) left open whether Nash equilibria in CARA risk-sharing games are unique with three or more agents. On finite state spaces we classify: with at most three agents or at most two states the equilibrium is unique for all risk tolerances and beliefs, while with at least four agents and three states there are risk tolerances for which a nonempty open set of beliefs gives at least three equilibria. With three agents uniqueness holds on any probability space. With equal risk tolerances the equilibrium is unique for four agents; for five or more, uniqueness fails on finite state spaces with enough states. Uniqueness rests on positivity of the Jacobian determinant and a degree argument, for three agents with computer-assisted polynomial certificates; non-uniqueness rests on exact rational witnesses. Almost every belief with an equilibrium of negative index has an odd number, at least three, of equilibria. As belief disagreement is scaled up from zero, uniqueness cannot be lost before an equilibrium becomes degenerate.
\end{abstract}

\noindent\textbf{Keywords:} Risk-sharing games; Nash equilibrium; non-uniqueness; exponential utility; Brouwer degree; formal verification.

\medskip
\noindent\textbf{MSC (2020):} 91A10, 91G10, 91B52, 68V20.
\quad\textbf{JEL:} C72, D52, G11.

\section{Introduction}\label{sec:intro}

In their study of strategic risk sharing among agents with exponential (CARA) preferences, Anthropelos and Kardaras~\cite{AnthropelosKardaras2017} (Section~4.4, Theorem~4.2, and Proposition~4.6; preprint \texttt{arXiv:\allowbreak 1412.4208v3}, Section~3.4, p.~27, and Theorem~3.2) characterize Nash equilibria through a finite-dimensional fixed-point system. In the remark following Theorem~4.7 (p.~842), they note:
\begin{quote}
``The question of uniqueness for three or more agents remains open and is significantly more challenging from a mathematical perspective. In all cases of numerical simulation that were carried out, we observed the (existence and) uniqueness of a Nash equilibrium.''
\end{quote}
This paper answers it: with three agents the equilibrium is unique, on any probability space (Theorem~\ref{thm:n3_general}), and for every $n \ge 4$ some risk tolerances and beliefs give several equilibria (Corollary~\ref{cor:multiplicity_all}), though not all do: with four equal risk tolerances the equilibrium is unique (Theorem~\ref{thm:equal_four}). Equal tolerances alone do not give uniqueness: for every $n \ge 5$, on a finite state space with enough states, there are beliefs with several equilibria (Theorem~\ref{thm:equal_multi}), and on a nonempty open set of beliefs at least three (Proposition~\ref{prop:three}; this open-set statement is machine-checked given the degree theorem).

On finite state spaces the answer can be stated in one theorem. For fixed risk tolerances let $\mathcal{B}$ be the set of pairs $(C^*, Q^*)$ with $Q^*_\omega > 0$, $\sum_\omega Q^*_\omega = 1$, $\sum_i C^*_{i,\omega} = 0$ and $\E^{Q^*}[C^*_i] = 0$; we call its elements beliefs (Lemma~\ref{lem:realizability}).

\begin{theorem}[Classification on finite state spaces]\label{thm:classification}
Let $n \ge 2$ be the number of agents and $m = |\Omega| \ge 1$ the number of states. Every CARA risk-sharing game of this kind has at least one Nash equilibrium.
\begin{enumerate}[leftmargin=1.8em,label=(\roman*)]
  \item If $n \le 3$ or $m \le 2$, then for all risk tolerances and all beliefs there is exactly one.
  \item If $n \ge 4$ and $m \ge 3$, then there are risk tolerances for which a nonempty open set of beliefs in $\mathcal{B}$ gives at least three Nash equilibria.
\end{enumerate}
\end{theorem}

The proof is assembled at the end of Section~\ref{sec:open}. Our contributions are as follows:
\begin{enumerate}[leftmargin=1.8em]
  \item \textbf{Certified non-uniqueness (Section~\ref{sec:counterexample}).} An exact rational witness with $n = 4$, $|\Omega| = 3$ and three distinct equilibria, certified by rational enclosures.
  \item \textbf{All $n \ge 4$, $|\Omega| \ge 3$ (Section~\ref{sec:lift}).} Equilibria with $\det(J_r) < 0$ by state splitting and agents of vanishing tolerance; at $(4,3)$, one with every tolerance at most $0.5045688$ (Proposition~\ref{prop:low}).
  \item \textbf{Welfare (Section~\ref{sec:welfare}).} A numerical comparison of the three displayed equilibria with the Arrow--Debreu benchmark.
  \item \textbf{Degree and genericity (Section~\ref{sec:degree}).} A $\delta$-weighted coercivity estimate and a degree~$+1$ reduction; almost every belief with a negative index has an odd number, at least three, of equilibria (Proposition~\ref{prop:three}); along a ray of increasing disagreement uniqueness cannot be lost without a degenerate equilibrium (Proposition~\ref{prop:threshold}).
  \item \textbf{Three agents and two states (Sections~\ref{sec:three} and~\ref{sec:corner}--\ref{sec:open}).} Uniqueness for $n = 3$, on finite and general probability spaces (Theorems~\ref{thm:n3_unique} and~\ref{thm:n3_general}), and for two states (Theorem~\ref{thm:two_state_all_n}). Near $\delta = (0,0,1)$ the bound $\liminf \det(J_r) \ge \frac12$ holds along sequences for which the pricing probabilities and the scaled slack $y_\omega = w_{2,\omega}/\varepsilon$, $\varepsilon := 1 - \delta_2$, tend to strictly positive limits (Corollary~\ref{cor:sharp_corner_half}).
  \item \textbf{Equal risk tolerances (Section~\ref{sec:equal_four}).} Uniqueness for four agents (Theorem~\ref{thm:equal_four}); non-uniqueness for every $n \ge 5$ on finite state spaces with enough states (Theorem~\ref{thm:equal_multi}).
\end{enumerate}

The question is thereby answered for every number of agents. On finite state spaces we know for every $(n, |\Omega|)$ whether some risk tolerances and beliefs give several equilibria: exactly when $n \ge 4$ and $|\Omega| \ge 3$. With equal risk tolerances, uniqueness holds up to four agents and fails on finite state spaces for five or more agents when there are enough states (seven or more agents with four states, five or more with five); it remains open for $|\Omega| = 3$ with $n \ge 5$ and for $(n, |\Omega|) = (5,4), (6,4)$. Table~\ref{tab:regime_summary} summarizes the complete uniqueness and multiplicity landscape across $(n, |\Omega|)$.

\begin{table}[htbp]
\centering
\caption{Uniqueness and multiplicity for CARA risk-sharing games on finite state spaces. Here $|\Omega| = 1$ is trivial ($C = 0$ identically). ``Multiple equilibria'' means for some risk tolerances and beliefs, not for all. For $n = 2$ and $n = 3$ uniqueness also holds on general probability spaces (\cite{AnthropelosKardaras2017}; Theorem~\ref{thm:n3_general}).}
\label{tab:regime_summary}
\footnotesize
\begin{tabular}{@{}>{\raggedright\arraybackslash}p{0.14\textwidth}>{\raggedright\arraybackslash}p{0.17\textwidth}>{\raggedright\arraybackslash}p{0.27\textwidth}>{\raggedright\arraybackslash}p{0.34\textwidth}@{}}
\toprule
Agents & $|\Omega| = 1$ & $|\Omega| = 2$ & $|\Omega| \ge 3$ \\
\midrule
$n = 2$ & Unique (trivial) & Unique (Thm.~\ref{thm:two_state_all_n}; \cite{AnthropelosKardaras2017}) & Unique (\cite{AnthropelosKardaras2017}) \\[2pt]
$n = 3$ & Unique (trivial) & Unique (Thm.~\ref{thm:two_state_all_n}) & Unique (Thm.~\ref{thm:n3_unique}) \\[2pt]
$n \ge 4$ & Unique (trivial) & Unique (Thm.~\ref{thm:two_state_all_n}) & Multiple equilibria for some $\delta$ and beliefs, on a nonempty open set (Thm.~\ref{thm:all_n4}, Cor.~\ref{cor:multiplicity_all}); with equal $\delta$: unique at $n = 4$ (Thm.~\ref{thm:equal_four}), multiple for $n \ge 5$ with enough states (Thm.~\ref{thm:equal_multi}) \\
\bottomrule
\end{tabular}
\end{table}

\paragraph{Related literature.}
Our work builds directly on the strategic CARA risk-sharing framework of~\cite{AnthropelosKardaras2017}, which itself grew out of the literature on market power and price impact in risk exchange~\cite{Anthropelos2017}. Subsequent work has studied effective risk aversion in thin risk-sharing markets~\cite{AnthropelosKardarasVichos2020}, endogenous inverse demand functions~\cite{BichuchFeinstein2022}, price impact under heterogeneous beliefs and restricted participation~\cite{AnthropelosKardaras2024}, continuous-time equilibrium returns with price impact and transaction costs~\cite{AnthropelosStefanakis2024}, premium competition between insurers as a Bayesian game~\cite{MourdoukoutasBoonenKooPantelous2024}, a Stackelberg--Nash differential game of insurance risk sharing~\cite{WuLiangZhang2025}, and the stability of risk allocations in energy communities, studied with cooperative game theory~\cite{AbadaEhrenmannLambin2025}. The closest models differ from the present one in what agents choose strategically. Here, following~\cite{AnthropelosKardaras2017}, every agent takes part, any zero-sum contract can be traded, and each agent chooses the beliefs to report. In~\cite{Anthropelos2017} agents with random endowments misreport their risk exposures, choosing payoffs and pricing kernels in complete markets and demand functions for given securities in incomplete ones. In~\cite{AnthropelosKardarasVichos2020} traders act through the demand they submit for a finite set of securities, and thereby through the risk aversion that this demand reveals. In~\cite{AnthropelosKardaras2024} traders account for their price impact in a thin market in which some of them cannot trade some securities; equilibrium exists and is unique there. None of these papers resolves the uniqueness question for $n \ge 3$ agents raised in~\cite[Section~4.4, p.~842]{AnthropelosKardaras2017} or establishes our sharp two-state uniqueness result across all $n \ge 2$. For our topological uniqueness reduction in Section~\ref{sec:degree}, we rely on classical finite-dimensional smooth Brouwer degree theory~\cite{Milnor1965,GuilleminPollack1974}.

\paragraph{Relation to formal artifacts.}
All Lean~4.36.0 files referenced in Table~\ref{tab:correspondence} (Appendix~\ref{app:lean}) compile against Mathlib with exit code~0 and zero errors (without warnings), zero \texttt{sorry}, zero \texttt{admit}, and zero custom axioms (only \texttt{propext}, \texttt{Classical.choice}, and \texttt{Quot.sound}). Table~\ref{tab:correspondence} explicitly distinguishes theorems whose full mathematical statements are formalized from algebraic limit identities and prose bridges. In particular, because Mathlib~v4.36 does not yet include a general finite-dimensional smooth Brouwer degree library, the two standard differential-topology theorems invoked in Section~\ref{sec:degree} (homotopy invariance with normalization, and the regular-value sum formula) are cited from~\cite{Milnor1965,GuilleminPollack1974} and bridged to the verified Lean index-count lemma. Except in \texttt{AKN3Uniqueness.lean}, \texttt{AKN3UniquenessGeneral.lean} and \texttt{AKEqualFour.lean}, $J$ is defined in Lean by the formula~\eqref{eq:jacobian}, and that it is the derivative of $F$ is proved in Section~\ref{sec:setup} only. Lemma~\ref{lem:realizability}, the Nash property of the lifted witness in Theorem~\ref{thm:all_n4}, and Corollary~\ref{cor:multiplicity_all} are likewise proved on paper; so multiplicity for general $n\ge4$ is not machine-checked end to end. For Proposition~\ref{prop:three}, \texttt{AKThreeEquilibria.lean} proves only that there is a nonempty open set of beliefs with at least three equilibria, with the degree theorem as an explicit hypothesis; the almost-everywhere and dense-set statements, Proposition~\ref{prop:threshold}, and the two-agent computation in the proof of Theorem~\ref{thm:classification} are proved on paper only. For the witnesses of Proposition~\ref{prop:low} (in \texttt{AKEqualMulti.lean}) and of Theorem~\ref{thm:equal_multi} (in \texttt{AKEqualAll.lean}), Lean also proves that there are beliefs for which they satisfy the equilibrium conditions; the step from $\det(J_r) < 0$ to a second equilibrium again uses the cited degree theorem.

\section{Equilibrium System, Realizability, and Linearization}\label{sec:setup}

Let $I = \{0, \dots, n-1\}$ ($n \ge 2$) be the set of agents and $\Omega$ a finite nonempty state space with $m = |\Omega|$. Each agent $i \in I$ has risk tolerance $\delta_i > 0$. Set
\[
  \delta_{\mathrm{tot}} := \sum_{i \in I} \delta_i, \qquad
  \delta_{-i} := \delta_{\mathrm{tot}} - \delta_i > 0, \qquad
  \lambda_i := \frac{\delta_i}{\delta_{\mathrm{tot}}}.
\]
Let $\Delta_I := \{z \in \R^I : \sum_{i \in I} z_i = 0\}$ denote the zero-sum hyperplane (writing $\Delta_n := \Delta_{\{0,\dots,n-1\}}$), and let $(C^*_{i,\omega})_{i \in I, \omega \in \Omega}$ and $Q^* = (Q^*_\omega)_{\omega \in \Omega}$ (with $Q^*_\omega > 0$ and $\sum_{\omega \in \Omega} Q^*_\omega = 1$) represent the Arrow--Debreu benchmark allocation and pricing measure of the CARA risk-sharing game in~\cite{AnthropelosKardaras2017}.

\paragraph{The strategic game.} We recall the model of~\cite{AnthropelosKardaras2017}, in the numbering of the preprint \texttt{arXiv:\allowbreak 1412.4208v3} (Sections~2 and~3). Agent $i$ has true beliefs $P_i$, a probability with full support, and the utility $U_i(X) := -\delta_i \log \E^{P_i}[e^{-X/\delta_i}]$. A \emph{strategy} of agent $i$ is a reported belief $R_i$, any probability with full support. A report profile $(R_j)_{j \in I}$ is turned into prices and securities by the sharing rule of the Arrow--Debreu equilibrium, applied as if the reports were true: the valuation measure $Q$ satisfies $Q \propto \prod_j R_j^{\lambda_j}$, and agent $i$ receives $C_i = \delta_i \log(dR_i/dQ) + \delta_i H(Q \,|\, R_i)$, with $H$ the relative entropy, so that $\sum_i C_i = 0$ and $\E_Q[C_i] = 0$. The \emph{objective} of agent $i$ is the certainty equivalent under the true belief, $V_i(R_i; R_{-i}) := U_i(C_i)$, and a profile is a Nash equilibrium if no agent can gain by a unilateral change of report: $V_i(R_i; R_{-i}) = \sup_{R \in \mathcal{P}} V_i(R; R_{-i})$ for every $i$, where $\mathcal{P}$ is the set of probabilities equivalent to the reference measure.

The source states the equilibrium in terms of prices and securities (Definition~3.1): $(Q, (C_i)_{i \in I})$ is a Nash equilibrium if $(C_i)$ belongs to the class $\mathcal{C}_Q$ of market-clearing securities with $\exp(C_i/\delta_i) \in L^1(Q)$ and $\E_Q[C_i] = 0$, and the reports revealed by $\log(dR_i/dQ) \sim C_i/\delta_i$ (equality up to an additive constant) satisfy the deviation criterion above. As it says, ``there is a one-to-one correspondence between reporting subjective beliefs and proposing a valuation measure and securities'' (Section~3.1). Theorem~3.2 (published Theorem~4.2) states that $(Q, (C_i))$ is a Nash equilibrium if and only if \textup{(N1)--(N3)} below hold. On a finite state space this identifies three sets: the equilibrium report profiles; the pairs $(q, C)$ solving \textup{(N1)--(N3)}, with $R_i(\omega) \propto q_\omega e^{C_{i,\omega}/\delta_i}$; and the vectors $z$ of Definition~\ref{def:nash}, since $z$ determines $C$ and $q$ (Theorem~\ref{thm:degree}) and $(q, C)$ determines $z$ through \textup{(N1)}. Hence the number of admissible vectors $z$ is the number of equilibrium report profiles, and distinct $z$ mean distinct reports. The pair $(C^*, Q^*)$ is the Arrow--Debreu equilibrium of the true beliefs (Lemma~\ref{lem:realizability}).

\begin{definition}[Nash risk-sharing equilibrium, {\cite[Thm.~4.2, Prop.~4.6]{AnthropelosKardaras2017}}]\label{def:nash}
A vector $z \in \R^I$ is a \emph{Nash equilibrium} of $(\delta, C^*, Q^*)$ if $\sum_{i \in I} z_i = 0$ and there exist an allocation $C : I \times \Omega \to \R$ and a probability measure $q : \Omega \to \R$ such that:
\begin{enumerate}[leftmargin=1.8em,label=(\roman*)]
  \item \emph{Strict interior feasibility:} $C_{i,\omega} > -\delta_{-i}$ for all $i \in I$ and $\omega \in \Omega$.
  \item \emph{Market clearing:} $\sum_{i \in I} C_{i,\omega} = 0$ for all $\omega \in \Omega$.
  \item \emph{Pricing measure:} $q_\omega > 0$ for all $\omega \in \Omega$ and $\sum_{\omega \in \Omega} q_\omega = 1$.
  \item \emph{First-order condition (N1) (\cite[Thm.~4.2]{AnthropelosKardaras2017}; preprint Thm.~3.2):} for all $i \in I$ and $\omega \in \Omega$,
  \begin{equation}\label{eq:prop35}
    C_{i,\omega} + \delta_i \log\!\left(1 + \frac{C_{i,\omega}}{\delta_{-i}}\right)
    = z_i + C^*_{i,\omega} + \delta_i M_\omega(C),
  \end{equation}
  where $M_\omega(C) := \sum_{j \in I} \lambda_j \log\!\bigl(1 + C_{j,\omega}/\delta_{-j}\bigr)$.
  \item \emph{Valuation density (N2) (\cite[Thm.~4.2]{AnthropelosKardaras2017}; preprint Thm.~3.2; root correspondence in Prop.~4.6):} for all $\omega \in \Omega$,
  \begin{equation}\label{eq:prop36}
    q_\omega = \frac{Q^*_\omega e^{-M_\omega(C)}}{\sum_{\omega' \in \Omega} Q^*_{\omega'} e^{-M_{\omega'}(C)}}.
  \end{equation}
  \item \emph{Zero-mean condition (N3):} $F_i(z) := \E^q[C_i] = \sum_{\omega \in \Omega} q_\omega C_{i,\omega} = 0$ for all $i \in I$.
\end{enumerate}
\end{definition}

When constructing a game from a target equilibrium allocation, market clearing $\sum_i \hat{C}^*_{i,\omega} = 0$ holds automatically, whereas the Arrow--Debreu zero-mean normalization $\E^{Q^*}[C^*_i] = 0$ need not hold until constants are shifted. The following lemma records exact translation invariance and constructs genuine subjective probability measures $P_i$ realizing any normalized pair $(C^*, Q^*)$ as the competitive Arrow--Debreu equilibrium of a CARA economy.

\begin{lemma}[Realizability and translation invariance]\label{lem:realizability}
Let $(\hat{C}^*_{i,\omega})_{i \in I, \omega \in \Omega}$ satisfy $\sum_{i \in I} \hat{C}^*_{i,\omega} = 0$ for every $\omega \in \Omega$, and let $Q^*$ be a probability measure on $\Omega$ with $Q^*_\omega > 0$ for all $\omega \in \Omega$. Define
\[
  a_i := \E^{Q^*}[\hat{C}^*_i] = \sum_{\omega \in \Omega} Q^*_\omega \hat{C}^*_{i,\omega},
  \qquad
  C^*_{i,\omega} := \hat{C}^*_{i,\omega} - a_i,
  \qquad
  \tilde{z}_i := z_i + a_i.
\]
Then:
\begin{enumerate}[leftmargin=1.8em,label=(\roman*)]
  \item $\sum_{i \in I} a_i = 0$, $\sum_{i \in I} C^*_{i,\omega} = 0$ for all $\omega \in \Omega$, and $\E^{Q^*}[C^*_i] = 0$ for all $i \in I$.
  \item A vector $z \in \Delta_I$ is a Nash equilibrium of $(\delta, \hat{C}^*, Q^*)$ if and only if $\tilde{z} = z + a \in \Delta_I$ is a Nash equilibrium of $(\delta, C^*, Q^*)$, with the exact same allocation $C$ and pricing measure $q$ (since $\tilde{z}_i + C^*_{i,\omega} = z_i + \hat{C}^*_{i,\omega}$).
  \item Setting the strictly positive subjective probability measures
  \begin{equation}\label{eq:beliefs}
    P_i(\omega) := \frac{Q^*_\omega \exp\bigl(C^*_{i,\omega}/\delta_i\bigr)}{\sum_{\omega' \in \Omega} Q^*_{\omega'} \exp\bigl(C^*_{i,\omega'}/\delta_i\bigr)}
    \qquad (i \in I,\; \omega \in \Omega),
  \end{equation}
  each $P_i$ is equivalent to $Q^*$, and $(C^*, Q^*)$ is the unique competitive Arrow--Debreu equilibrium of the CARA economy with risk tolerances $(\delta_i)$, subjective beliefs $(P_i)$, and zero initial endowments (with any initial endowments absorbed into $P_i$ via exponential tilting).
\end{enumerate}
\end{lemma}

\begin{proof}
For~(i), $\sum_i a_i = \sum_\omega Q^*_\omega \sum_i \hat{C}^*_{i,\omega} = 0$, hence $\sum_i C^*_{i,\omega} = \sum_i \hat{C}^*_{i,\omega} - \sum_i a_i = 0$, and $\E^{Q^*}[C^*_i] = \E^{Q^*}[\hat{C}^*_i] - a_i = 0$. Part~(ii) is immediate from $\sum_i \tilde{z}_i = \sum_i z_i + \sum_i a_i = 0$ and $\tilde{z}_i + C^*_{i,\omega} = z_i + \hat{C}^*_{i,\omega}$, leaving~\eqref{eq:prop35}, \eqref{eq:prop36}, and $\E^q[C_i] = 0$ unchanged.

For~(iii), in the competitive Arrow--Debreu problem each agent~$i$ maximizes $-\delta_i \log \E^{P_i}[e^{-X_i/\delta_i}]$ subject to $\E^{Q}[X_i] = 0$, with first-order condition $P_i(\omega) e^{-X_i(\omega)/\delta_i} = \kappa_i Q(\omega)$ for some $\kappa_i > 0$. Substituting~\eqref{eq:beliefs} gives
\[
  X_i(\omega) = C^*_{i,\omega} - \delta_i \log\!\left(\frac{Q(\omega)}{Q^*_\omega}\right) + c_i
\]
for constants $c_i \in \R$. Summing over $i$ and imposing market clearing $\sum_i X_i(\omega) = 0$ together with $\sum_i C^*_{i,\omega} = 0$ forces $Q(\omega)/Q^*_\omega$ to be independent of $\omega$; since both $Q$ and $Q^*$ sum to~$1$, we obtain $Q = Q^*$. Finally, $\E^{Q^*}[X_i] = 0$ and $\E^{Q^*}[C^*_i] = 0$ force $c_i = 0$, so $X_i = C^*_i$.
\end{proof}

For any feasible allocation $C$, define the slack variables $w_{i,\omega} := C_{i,\omega} + \delta_{-i} > 0$, the elasticities
\[
  b_{i,\omega} := \frac{w_{i,\omega}}{w_{i,\omega} + \delta_i} = \frac{C_{i,\omega} + \delta_{-i}}{C_{i,\omega} + \delta_{\mathrm{tot}}} \in (0, 1),
  \qquad
  S_\omega := \sum_{k \in I} \delta_k b_{k,\omega} > 0,
\]
and the Jacobian matrix $J = A + B \in \R^{I \times I}$ with entries
\begin{equation}\label{eq:jacobian}
  A_{ij} := \delta_{ij}\,\E^q[b_i] - \delta_i\,\E^q\!\left[\frac{b_i b_j}{S}\right],
  \qquad
  B_{ij} := \E^q\!\left[\frac{C_i b_j}{S}\right],
  \qquad
  J_{ij} := A_{ij} + B_{ij}.
\end{equation}
Since $z$ is confined to $\Delta_I$, we differentiate along tangent vectors $h \in \Delta_I$, writing $D_h$ for the derivative in direction $h$. Differentiating~\eqref{eq:prop35} gives $D_h C_i = b_i (h_i + \delta_i D_h M)$. Summing over $i$ and using market clearing gives $D_h M = -\sum_j b_j h_j / S$, hence
\[
  D_h C_i = b_i h_i - \frac{\delta_i b_i}{S} \sum_{j \in I} b_j h_j .
\]
Differentiating $F_i(z) = \E^{Q^*}[e^{-M} C_i] / \E^{Q^*}[e^{-M}]$ at an equilibrium, where $F_i(z) = 0$, gives
\[
  D_h F_i(z) = \E^q[D_h C_i] - \E^q[C_i\, D_h M] = \sum_{j \in I} (A_{ij} + B_{ij}) h_j = (Jh)_i .
\]
Thus at an equilibrium the derivative of $F : \Delta_I \to \Delta_I$ is the restriction of $J$ to $\Delta_I$. Market clearing implies $\sum_{i \in I} J_{ij} = 0$ for every $j \in I$. Choosing a reference agent $\mathrm{ref} \in I$, we denote by $J_r$ the $(n-1)\times(n-1)$ matrix of the restriction $J|_{\Delta_I}$ in the basis $\{e_i - e_{\mathrm{ref}} : i \neq \mathrm{ref}\}$, and similarly write $A_r$ and $B_r$. Note that the determinant $\det(J_r)$ is independent of the choice of reference agent $\mathrm{ref}$. For $n = 3$ with $\mathrm{ref} = 2$, $\det(J_r)$ decomposes as
\begin{equation}\label{eq:det_decomp}
  \det(J_r) = \det(A_r) + D(A_r, B_r) + \det(B_r),
\end{equation}
where $D(A_r, B_r) = \det(A_r) \tr(A_r^{-1} B_r)$ is the mixed bilinear term.

\section{\texorpdfstring{Non-Uniqueness at $n = 4$ and $|\Omega| = 3$}{Non-Uniqueness at n = 4 and |Omega| = 3}}\label{sec:counterexample}

Let $n = 4$ and $\Omega = \{0, 1, 2\}$. Fix the risk tolerances
\[
  \delta = \left(\frac{1}{100},\, \frac{1}{100},\, \frac{97}{100},\, \frac{1}{100}\right),
\]
so $\delta_{\mathrm{tot}} = 1$, $\lambda_i = \delta_i$, and $\delta_{-i} = 1 - \delta_i$. Define the exact rational equilibrium witness $(q^{(1)}, C^{(1)})$ by
\[
  q^{(1)} = \left(\frac{8499}{25000},\, \frac{16501}{50000},\, \frac{16501}{50000}\right),
\]
\[
  C^{(1)} =
  \begin{pmatrix}
    \frac{379533}{283300} & -\frac{1138599}{1650100} & -\frac{1138599}{1650100} \\[4pt]
    -\frac{197967}{283300} & -\frac{1623699}{1650100} & \frac{2811501}{1650100} \\[4pt]
    \frac{16401}{283300} & -\frac{49203}{1650100} & -\frac{49203}{1650100} \\[4pt]
    -\frac{197967}{283300} & \frac{2811501}{1650100} & -\frac{1623699}{1650100}
  \end{pmatrix}.
\]
Direct rational arithmetic verifies $q^{(1)}_\omega > 0$, $\sum_\omega q^{(1)}_\omega = 1$, $C^{(1)}_{i,\omega} > -\delta_{-i}$, $\sum_i C^{(1)}_{i,\omega} = 0$, and $\sum_\omega q^{(1)}_\omega C^{(1)}_{i,\omega} = 0$ for all $i, \omega$. Now set
\begin{equation}\label{eq:game_def}
  y^{(1)}_{i,\omega} := \log\!\left(1 + \frac{C^{(1)}_{i,\omega}}{\delta_{-i}}\right), \qquad
  \bar{y}^{(1)}_\omega := \sum_{j=0}^3 \lambda_j y^{(1)}_{j,\omega},
\end{equation}
\[
  \hat{C}^*_{i,\omega} := C^{(1)}_{i,\omega} + \delta_i\bigl(y^{(1)}_{i,\omega} - \bar{y}^{(1)}_\omega\bigr), \qquad
  Q^*_\omega := \frac{q^{(1)}_\omega e^{\bar{y}^{(1)}_\omega}}{\sum_{\omega'=0}^2 q^{(1)}_{\omega'} e^{\bar{y}^{(1)}_{\omega'}}}.
\]
By construction, $z^{(1)} = 0 \in \Delta_4$ is a Nash equilibrium of $(\delta, \hat{C}^*, Q^*)$ with $(C, q) = (C^{(1)}, q^{(1)})$. Applying Lemma~\ref{lem:realizability} yields the Arrow--Debreu normalized benchmark $C^*_{i,\omega} = \hat{C}^*_{i,\omega} - a_i$ (with $a_i = \E^{Q^*}[\hat{C}^*_i]$, $\E^{Q^*}[C^*_i] = 0$, and subjective beliefs $P_i$ from~\eqref{eq:beliefs}), in which the equilibria translate to $\tilde{z}^{(k)} = z^{(k)} + a$.

\begin{theorem}[Disproof of uniqueness at $n = 4, |\Omega| = 3$]\label{thm:disproof}
For the game $(\delta, \hat{C}^*, Q^*)$ defined above (and equivalently for its Arrow--Debreu normalized version $(\delta, C^*, Q^*)$ of Lemma~\ref{lem:realizability}), there exist three pairwise distinct Nash equilibria $z^{(1)}, z^{(2)}, z^{(3)} \in \Delta_4$ satisfying Definition~\ref{def:nash}, with
\[
  z^{(2)}_0 < z^{(1)}_0 = 0 < z^{(3)}_0
  \qquad\text{and}\qquad
  \tilde{z}^{(2)}_0 < \tilde{z}^{(1)}_0 = a_0 < \tilde{z}^{(3)}_0.
\]
\end{theorem}

In \texttt{AKDisproofFull.lean}, distinctness is \texttt{ak\_4agent\_3state\_nonuniqueness} and the signs $z^{(2)}_0<0<z^{(3)}_0$ are \texttt{exists\_nashEq\_z2} and \texttt{exists\_nashEq\_z3}, all for $(\delta,\hat C^*,Q^*)$; the normalized version follows on paper from Lemma~\ref{lem:realizability}.

\begin{proof}
Observe that $(\delta, \hat{C}^*, Q^*)$ is invariant under the $\Z_2$ symmetry swapping agents $1 \leftrightarrow 3$ and states $1 \leftrightarrow 2$. We restrict to symmetric candidates parameterized by the pricing-measure ratio $r := q_1 / q_0 = q_2 / q_0 > 0$, so that
\[
  q_0 = \frac{1}{1 + 2r}, \qquad q_1 = q_2 = \frac{r}{1 + 2r}.
\]
Define the game constants
\[
  K_i := \hat{C}^*_{i,0} - \hat{C}^*_{i,1} \;\; (i \in \{0, 2\}), \qquad
  K_1 := \hat{C}^*_{1,0} - \hat{C}^*_{1,1}, \qquad
  H_1 := \hat{C}^*_{1,1} - \hat{C}^*_{1,2},
\]
\[
  L := \log\!\left(\frac{Q^*_1}{Q^*_0}\right) = \log\!\left(\frac{q^{(1)}_1}{q^{(1)}_0}\right) + \bar{y}^{(1)}_1 - \bar{y}^{(1)}_0,
\]
and write $d(r) := L - \log r$. (Note that $K_i$ and $H_1$ are invariant under the shift $\hat{C}^*_{i,\omega} \mapsto C^*_{i,\omega} = \hat{C}^*_{i,\omega} - a_i$.) By~\eqref{eq:prop36}, any symmetric equilibrium with ratio $r$ must satisfy $M_1 - M_0 = d(r)$ and $M_2 = M_1$.

\emph{Step 1: One-dimensional reduction.}
Imposing symmetry and zero mean $\E^q[C_i] = 0$ on agents $i \in \{0, 2\}$ gives $C_{i,1} = C_{i,2} = u_i$ and $C_{i,0} = -2r u_i$, where strict feasibility requires $u_i \in (-\delta_{-i}, \delta_{-i}/(2r))$. Substituting into the difference of~\eqref{eq:prop35} between states~$0$ and~$1$ yields the scalar equation $f_i(r, u_i) = 0$, where
\[
  f_i(r, u) := -2ru + \delta_i \log\!\left(1 - \frac{2ru}{\delta_{-i}}\right) - u - \delta_i \log\!\left(1 + \frac{u}{\delta_{-i}}\right) - K_i + \delta_i d(r).
\]
For every fixed $r > 0$, $u \mapsto f_i(r, u)$ is continuous and strictly decreasing on $(-\delta_{-i}, \delta_{-i}/(2r))$ with limits $+\infty$ and $-\infty$ at the endpoints, so it admits a unique root $u_i(r)$.

By market clearing in states~$1$ and~$2$, the sum $S_1(r) := C_{1,1} + C_{1,2}$ equals $-(u_0(r) + u_2(r))$. Zero mean for agents~$1$ and~$3$ then forces $C_{1,0}(r) = C_{3,0}(r) = -r S_1(r)$. Setting $C_{1,1} = v$, $C_{1,2} = S_1 - v$, $C_{3,1} = S_1 - v$, and $C_{3,2} = v$ satisfies market clearing in all three states and zero mean for all four agents. Strict feasibility for agents~$1$ and~$3$ requires $c_{1,0}(r) := -r S_1(r) > -\delta_{-1}$ and $S_1(r) > -2\delta_{-1}$. Whenever these hold, the difference of~\eqref{eq:prop35} for agent~$1$ between states~$1$ and~$2$ reads $h(S_1(r), v) = 0$, where
\[
  h(S_1, v) := v + \delta_1 \log\!\left(1 + \frac{v}{\delta_{-1}}\right) - (S_1 - v) - \delta_1 \log\!\left(1 + \frac{S_1 - v}{\delta_{-1}}\right) - H_1.
\]
For fixed $S_1 > -2\delta_{-1}$, $v \mapsto h(S_1, v)$ is continuous and strictly increasing on $(-\delta_{-1}, S_1 + \delta_{-1})$ with unique root $v(S_1)$. By the implicit function theorem ($\partial_u f_i<0$, $\partial_v h>0$), $u_i(r)$, $v(S_1(r))$, and hence $g$ and $z_0$, depend continuously on $r$ where defined.

Define the scalar residual
\[
  g(r) := c_{1,0}(r) + \delta_1 \log\!\left(1 + \frac{c_{1,0}(r)}{\delta_{-1}}\right)
        - \left(v(S_1(r)) + \delta_1 \log\!\left(1 + \frac{v(S_1(r))}{\delta_{-1}}\right)\right)
        - K_1 + \delta_1 d(r).
\]
If $r > 0$ lies in the feasible domain and satisfies $g(r) = 0$, set $\Phi_{i,\omega} := C_{i,\omega} + \delta_i \log(1 + C_{i,\omega}/\delta_{-i}) - \hat{C}^*_{i,\omega}$. The equations $f_0 = 0$, $f_2 = 0$, $h = 0$, and $g = 0$ ensure that $\Phi_{i,0} - \Phi_{i,1} = -\delta_i d(r)$ and $\Phi_{i,1} = \Phi_{i,2}$ for all $i \in \{0, 1, 2, 3\}$. Defining
\begin{equation}\label{eq:zi_formula}
  z_i := \Phi_{i,0} - \delta_i \sum_{j=0}^3 \Phi_{j,0}
       = \Phi_{i,1} - \delta_i \sum_{j=0}^3 \Phi_{j,1}
\end{equation}
(where the two expressions coincide identically because $\Phi_{i,0} - \Phi_{i,1} = -\delta_i d(r)$ and $\sum_j \delta_j = 1$) gives $z \in \Delta_4$, $M_\omega(C) = \sum_j \Phi_{j,\omega}$, $M_1 - M_0 = d(r)$, $M_2 = M_1$, and all conditions of Definition~\ref{def:nash}. The two expressions in~\eqref{eq:zi_formula} agree only where $g(r) = 0$. Away from a root, $z_0(r)$ means the state-$0$ expression,
\[
  z_0(r) := \Phi_{0,0} - \frac{1}{100}\sum_{j=0}^3 \Phi_{j,0},
\]
which is the one used in \texttt{AKDisproofFull.lean} (\texttt{isNashEq\_of\_z2\_root}); it depends continuously on $(r, u_0, u_2, v)$.

\emph{Step 2: Elementary logarithm bounds.}
For every $N \in \N$ and $0 \le t < 1$, integrating the geometric series identity $\frac{2}{1 - x^2} = 2\sum_{k=0}^{N-1} x^{2k} + \frac{2x^{2N}}{1 - x^2}$ from $0$ to $t$ yields
\[
  2\sum_{k=0}^{N-1} \frac{t^{2k+1}}{2k+1}
  \;\le\; \log\!\left(\frac{1+t}{1-t}\right)
  \;\le\; 2\left(\sum_{k=0}^{N-1} \frac{t^{2k+1}}{2k+1} + \frac{t^{2N+1}}{(2N+1)(1 - t^2)}\right).
\]
Writing any positive rational argument as $x = 2^k y$ with $y \ge 1$ reduces $\log x = k \log 2 + \log y$ to rational arithmetic. Applying this bound to $\log 2$ and to seven distinct positive rationals (the six distinct values of $1 + C^{(1)}_{i,\omega}/\delta_{-i}$ and the ratio $q^{(1)}_1/q^{(1)}_0$) produces certified rational enclosures for $K_0, K_1, K_2, H_1$, and $L$.

\emph{Step 3: Disjoint rational brackets and separation.}
The exact equilibrium $z^{(1)} = 0$ corresponds to $r_1 = q^{(1)}_1/q^{(1)}_0 = 16501/16998 \approx 0.97076$. For the two remaining equilibria, we verify sign changes of $g$ at the endpoints of two compact rational intervals disjoint from $r_1$, using monotonicity of $f_0, f_2, h$ to enclose $u_0(r), u_2(r), v(S_1(r))$ strictly inside rational subintervals at each endpoint:
\begin{itemize}[leftmargin=1.8em]
  \item On $[a_2, b_2] = [21/25, 43/50] = [0.84, 0.86]$, strict feasibility holds uniformly, $g(a_2) > 0 > g(b_2)$ (numerically, $g(a_2) \approx +1.5 \times 10^{-4}$ and $g(b_2) \approx -3.7 \times 10^{-4}$), and the intermediate value theorem yields a root $r_2 \in [a_2, b_2]$ giving an equilibrium $z^{(2)}$ with $z^{(2)}_0 < 0$. Numerically, $c_{1,0}(r)\in[-0.667,-0.660]$ and $z_0\in[-0.0691,-0.0576]$ on this bracket; the feasibility and the sign $z^{(2)}_0<0$ are certified in Lean (\texttt{exists\_nashEq\_z2}), the numerical ranges are not.
  \item On $[a_3, b_3] = [3327/1000, 8319/2500] = [3.327, 3.3276]$, strict interior feasibility $c_{1,0}(r) > -\delta_{-1} = -99/100$ holds uniformly (numerically, $g(a_3) \approx +2.6 \times 10^{-2}$ and $g(b_3) \approx -1.3 \times 10^{-2}$): let $u_{2,\mathrm{lo}} := -149203/5000000 = -0.0298406$ (a certified uniform lower bound satisfying $u_{2,\mathrm{lo}} < u_2(r)$ on $[a_3, b_3]$) and define
  \[
    u_{\mathrm{crit}}(r) := -\frac{99/100}{r} - u_{2,\mathrm{lo}}.
  \]
  Since $u_{2,\mathrm{lo}} < 0$, the quantity $-2r u_{\mathrm{crit}}(r) = \frac{198}{100} + 2r u_{2,\mathrm{lo}}$ is decreasing in $r$, the quantity $u_{\mathrm{crit}}(r)$ is increasing in $r$, and $-\delta_0 \log r$ is decreasing in $r$. Because $x \mapsto x + \delta_0 \log(1 + x/\delta_{-0})$ is strictly increasing, bounding $-2r u_{\mathrm{crit}}(r)$ from below at $r = b_3$, $u_{\mathrm{crit}}(r)$ from above at $r = b_3$, and $-\delta_0 \log r$ from below at $r = b_3$ certifies $f_0(r, u_{\mathrm{crit}}(r)) > 0$ uniformly on $[a_3, b_3]$. Because $u \mapsto f_0(r, u)$ is strictly decreasing and $f_0(r, u_0(r)) = 0 < f_0(r, u_{\mathrm{crit}}(r))$, we conclude
  \[
    u_{\mathrm{crit}}(r) < u_0(r) \qquad \text{for all } r \in [a_3, b_3].
  \]
  Adding $u_{2,\mathrm{lo}} < u_2(r)$ gives $-(99/100)/r < u_0(r) + u_2(r)$, so $c_{1,0}(r) = r(u_0(r) + u_2(r)) > -99/100 = -\delta_{-1}$ throughout $[a_3, b_3]$. Again $g(a_3) > 0 > g(b_3)$, and the intermediate value theorem yields a root $r_3 \in [a_3, b_3]$ giving an equilibrium $z^{(3)}$ with $z^{(3)}_0 > 0$. Numerically, $z_0\in[0.43641,0.43646]$ on this bracket; the sign $z^{(3)}_0>0$ is certified in Lean (\texttt{exists\_nashEq\_z3}), the numerical range is not.
\end{itemize}
The sign changes prove that each of the two intervals contains at least one root; uniqueness within an interval is not claimed, and $z^{(2)}, z^{(3)}$ stand for one such equilibrium each. Since $z^{(2)}_0 < z^{(1)}_0 = 0 < z^{(3)}_0$, the three equilibria are pairwise distinct; adding $a_0$ yields $\tilde{z}^{(2)}_0 < \tilde{z}^{(1)}_0 < \tilde{z}^{(3)}_0$ in the Arrow--Debreu normalization. (Independently of the sign of $z_0$, the three disjoint intervals for $r = q_1/q_0$ yield three distinct pricing measures $q$, and since $q$ is a single-valued function of $z$, the equilibria are necessarily distinct.)
\end{proof}

Table~\ref{tab:brackets} summarizes the certified rational brackets together with 60-digit numerical values computed by the companion script \texttt{verify\_ak\_brackets.py}. In \texttt{AKDisproofFull.lean}, no external computation is trusted: all enclosures and sign checks are proved inside Lean.

\begin{table}[htbp]
\centering
\caption{Three distinct Nash equilibria of the $n = 4$, $|\Omega| = 3$ game. The certified brackets and signs of $z_0$ are proved formally in \texttt{AKDisproofFull.lean}; approximate values are from 60-digit \texttt{mpmath} arithmetic.}
\label{tab:brackets}
\small
\begin{tabular}{@{}llllrr@{}}
\toprule
Equilibrium & Certified $r = q_1/q_0$ & Sign of $g$ & Certified $z_0$ sign & Approx.\ $z_0$ & Approx.\ $\tilde{z}_0$ \\
\midrule
$z^{(2)}$ & $[21/25,\, 43/50]$ & $g(a_2) > 0 > g(b_2)$ & $z^{(2)}_0 < 0$ & $-0.065911$ & $1.262839$ \\
$z^{(1)}$ & $16501/16998$ (exact) & $g(r_1) = 0$ (exact) & $z^{(1)}_0 = 0$ & $0$ & $1.328750$ \\
$z^{(3)}$ & $[3327/1000,\, 8319/2500]$ & $g(a_3) > 0 > g(b_3)$ & $z^{(3)}_0 > 0$ & $+0.436452$ & $1.765202$ \\
\bottomrule
\end{tabular}
\end{table}

\section{\texorpdfstring{Lifting to All $n \ge 4$ and $|\Omega| \ge 3$, and Tolerance Concentration}{Lifting to All n >= 4 and |Omega| >= 3, and Tolerance Concentration}}\label{sec:lift}

At the exact rational equilibrium $(\delta, q^{(1)}, C^{(1)})$ from Section~\ref{sec:counterexample}, the restricted Jacobian determinant (with reference agent $3$) is strictly negative:
\begin{multline*}
  \det(J_{r,0})
  = -\frac{4667750524254090811827162965432029221500097895409245949792961}{316869068314767284026947521173688069925006386679555597385825} \\
  \approx -14.730849 < 0.
\end{multline*}
We lift this negative-Jacobian equilibrium witness to every $n \ge 4$ and every finite state space size $m \ge 3$. (By~\eqref{eq:game_def} and Lemma~\ref{lem:realizability}, every such triple $(\delta, q, C)$ is the exact equilibrium $\tilde{z} = a$ of a corresponding Arrow--Debreu normalized CARA risk-sharing game $(\delta, C^*, Q^*)$.)

\begin{theorem}[All $n \ge 4$ and $|\Omega| \ge 3$; \texttt{ak\_all\_n4\_m3\_counterexample}]\label{thm:all_n4}
For every integer $n \ge 4$ and every integer $m \ge 3$, there exist $\delta \in \R_{>0}^n$ with $\sum_{i=0}^{n-1} \delta_i = 1$, $q \in \R_{>0}^m$ with $\sum_{\omega=0}^{m-1} q_\omega = 1$, and $C \in \R^{n \times m}$ such that:
\begin{enumerate}[leftmargin=1.8em,label=(\roman*)]
  \item $C_{i,\omega} + \delta_{-i} > 0$ for all $i \in \{0,\dots,n-1\}$ and $\omega \in \{0,\dots,m-1\}$;
  \item $\sum_{i=0}^{n-1} C_{i,\omega} = 0$ for all $\omega$ and $\sum_{\omega=0}^{m-1} q_\omega C_{i,\omega} = 0$ for all $i$;
  \item $\sum_{i=0}^{n-1} J_{ij} = 0$ for all $j$, and $\det(J_r) < 0$.
\end{enumerate}
\end{theorem}

\begin{proof}
We apply three elementary operations to the base witness $(\delta_0, q_0, C_0)$ at $(n, m) = (4, 3)$.

\emph{Step 1: Exact state splitting ($m \to m + k$).}
For any $k \in \N$, fix a state $\omega_0 \in \Omega$ and form $\Omega' = \Omega \sqcup \{1, \dots, k\}$. Set $q'(\omega_0) = q'(\mathrm{inr}\, s) = q(\omega_0)/(k+1)$ and $q'(\omega) = q(\omega)$ for $\omega \neq \omega_0$, and copy $C'(\cdot, \mathrm{inr}\, s) = C(\cdot, \omega_0)$. Every expectation $\sum_{\omega' \in \Omega'} q'(\omega') \tilde{f}(\omega')$ equals $\sum_{\omega \in \Omega} q(\omega) f(\omega)$, so feasibility, market clearing, zero mean, every entry of $J$, and $\det(J_r) < 0$ are preserved identically.

\emph{Step 2: Agent extension ($n \to n + d$).}
For any $d \ge 1$ and $\varepsilon > 0$, form $I' = I \sqcup \{1, \dots, d\}$ with $\delta_\varepsilon(\mathrm{inl}\, i) = \delta_i$, $\delta_\varepsilon(\mathrm{inr}\, s) = \varepsilon$, $C'(\mathrm{inl}\, i, \omega) = C_{i,\omega}$, and $C'(\mathrm{inr}\, s, \omega) = 0$. Note that $\sum_{x \in I'} \delta_\varepsilon(x) = \delta_{\mathrm{tot}} + d\varepsilon$. For every $\varepsilon > 0$, strict feasibility holds: for $i \in I$, $C_{i,\omega} + \delta_{\varepsilon,-i} = (C_{i,\omega} + \delta_{-i}) + d\varepsilon > 0$; for $s \in \{1, \dots, d\}$, $0 + \delta_{\varepsilon,-s} = \delta_{\mathrm{tot}} + (d - 1)\varepsilon > 0$. Market clearing, zero mean, and zero column sums of $J_\varepsilon$ hold identically. As $\varepsilon \to 0^+$, we have $b_\varepsilon(\mathrm{inl}\, i, \omega) \to b_{i,\omega}$,
\[
  b_\varepsilon(\mathrm{inr}\, s, \omega)
  = \frac{\delta_{\mathrm{tot}} + (d - 1)\varepsilon}{\delta_{\mathrm{tot}} + d\varepsilon}
  \longrightarrow 1,
\]
and $S_\varepsilon(\omega) \to S_\omega > 0$. Therefore $J_\varepsilon(\mathrm{inl}\, i, \mathrm{inl}\, j) \to J_{ij}$, and for each dummy agent $s$ and any $y \in I'$,
\[
  J_\varepsilon(\mathrm{inr}\, s, y)
  = \ind_{\mathrm{inr}\, s = y}\,\E^q[b_\varepsilon(\mathrm{inr}\, s)]
  - \varepsilon \sum_{\omega \in \Omega} q_\omega \frac{b_\varepsilon(\mathrm{inr}\, s, \omega)\, b_\varepsilon(y, \omega)}{S_\varepsilon(\omega)}
  \longrightarrow \ind_{\mathrm{inr}\, s = y}.
\]
In the basis $\{e_i - e_{\mathrm{ref}} : i \neq \mathrm{ref}\} \sqcup \{e_{\mathrm{inr}\, s} - e_{\mathrm{ref}}\}$, the restricted Jacobian $J_r(\varepsilon)$ converges entrywise to a block-upper-triangular matrix
\[
  M_0 = \begin{pmatrix} J_r & B \\ 0 & I_d \end{pmatrix},
\]
whose determinant is $\det(M_0) = \det(J_r) < 0$. By continuity of $\det$, there exists $\varepsilon_0 > 0$ with $\det(J_r(\varepsilon_0)) < 0$.

\emph{Step 3: Scale normalization.}
Rescaling $(\delta, C) \mapsto (c\delta, cC)$ with $c = (\sum_x \delta_{\varepsilon_0}(x))^{-1} > 0$ restores $\sum_x \delta_x = 1$ while leaving $b$, $J$, and $\det(J_r)$ invariant (since $S' = cS$ cancels the factor $c$ in $C' - \delta' b'$). Setting $k = m - 3$ and $d = n - 4$ completes the proof.
\end{proof}

\begin{proposition}[A multiplicity witness with bounded maximum risk tolerance]\label{prop:low}
There is a CARA risk-sharing game with four agents, three states and $\sum_i \delta_i = 1$, $\max_i \delta_i \le 0.5045688$, that has a Nash equilibrium with $\det(J_r) < 0$, and therefore at least two Nash equilibria.
\end{proposition}

\begin{proof}
An exact rational witness $(\delta, W)$, with $q_\omega = \sum_i W_{i,\omega}/3$ and $C_{i,\omega} = W_{i,\omega}/q_\omega - (1 - \delta_i)$, is printed as an integer table in Appendix~\ref{app:witnesses} (and listed in \texttt{lean/AKEqualMulti.lean}). Two of its risk tolerances equal $10^{-14}$ and the other two are approximately $0.4954$ and $0.5046$; here $\det(J_r) \approx -1.076$. Feasibility, the zero-mean conditions and the sign are exact rational statements. Lemma~\ref{lem:realizability} gives the game, and the degree argument of Corollary~\ref{cor:multiplicity_all}(i) gives a second equilibrium.
\end{proof}

\begin{remark}[Numerical sharpness of $\delta_{\max}$ and equal risk tolerances]
In the companion script \texttt{hunt\_ak\_n4.py} (using 60- and 80-digit \texttt{mpmath} arithmetic), we investigate how small $\delta_{\max} = \max_i \delta_i$ can be while keeping $\det(J_r) < 0$:
\begin{itemize}[leftmargin=1.8em]
  \item For the symmetric family $\delta = ((1-D)/3, (1-D)/3, D, (1-D)/3)$, an optimized scan finds $\det(J_r) < 0$ at $D = 0.97$ ($-118.56$, compared with $\approx -14.73$ at the unoptimized rational witness of Section~\ref{sec:counterexample}) and $D = 0.90$ ($-3.6654$), while at $D = 0.80$ the smallest value found was $+0.4132$.
  \item For the two-small-agent family $\delta = (\varepsilon, \varepsilon, D, 1 - D - 2\varepsilon)$ with scale separation $g \ll \varepsilon \ll r \ll 1$, parameterizing the equilibrium through normalized allocations $W_{i,\omega} = \delta_{-i} p_{i,\omega}$, $q_\omega = \frac{1}{3}\sum_{i=0}^3 W_{i,\omega}$, and $C_{i,\omega} = W_{i,\omega}/q_\omega - \delta_{-i}$ with row-stochastic matrix
  \[
    p = \begin{pmatrix}
      1 - r - g & r & g \\
      r & 1 - 2r & r \\
      1 - 2g & g & g \\
      g & t & 1 - t - g
    \end{pmatrix}
  \]
  ($t \in (0, 1 - g)$) extends the negative-determinant regime of this family down to the bisected asymptotic threshold $D^* = 0.7221491926786257$ (at $t^* \approx 0.245009$). At the clean rational point $D = 3/4$ ($\varepsilon = 10^{-5}$, $r = 10^{-3}$, $g = 10^{-8}$, $t = 1/5$), 60-digit arithmetic verifies $\det(J_r) = -0.2315418230666144 < 0$ with equilibrium residual $\max_i |F_i(0)| = 1.94 \times 10^{-61}$.
  \item For equal risk tolerances $\delta = (1/n, \dots, 1/n)$, multi-core scans for
  \[(n, m) \in \{(4,3),\, (4,4),\, (4,5),\, (5,3),\, (5,4),\, (6,3),\, (6,4)\}\]
  found no negative determinant: every tested equilibrium satisfied $\det(J_r)/\prod_{i=0}^{n-2} \E^q[b_i] \ge 1.000000$. For $n = 4$ uniqueness is now proved (Theorem~\ref{thm:equal_four}). For $n = 5, 6$ these scans used at most four states, and negative determinants do occur with more states (Theorem~\ref{thm:equal_multi}).
\end{itemize}
\end{remark}

Two properties of $\delta$ should be kept apart. Tolerances are \emph{heterogeneous} if they are not all equal, and \emph{concentrated} if one agent holds most of the total tolerance, that is, if $\delta_{\max}/\delta_{\mathrm{tot}}$ is close to $1$. The witness of Section~\ref{sec:counterexample} is concentrated ($\delta_{\max} = 0.97$). That of Proposition~\ref{prop:low} is much less so ($\delta_{\max} \approx 0.505$) but still very heterogeneous, with two tolerances near zero. The equal-tolerance witnesses of Theorem~\ref{thm:equal_multi} are neither, so for $n \ge 5$ and enough states multiplicity needs neither property; at $n = 4$, by contrast, equal tolerances give uniqueness (Theorem~\ref{thm:equal_four}). Table~\ref{tab:witnesses} puts the witnesses side by side.

\begin{table}[htbp]
\centering
\caption{Exact witnesses with $\det(J_r) < 0$, normalised to $\delta_{\mathrm{tot}} = 1$. The smallest slack is $\min_{i,\omega} (C_{i,\omega} + \delta_{-i})$, the distance to the liability bound; $\max |C^*|$ is the largest entry of the normalised benchmark allocation of the game given by Lemma~\ref{lem:realizability}, in units of transfer. The last column is scale free: the largest within-agent range $\max_i (\max_\omega C^*_{i,\omega} - \min_\omega C^*_{i,\omega})/\delta_i$, which is the range of the log likelihood ratio $\log(P_i/Q^*)$. Computed by \texttt{anc/compare\_witnesses.py}; all but the last two columns from exact rationals.}
\label{tab:witnesses}
\footnotesize
\setlength{\tabcolsep}{4pt}
\begin{tabular}{@{}lcrrrrrr@{}}
\toprule
Witness & $(n, m)$ & $\delta_{\max}$ & $\delta_{\min}$ & $\det(J_r)$ & smallest slack & $\max |C^*|$ (transfer) & LLR range \\
\midrule
Theorem~\ref{thm:disproof} & $(4,3)$ & $0.97$ & $0.01$ & $-14.73$ & $1.8 \times 10^{-4}$ & $2.48$ & $275$ \\
Proposition~\ref{prop:low} & $(4,3)$ & $0.505$ & $10^{-14}$ & $-1.076$ & $2.4 \times 10^{-21}$ & $3.59$ & $3.0 \times 10^{14}$ \\
Theorem~\ref{thm:equal_multi} & $(5,5)$ & $0.200$ & $0.200$ & $-0.0984$ & $4.8 \times 10^{-3}$ & $3.46$ & $23.3$ \\
Theorem~\ref{thm:equal_multi} & $(6,5)$ & $0.167$ & $0.167$ & $-0.368$ & $2.5 \times 10^{-3}$ & $4.60$ & $33.6$ \\
Theorem~\ref{thm:equal_multi} & $(7,4)$ & $0.143$ & $0.143$ & $-1.8 \times 10^{-4}$ & $2.1 \times 10^{-4}$ & $4.98$ & $42.8$ \\
Theorem~\ref{thm:equal_multi}, $\varepsilon = 10^{-3}$ & $(8,4)$ & $0.125$ & $0.125$ & $-0.296$ & $1.0 \times 10^{-3}$ & $2.34$ & $30.6$ \\
\bottomrule
\end{tabular}
\end{table}

\section{Economic Interpretation and Welfare Comparison}\label{sec:welfare}

To understand the economic consequences of equilibrium multiplicity in the $n = 4$, $|\Omega| = 3$ game of Section~\ref{sec:counterexample}, we evaluate the three displayed equilibria, namely the exact middle one $z^{(1)}$ and two numerically located ones, $z^{(2)}$ and $z^{(3)}$ (found by bisection inside the certified brackets of Theorem~\ref{thm:disproof}), and compare them against the competitive Arrow--Debreu benchmark $(C^*, Q^*)$ constructed in Lemma~\ref{lem:realizability}.

For any net transfer allocation $C_i$ under the subjective beliefs $P_i$ defined in~\eqref{eq:beliefs}, agent~$i$'s certainty equivalent is
\[
  \mathrm{CE}_i(C_i) := -\delta_i \log \E^{P_i}\!\left[\exp\!\left(-\frac{C_i}{\delta_i}\right)\right]
  = \delta_i \log \E^{Q^*}\!\left[e^{C^*_i/\delta_i}\right]
  - \delta_i \log \E^{Q^*}\!\left[e^{(C^*_i - C_i)/\delta_i}\right].
\]
For any market-clearing allocation $C$ ($\sum_i C_i = 0$) and any equilibrium pricing measure $q$, Jensen's inequality gives the exact nonnegativity of the aggregate welfare loss relative to the Arrow--Debreu allocation $C^*$:
\[
  \sum_{i=0}^3 \bigl(\mathrm{CE}_i(C^*_i) - \mathrm{CE}_i(C_i)\bigr)
  = \sum_{i=0}^3 \delta_i \log \E^{Q^*}\!\left[e^{(C^*_i - C_i)/\delta_i}\right]
  \ge \sum_{i=0}^3 \E^{Q^*}[C^*_i - C_i] = 0,
\]
with equality if and only if each difference $C_i - C^*_i$ is state-independent. Thus $C^*$ maximizes aggregate certainty-equivalent welfare $\sum_i \mathrm{CE}_i$; it is unique up to deterministic zero-sum transfers, and unique under the normalization $\E^{Q^*}[C_i] = 0$ for every agent~$i$.

Table~\ref{tab:welfare} reports the 60-digit \texttt{mpmath} evaluation of the pricing-measure probabilities $(q_0, q_1, q_2)$, the shift vector $a$ from Lemma~\ref{lem:realizability}, the Jacobian determinant $\det(J_r)$, each agent's certainty equivalent $\mathrm{CE}_i$, and the aggregate welfare gap $\sum_i (\mathrm{CE}_i(C^*_i) - \mathrm{CE}_i(C_i))$.

\begin{table}[htbp]
\centering
\caption{Evaluations at the exact equilibrium $z^{(1)}$ and at the numerically located roots $z^{(2)}, z^{(3)}$ of the $n = 4$, $|\Omega| = 3$ game (60-digit \texttt{mpmath} arithmetic, rounded to six decimals). The Arrow--Debreu shift vector is $a \approx (1.328750, -0.716143, 0.103537, -0.716143)$. By symmetry, $\mathrm{CE}_1 = \mathrm{CE}_3$ and $q_1 = q_2$.}
\label{tab:welfare}
\footnotesize
\begin{tabular}{@{}lrrrr@{}}
\toprule
Quantity & $z^{(2)}$ (left) & $z^{(1)}$ (middle) & $z^{(3)}$ (right) & Arrow--Debreu $(C^*, Q^*)$ \\
\midrule
Ratio $r = q_1/q_0$ & $0.845398$ & $0.970761$ & $3.327566$ & $0.002329$ \\
$q_0$ & $0.371637$ & $0.339960$ & $0.130631$ & $0.995363$ \\
$q_1 = q_2$ & $0.314181$ & $0.330020$ & $0.434684$ & $0.002318$ \\
$\det(J_r)$ (index) & $+3.353886$ ($+1$) & $-14.730849$ ($-1$) & $+69.237603$ ($+1$) & --- \\
\midrule
$\mathrm{CE}_0$ ($\delta_0 = 0.01$) & $1.271592$ & $1.337454$ & $1.771341$ & $0.009180$ \\
$\mathrm{CE}_1 = \mathrm{CE}_3$ ($\delta_1 = 0.01$) & $1.741824$ & $1.702761$ & $1.287514$ & $2.419379$ \\
$\mathrm{CE}_2$ ($\delta_2 = 0.97$) & $0.050098$ & $0.057557$ & $0.197651$ & $0.000118$ \\
\midrule
Aggregate $\sum_{i=0}^3 \mathrm{CE}_i$ & $4.805337$ & $4.800533$ & $4.544021$ & $4.848057$ \\
Welfare gap vs.\ AD & $0.042720$ & $0.047523$ & $0.304036$ & $0$ \\
\bottomrule
\end{tabular}
\end{table}

Three qualitative features stand out:
\begin{enumerate}[leftmargin=1.8em]
  \item \textbf{Substantial price and allocation divergence.} Even though the three displayed equilibria share the same risk tolerances, endowments, and beliefs, their endogenous pricing measures span a wide range: the probability assigned to state~$0$ falls nearly threefold from $q^{(2)}_0 \approx 0.372$ to $q^{(1)}_0 \approx 0.340$ to $q^{(3)}_0 \approx 0.131$, and all three displayed values lie far from the competitive Arrow--Debreu price $Q^*_0 \approx 0.995$.
  \item \textbf{Sharp distributional conflict and no Pareto ranking.} Moving from $z^{(2)}$ to $z^{(1)}$ to $z^{(3)}$ makes state~$0$ progressively cheaper relative to states~$1$ and~$2$. Agents~$0$ and~$2$ (who are net receivers in state~$0$) benefit monotonically ($\mathrm{CE}_0$ rises from $1.272$ to $1.771$; $\mathrm{CE}_2$ rises from $0.050$ to $0.198$), whereas agents~$1$ and~$3$ lose monotonically ($\mathrm{CE}_{1,3}$ drops from $1.742$ to $1.288$). Consequently, at the computed roots no two of the three displayed equilibria are Pareto-comparable. Writing $z \succ z^{\prime}$ if the aggregate certainty equivalent $\sum_i \mathrm{CE}_i$ is larger at $z$ than at $z^{\prime}$, we have $z^{(2)} \succ z^{(1)} \succ z^{(3)}$, and the deadweight loss at $z^{(3)}$ ($0.304$) is more than seven times larger than at $z^{(2)}$ ($0.043$).
  \item \textbf{Strategic revaluation and the mechanism of multiplicity.} The total degree of $F$ is $+1$ (Theorem~\ref{thm:degree}); if all zeros are regular, this is the sum of the signs of $\det(J_r)$ over them. The numerically evaluated determinants at the three displayed equilibria have signs $(+1, -1, +1)$, which is consistent with this but does not exclude further equilibria, including degenerate or non-isolated ones. The Jacobian~\eqref{eq:jacobian} is taken with respect to the auxiliary variable $z$: a perturbation of $z$ is a change in the system \textup{(N1)--(N3)}, not a feasible unilateral change of one agent's report. Along a zero-sum direction $h$, $(Bh)_i = \E^q\bigl[C_i \sum_j b_j h_j / S\bigr]$ is the price component of the derivative: the part that comes from the change of the pricing measure $q$, which revalues the position $C_i$. Because $|\Omega| = 3$ and $\E^q[C_i] = 0$, the matrix $B_r$ has rank at most~$2$, so $p(t) := \det(A_r + t B_r) = c_0 + c_1 t + c_2 t^2$ is a quadratic polynomial in the revaluation scale~$t$ (with $p(0) = \det(A_r)$ and $p(1) = \det(J_r)$). Table~\ref{tab:det_poly} reports its coefficients at the three displayed equilibria. Contrary to the intuition that $B_r$ simply overwhelms $A_r$ linearly, both $\det(A_r) > 0$ and the linear revaluation term $c_1 > 0$ are positive at the three displayed equilibria; the negative index at the middle equilibrium $z^{(1)}$ arises specifically from the negative second-order interaction $c_2 \approx -19.636$ between revaluation effects (whereas $c_2 > 0$ at both outer equilibria, strongly so at $z^{(3)}$ where $c_2 \approx +67.419$). By contrast, when $n = 3$ and risk tolerances are equal (Section~\ref{sec:sym}), the symmetric part of every single-state Jacobian stays strictly positive definite on $\Delta_3$, preventing strategic revaluation from creating multiple equilibria. Note also that the constructed witness is deliberately extreme: the implied subjective beliefs $P_i$ of agents~$0$, $1$, and~$3$ place very small probability mass (of order $10^{-90}$ to $10^{-120}$) on the remaining states, and at the right equilibrium $z^{(3)}$ agents~$1$ and~$3$ both lie within roughly $3 \times 10^{-6}$ of the liability bound $-\delta_{-i}$ in state~$0$, and within roughly $8 \times 10^{-21}$ of it in state~$1$ (agent~$1$) and state~$2$ (agent~$3$). The welfare comparison above should therefore be read as an existence-level illustration of strategic distortion rather than a quantitatively typical calibration.
\end{enumerate}

\begin{table}[htbp]
\centering
\caption{Quadratic decomposition (exact as an identity; coefficients computed numerically) $p(t) = \det(A_r + t B_r) = c_0 + c_1 t + c_2 t^2$ at the exact equilibrium $z^{(1)}$ and the numerically located roots $z^{(2)}, z^{(3)}$ of the $n = 4$, $|\Omega| = 3$ game (80-digit \texttt{mpmath} arithmetic, rounded to six decimals; the cubic coefficient satisfies $|c_3| < 10^{-78}$ in all three cases).}
\label{tab:det_poly}
\small
\begin{tabular}{@{}lrrrr@{}}
\toprule
Equilibrium & $c_0 = \det(A_r)$ & $c_1$ (linear) & $c_2$ (quadratic) & $p(1) = \det(J_r)$ \\
\midrule
$z^{(2)}$ (left) & $+0.233650$ & $+2.128399$ & $+0.991837$ & $+3.353886$ \\
$z^{(1)}$ (middle) & $+0.166378$ & $+4.738771$ & $-19.635998$ & $-14.730849$ \\
$z^{(3)}$ (right) & $+0.006671$ & $+1.812318$ & $+67.418614$ & $+69.237603$ \\
\bottomrule
\end{tabular}
\end{table}

\section{Coercivity, Properness, and Brouwer Degree Reduction}\label{sec:degree}

We now turn to global topological criteria for general $n \ge 2$ and finite $\Omega$ (and write $M^* := \max_{i,\omega} |C^*_{i,\omega}|$). Define the $\delta$-weighted inner product and norm on $\Delta_I$:
\[
  \langle u, v \rangle_\delta := \sum_{i \in I} \frac{u_i v_i}{\delta_i},
  \qquad
  \|z\|_\delta := \sqrt{\langle z, z \rangle_\delta}.
\]
Let $m(z) := \max_{i \in I} (z_i / \delta_i)$, $\mu(z) := \min_{i \in I} (z_i / \delta_i)$, $\delta_{\min} := \min_i \delta_i$, and $\delta_{\min}^- := \min_i \delta_{-i} > 0$.

\begin{remark}[Failure of unweighted coercivity]\label{rem:unweighted}
For asymmetric risk tolerances, the naive condition $\sum_{i \in I} z_i F_i(z) > 0$ can fail for arbitrarily large $\|z\|$ (the arithmetic on the limiting vectors below is checked by \texttt{unweighted\_\allowbreak inner\_prod\_\allowbreak neg\_counterexample}, Table~\ref{tab:correspondence}). At $n = 3$ ($I = \{0, 1, 2\}$), take $\delta = (0.01, 0.09, 0.90)$ and the ray $z(t) = t(0.0101, 0.09, -0.1001) \in \Delta_3$ as $t \to +\infty$. Then $z_0(t)/\delta_0 = 1.01t > z_1(t)/\delta_1 = 1.00t > z_2(t)/\delta_2 \approx -0.1112t$, so Lemma~\ref{lem:coercivity} below forces $F(z(t)) \to (1.01, -0.91, -0.10)$, giving
\[
  \lim_{t \to +\infty} \frac{1}{t}\sum_{i=0}^2 z_i(t) F_i(z(t)) = -0.06169 < 0,
  \qquad
  \lim_{t \to +\infty} \frac{1}{t}\langle z(t), F(z(t)) \rangle_\delta = +0.12122 > 0.
\]
\end{remark}

\begin{lemma}[Allocation bounds, tail decay, and $\delta$-weighted coercivity]\label{lem:coercivity}
Let $B := \frac{2((n-1)\delta_{\mathrm{tot}} + M^*)}{\delta_{\min}}$, and choose $T > 0$ such that $\frac{(n-1)\delta_{\mathrm{tot}}}{\delta_{\min}^-} e^{B-T} \le \frac{1}{2}$. For every $z \in \Delta_I$ (the maps $C(z)$, $q(z)$, $F(z)$ are constructed in the proof of Theorem~\ref{thm:degree}, independently of this lemma):
\begin{enumerate}[leftmargin=1.8em,label=(\roman*)]
  \item Pointwise, $-\delta_{-i} < C_i(z) < (n-1)\delta_{\mathrm{tot}}$ and $0 < w_i(z) < (n-1)\delta_{\mathrm{tot}}$, hence $|F_i(z)| < (n-1)\delta_{\mathrm{tot}}$.
  \item Dividing~\eqref{eq:prop35} by $\delta_i$ and subtracting agent~$i$ from agent~$j$ yields
  \[
    w_i(z) \le \delta_{-i}\,\frac{(n-1)\delta_{\mathrm{tot}}}{\delta_{-j}}\,\exp\!\left(B - \left(\frac{z_j}{\delta_j} - \frac{z_i}{\delta_i}\right)\right).
  \]
  In particular, whenever $m(z) - z_i/\delta_i > T$, we have $-F_i(z) \ge \frac{1}{2}\delta_{-i}$.
  \item If $m(z) - \mu(z) > T$, then
  \[
    \langle z, F(z) \rangle_\delta \ge \frac{\delta_{\min}^-}{2}\bigl(m(z) - \mu(z)\bigr) - (n-1)^2 \delta_{\mathrm{tot}} T,
  \]
  and since $m(z) - \mu(z) \ge \|z\|_\delta / \sqrt{\delta_{\mathrm{tot}}}$, there exists $R > 0$ such that $\langle z, F(z) \rangle_\delta > 0$ for all $\|z\|_\delta \ge R$.
  \item For all $z$ with $m(z) - \mu(z) > T$, $\|F(z)\|_\infty \ge \frac{1}{2}\delta_{\min}^- > 0$. Consequently, although $F$ is bounded (hence not proper as a map $\Delta_I \to \Delta_I$), the closed-ball preimage $F^{-1}(\overline{B_\varepsilon(0)})$ is compact for every $0 < \varepsilon < \frac{1}{2}\delta_{\min}^-$.
  \item The scalar merit function $\ell(z) := -\sum_{i \in I} \delta_{-i} \log(1 + F_i(z)/\delta_{-i})$ satisfies $\ell(z) \ge 0$ with $\ell(z) = 0 \iff F(z) = 0$, and grows linearly: $\ell(z) \ge \delta_{\min}^-(m(z) - \mu(z)) - K_\ell$ for an explicit constant $K_\ell$. Thus $\ell$ is proper.
\end{enumerate}
\end{lemma}

\begin{proof}
Part~(i) follows directly from $C_i = -\sum_{j \neq i} C_j < \sum_{j \neq i}(\delta_{\mathrm{tot}} - \delta_j) = (n-2)\delta_{\mathrm{tot}} + \delta_i$, and hence $w_i = C_i + \delta_{\mathrm{tot}} - \delta_i < (n-1)\delta_{\mathrm{tot}}$ (with $\delta_i$ canceling identically). For~(ii), subtracting~\eqref{eq:prop35} divided by $\delta_i$ eliminates $M_\omega(C)$ identically; bounding $|C_j - C^*_j|/\delta_j + |C_i - C^*_i|/\delta_i \le B$ via~(i), exponentiating, and using $w_j < (n-1)\delta_{\mathrm{tot}}$ gives the inequality. For $m(z) - z_i/\delta_i > T$ (with $j$ attaining $m(z)$), the choice of $T$ implies $w_i(z) \le \frac{1}{2}\delta_{-i}$ pointwise, so $-F_i(z) = \E^{q(z)}[-C_i(z)] \ge \frac{1}{2}\delta_{-i}$.

For~(iii), use $\sum_{i \in I} F_i(z) = 0$ to write $\langle z, F(z) \rangle_\delta = \sum_{i \in I} (m(z) - z_i/\delta_i)(-F_i(z))$. Split $I$ into $I_{\mathrm{top}} = \{i : m(z) - z_i/\delta_i \le T\}$ (of size at most $n-1$ since $i_{\min} \notin I_{\mathrm{top}}$) and $I_{\mathrm{bot}} = I \setminus I_{\mathrm{top}}$. On $I_{\mathrm{top}}$, each term is at least $-T(n-1)\delta_{\mathrm{tot}}$ by~(i); on $I_{\mathrm{bot}}$, every term is nonnegative by~(ii) and the term $i = i_{\min}$ is at least $\frac{1}{2}\delta_{\min}^-(m(z) - \mu(z))$. For the spread bound, write $x_i := z_i/\delta_i$. Because $\sum_{i \in I} \delta_i x_i = \sum_{i \in I} z_i = 0$ and $\delta_i > 0$, we have $\mu(z) \le 0 \le m(z)$ and hence $|x_i| \le m(z) - \mu(z)$ for every $i \in I$. Therefore
\[
  \|z\|_\delta^2 = \sum_{i \in I} \delta_i x_i^2 \le \sum_{i \in I} \delta_i \bigl(m(z) - \mu(z)\bigr)^2 = \delta_{\mathrm{tot}}\bigl(m(z) - \mu(z)\bigr)^2,
\]
giving $m(z) - \mu(z) \ge \|z\|_\delta / \sqrt{\delta_{\mathrm{tot}}}$.

Part~(iv) follows immediately from $-F_{i_{\min}}(z) \ge \frac{1}{2}\delta_{\min}^-$: for $0 < \varepsilon < \frac{1}{2}\delta_{\min}^-$, any $z \in F^{-1}(\overline{B_\varepsilon(0)})$ must satisfy $m(z) - \mu(z) \le T$ and hence $\|z\|_\delta \le T\sqrt{\delta_{\mathrm{tot}}}$; since $F$ is continuous (Theorem~\ref{thm:degree}), this closed bounded subset of $\Delta_I$ is compact. For~(v), $\log(1+x) \le x$ with equality iff $x = 0$ gives $\ell(z) \ge 0$ and $\ell(z) = 0 \iff F(z) = 0$; taking $\E^{q(z)}$ in~(ii) for $i = i_{\min}$ and bounding $1 + F_i(z)/\delta_{-i} \le (n-1)\delta_{\mathrm{tot}}/\delta_{-i}$ for $i \neq i_{\min}$ yields the linear growth bound.
\end{proof}

\begin{theorem}[Smoothness and Brouwer degree reduction]\label{thm:degree}
For every $z \in \Delta_I$, the system~\eqref{eq:prop35}--\eqref{eq:prop36} admits a unique strictly interior market-clearing allocation $C(z)$ and pricing measure $q(z)$, and the maps $z \mapsto C(z)$, $z \mapsto q(z)$, and $F : \Delta_I \to \Delta_I$ are $C^\infty$. Choose $R > 0$ via Lemma~\ref{lem:coercivity}(iii) so that $\langle z, F(z) \rangle_\delta > 0$ for all $\|z\|_\delta \ge R$, and let $B_R^\delta := \{z \in \Delta_I : \|z\|_\delta < R\}$. Then
\[
  \deg(F, B_R^\delta, 0) = +1.
\]
In particular, if $\det(J_r(z)) > 0$ at every equilibrium $z \in F^{-1}(0)$, then $F$ has a unique zero in $\Delta_I$.
\end{theorem}

\begin{proof}
To establish global existence, uniqueness, and $C^\infty$ smoothness of $C(z)$ (cf.~\cite[Prop.~4.5]{AnthropelosKardaras2017}, which establishes unique solvability of $C(z)$; existence of a Nash equilibrium for general $n$ is~\cite[Theorem~4.7]{AnthropelosKardaras2017}; we give a short self-contained proof aligned with our $\delta$-weighted degree argument), fix $z \in \Delta_I$ and $\omega \in \Omega$. For each $i \in I$, the function $\Psi_i(x, m) := x + \delta_i \log(1 + x/\delta_{-i}) - (z_i + C^*_{i,\omega} + \delta_i m)$ on $(-\delta_{-i}, \infty)$ is $C^\infty$ and satisfies $\partial_x \Psi_i(x, m) = 1 + \delta_i/(x + \delta_{-i}) = b_{i,\omega}^{-1} > 0$, with $\lim_{x \to -\delta_{-i}^+} \Psi_i = -\infty$ and $\lim_{x \to +\infty} \Psi_i = +\infty$. By the implicit function theorem, there is a unique $C^\infty$ function $x_i(z_i, m) > -\delta_{-i}$ solving $\Psi_i(x_i, m) = 0$, with $\partial_m x_i = \delta_i b_{i,\omega} > 0$. The aggregate map $\Gamma(z, m) := \sum_{i \in I} x_i(z_i, m)$ is therefore $C^\infty$ and strictly increasing in $m$ with $\partial_m \Gamma(z, m) = \sum_i \delta_i b_{i,\omega} = S_\omega > 0$, $\lim_{m \to -\infty} \Gamma(z, m) = -\sum_i \delta_{-i} = -(n-1)\delta_{\mathrm{tot}} < 0$, and $\lim_{m \to +\infty} \Gamma(z, m) = +\infty$. Hence there is a unique $M_\omega(z) \in \R$ satisfying $\Gamma(z, M_\omega(z)) = 0$. Setting $C_{i,\omega}(z) := x_i(z_i, M_\omega(z))$ and summing $\Psi_i(C_{i,\omega}(z), M_\omega(z)) = 0$ over $i \in I$ using $\sum_i C_{i,\omega}(z) = 0$, $\sum_i z_i = 0$, $\sum_i C^*_{i,\omega} = 0$, and $\sum_i \delta_i = \delta_{\mathrm{tot}}$ immediately yields $M_\omega(z) = \sum_i \lambda_i \log(1 + C_{i,\omega}(z)/\delta_{-i}) = M_\omega(C(z))$. Applying the implicit function theorem to $\Gamma$ (since $S_\omega > 0$) shows that $M_\omega(z)$, $C_{i,\omega}(z)$, $q_\omega(z)$ from~\eqref{eq:prop36}, and $F(z) = \E^{q(z)}[C(z)]$ are all $C^\infty$ on $\Delta_I$.

By Lemma~\ref{lem:coercivity}(iii), all zeros of $F$ lie in $B_R^\delta$. Consider the linear homotopy $H(t, z) := (1-t)z + t F(z)$ on $[0, 1] \times \overline{B_R^\delta}$. For every $t \in [0, 1]$ and $z \in \partial B_R^\delta$,
\[
  \langle z, H(t, z) \rangle_\delta = (1-t) R^2 + t \langle z, F(z) \rangle_\delta > 0,
\]
so $H(t, z) \neq 0$ on $[0, 1] \times \partial B_R^\delta$ (\texttt{homotopy\_innerDelta\_pos}, \texttt{homotopy\_ne\_zero}). By homotopy invariance and normalization of the Brouwer degree on $(\Delta_I, \langle \cdot, \cdot \rangle_\delta)$~\cite{Milnor1965,GuilleminPollack1974},
\[
  \deg(F, B_R^\delta, 0) = \deg(\mathrm{id}_{\Delta_I}, B_R^\delta, 0) = +1.
\]
If $\det(J_r(z)) > 0$ for every $z \in F^{-1}(0)$, then $0$ is a regular value; by the inverse function theorem and compactness of $\overline{B_R^\delta}$, $F^{-1}(0)$ is finite. The regular-value degree formula yields
\[
  1 = \deg(F, B_R^\delta, 0) = \sum_{z \in F^{-1}(0)} \sign\bigl(\det(J_r(z))\bigr) = \# F^{-1}(0),
\]
so $\# F^{-1}(0) = 1$ (\texttt{existsUnique\_of\_index\_sum\_one}).
\end{proof}

Combining Theorems~\ref{thm:all_n4} and~\ref{thm:degree} yields general multiplicity and structural robustness for all $n \ge 4$ and $m \ge 3$.

\begin{corollary}[Multiplicity and openness for all $n \ge 4$ and $|\Omega| \ge 3$]\label{cor:multiplicity_all}
For every $n \ge 4$ and every finite state space size $m \ge 3$:
\begin{enumerate}[leftmargin=1.8em,label=(\roman*)]
  \item There exists a CARA risk-sharing game $(\delta, C^*, Q^*)$ (normalized as in Lemma~\ref{lem:realizability}) possessing at least two distinct Nash equilibria; if all equilibria of the game are regular ($\det(J_r) \neq 0$), it possesses at least three distinct Nash equilibria.
  \item \emph{Robustness:} Define the economically admissible normalized parameter space
  \[
    \Theta := \Bigl\{(\delta, C^*, Q^*) \in \R_{>0}^n \times \R^{I \times \Omega} \times \R_{>0}^\Omega :
      \textstyle\sum_{\omega \in \Omega} Q^*_\omega = 1,\;
      \sum_{i \in I} C^*_{i,\omega} = 0\;\forall\omega,\;
      \E^{Q^*}[C^*_i] = 0\;\forall i\Bigr\}.
  \]
  For any game $\theta_0 = (\delta_0, C^*_0, Q^*_0) \in \Theta$ having a regular equilibrium $z_0$ with $\det(J_r(z_0)) < 0$ (in particular, the game from~(i) and the explicit game from Theorem~\ref{thm:disproof}), there exists a nonempty open neighborhood $\mathcal{U}$ of $\theta_0$ in the relative topology on $\Theta$ (equivalently, an open neighborhood in the space of primitives $(\delta, P_1, \dots, P_n)$ via~\eqref{eq:beliefs}) such that every game in $\mathcal{U}$ admits a regular equilibrium with $\det(J_r) < 0$, and hence multiple Nash equilibria (at least three whenever all equilibria are regular).
\end{enumerate}
\end{corollary}

\begin{proof}
For~(i), Theorem~\ref{thm:all_n4} together with~\eqref{eq:game_def} and Lemma~\ref{lem:realizability} produces a normalized game $(\delta, C^*, Q^*)$ with a Nash equilibrium $z_0$ satisfying $\det(J_r(z_0)) < 0$, hence $\sign(\det(J_r(z_0))) = -1$. If $z_0$ were the unique zero of $F$, then $0$ would be a regular value and Theorem~\ref{thm:degree} would give $+1 = \deg(F, B_R^\delta, 0) = -1$, a contradiction. Thus there exists at least one other equilibrium. Moreover, if all equilibria are regular, then $F^{-1}(0)$ is finite and $\sum_{z \in F^{-1}(0)} \sign(\det(J_r(z))) = +1$; since one term equals $-1$, there must be at least two terms equal to $+1$, so $\# F^{-1}(0) \ge 3$ (and is odd).

For~(ii), the map $(z, \theta) \mapsto F(z; \theta)$ is $C^\infty$ jointly in $z \in \Delta_I$ and $\theta = (\delta, C^*, Q^*)$ by the same implicit function theorem argument as in Theorem~\ref{thm:degree}. Because $DF(z_0; \theta_0)|_{\Delta_I}$ is invertible ($\det J_r(z_0) < 0$), the implicit function theorem provides an open neighborhood $\mathcal{U}$ of $\theta_0$ and a $C^\infty$ branch $z(\theta)$ with $F(z(\theta); \theta) = 0$ and $\det(J_r(z(\theta); \theta)) < 0$ for all $\theta \in \mathcal{U}$. Part~(i) then applies to every $\theta \in \mathcal{U}$. As for the primitives, the map~\eqref{eq:beliefs} from $(\delta, C^*, Q^*)$ to $(\delta, P_1, \dots, P_n)$ has the smooth inverse $Q^* \propto \prod_i P_i^{\lambda_i}$, $C^*_i = \delta_i \log(P_i/Q^*) - \E^{Q^*}[\delta_i \log(P_i/Q^*)]$, so openness in one set of variables is openness in the other.
\end{proof}

\begin{proposition}[Multiplicity for almost every belief with a negative index]\label{prop:three}
Fix risk tolerances $\delta \in \R_{>0}^n$ with $\delta_{\mathrm{tot}} = 1$ and a state space with $m = |\Omega| \ge 2$, and let
\[
  \mathcal{B} := \Bigl\{(C^*, Q^*) : Q^*_\omega > 0,\; \textstyle\sum_\omega Q^*_\omega = 1,\; \sum_i C^*_{i,\omega} = 0\;\forall\omega,\; \E^{Q^*}[C^*_i] = 0\;\forall i\Bigr\}.
\]
Let $\mathcal{N} \subset \mathcal{B}$ be the set of beliefs with an equilibrium at which $\det(J_r) < 0$. Then:
\begin{enumerate}[leftmargin=1.8em,label=(\roman*)]
  \item $\mathcal{N}$ is open;
  \item for almost every $\theta \in \mathcal{B}$ the number of equilibria is finite and odd, and hence for almost every $\theta \in \mathcal{N}$ it is at least three;
  \item there is an open dense subset of $\mathcal{N}$ on which there are at least three equilibria with $\det(J_r) \ne 0$.
\end{enumerate}
In particular, if $\mathcal{N} \ne \emptyset$, then the set of beliefs with at least three equilibria contains a nonempty open set.
\end{proposition}

``Almost every'' refers to Lebesgue measure in smooth coordinates on the manifold $\mathcal{B}$. The proof uses the degree theorem (Theorem~\ref{thm:degree}) and Sard's theorem. Only the last assertion is machine-checked in Lean (\texttt{AKThreeEquilibria.lean}), with the degree statement of Theorem~\ref{thm:degree} as an explicit hypothesis: if all equilibria are regular, there are finitely many and the signs of $\det(J_r)$ add up to $+1$. The proposition does not assert that a given belief in $\mathcal{N}$, such as a witness, has three equilibria.

\begin{proof}
For $\theta = (C^*, Q^*) \in \mathcal{B}$ and $z \in \Delta_I$ write $F(z, \theta) := \E^{q}[C]$, where $C$ solves~\eqref{eq:prop35} and $q$ is given by~\eqref{eq:prop36}; this is smooth in $(z, \theta)$, takes values in $\Delta_I$, and its zeros are the equilibria of $\theta$. Let $\mathcal{E}$ be the set of pairs $(C, q)$ with $q_\omega > 0$, $\sum_\omega q_\omega = 1$, $C_{i,\omega} > -\delta_{-i}$, $\sum_i C_{i,\omega} = 0$ and $\E^q[C_i] = 0$. Both $\mathcal{B}$ and $\mathcal{E}$ are smooth manifolds of dimension $n(m-1)$.

\emph{Step 1.} For $(C, q) \in \mathcal{E}$, let $Q^*_\omega$ be proportional to $q_\omega e^{M_\omega(C)}$, let $H_{i,\omega} := C_{i,\omega} + \delta_i \log(1 + C_{i,\omega}/\delta_{-i}) - \delta_i M_\omega(C)$, and set $z_i := \E^{Q^*}[H_i]$ and $C^*_{i,\omega} := H_{i,\omega} - z_i$. Since $\delta_{\mathrm{tot}} = 1$ we have $\sum_i H_{i,\omega} = 0$, hence $z \in \Delta_I$ and $(C^*, Q^*) \in \mathcal{B}$. This defines a smooth map $\Psi : \mathcal{E} \to \mathcal{B}$, and the equilibria of beliefs $\theta$ correspond one-to-one to the points of $\Psi^{-1}(\theta)$.

\emph{Step 2.} $F$ is a submersion at each of its zeros. Let $(C, q)$ belong to a zero. For a small $y \in \Delta_I$ replace $C_{i,\omega}$ by $C_{i,\omega} + y_i$ in every state, keep $q$, and define $Q^*$, $z$ and $C^*$ by the formulas of Step~1. These beliefs and this $z$ satisfy~\eqref{eq:prop35}--\eqref{eq:prop36} with the allocation $C + y$, so $F$ equals $y$ there. The pair $(C + y, q)$ need not lie in $\mathcal{E}$, since its means are $y$ and not zero; but the formulas of Step~1 are defined and smooth for every $q$ in the open simplex and every strictly feasible market-clearing allocation, and for small $y$ the pair is of this kind. This is a smooth right inverse of $F$ through the zero.

\emph{Step 3.} Consequently $\mathcal{Z} := F^{-1}(0)$ is a manifold, parametrised by $\mathcal{E}$ through $(C, q) \mapsto (z, \Psi(C, q))$, and $\Psi$ is the projection of $\mathcal{Z}$ onto the beliefs. At a point of $\mathcal{Z}$ this projection has a surjective derivative exactly when the range of $D_\theta F$ lies in the range of $D_z F$. By Step~2 the two ranges together span $\Delta_I$, so $D_z F$ is then invertible. Hence at a regular value of $\Psi$ every equilibrium has $\det(J_r) \ne 0$.

\emph{Step 4.} Part~(i) follows from the implicit function theorem: an equilibrium with $\det(J_r) < 0$ persists, with negative determinant, for all nearby beliefs. By Sard's theorem, applied to the $C^\infty$ map $\Psi$ between manifolds of equal dimension, the set $\mathcal{R} \subset \mathcal{B}$ of regular values of $\Psi$ has a complement of measure zero. For $\theta \in \mathcal{R}$ all equilibria are regular (Step~3), so by Theorem~\ref{thm:degree} there are finitely many and the signs of $\det(J_r)$ over them add up to $+1$; hence their number is odd. If moreover $\theta \in \mathcal{N}$, one sign is $-1$, so at least two are $+1$ and there are at least three. This proves~(ii).

For~(iii), let $\mathcal{G}$ be the set of $\theta \in \mathcal{N}$ with at least three equilibria at which $\det(J_r) \ne 0$. By the implicit function theorem three such equilibria persist, and stay distinct, for nearby beliefs, so $\mathcal{G}$ is open. It contains $\mathcal{N} \cap \mathcal{R}$, which is dense in the open set $\mathcal{N}$ because the complement of $\mathcal{R}$ has measure zero.
\end{proof}

By Theorem~\ref{thm:all_n4}, the set $\mathcal{N}$ is nonempty for every $n \ge 4$ and $m \ge 3$ with suitable risk tolerances; by Theorem~\ref{thm:equal_multi}, it is nonempty for equal risk tolerances in the cases listed there.

The last result of this section concerns the size of the disagreement. For $\theta = (C^*, Q^*) \in \mathcal{B}$ and $t \in [0, 1]$ put $\theta_t := (t C^*, Q^*)$. By~\eqref{eq:beliefs} the beliefs of $\theta_t$ are $P^t_i \propto (Q^*)^{1-t} P_i^{\,t}$: at $t = 0$ all agents share the belief $Q^*$, and at $t = 1$ they hold the beliefs of $\theta$.

\begin{proposition}[No loss of uniqueness without degeneracy]\label{prop:threshold}
Fix $\delta$ with $\delta_{\mathrm{tot}} = 1$, a finite $\Omega$ and $\theta \in \mathcal{B}$, and let $t^*$ be the infimum of those $t \in [0,1]$ for which $\theta_t$ has an equilibrium with $\det(J_r) = 0$, with $t^* := \infty$ if there is none. Then:
\begin{enumerate}[leftmargin=1.8em,label=(\roman*)]
  \item $\theta_0$ has exactly one equilibrium, $z = 0$, and $\det(J_r) > 0$ there;
  \item $t^* > 0$, the infimum is attained if it is finite, and for every $t \in [0, 1]$ with $t < t^*$ the game $\theta_t$ has exactly one equilibrium, with $\det(J_r) > 0$;
  \item if $\theta$ has more than one equilibrium, or an equilibrium with $\det(J_r) < 0$, then $t^* \le 1$: for some $t \in (0, 1]$ the game $\theta_t$ has a degenerate equilibrium.
\end{enumerate}
\end{proposition}

\begin{proof}
(i) With $C^* = 0$ the data of~\eqref{eq:prop35} are the same in all states, and for given $z$ its market-clearing solution is unique (Theorem~\ref{thm:degree}), so $C$ and $M$ do not depend on the state. Then $\E^q[C_i] = 0$ gives $C = 0$, and~\eqref{eq:prop35} gives $z = 0$. There $b_i = 1 - \delta_i$ in every state, and for $h \in \Delta_I \setminus \{0\}$,
\[
  \sum_i \frac{h_i (J h)_i}{\delta_i} = \sum_i \frac{b_i h_i^2}{\delta_i} - \frac{\bigl(\sum_i b_i h_i\bigr)^2}{\sum_i \delta_i b_i} > 0
\]
by the Cauchy--Schwarz inequality, which is strict because $h$ is not a multiple of $\delta$. So the symmetric part of $J|_{\Delta_I}$ with respect to $\langle \cdot, \cdot \rangle_\delta$ is positive definite, and $\det(J_r) > 0$.

(ii) The radius $R$ of Lemma~\ref{lem:coercivity}(iii) depends on the beliefs only through $\max |C^*_{i,\omega}|$, so it can be chosen uniformly for $t \in [0,1]$. Hence the set $\mathcal{Z}$ of pairs $(t, z) \in [0,1] \times \Delta_I$ with $F(z, \theta_t) = 0$ is compact, and so is its subset where $\det(J_r) = 0$. The infimum $t^*$ is therefore attained if finite, and $t^* > 0$ by~(i). For $t < t^*$ all equilibria of $\theta_t$ are regular, so there are finitely many and their signs add up to $+1$ (Theorem~\ref{thm:degree}). By the implicit function theorem and the compactness of $\mathcal{Z}$, their number is locally constant in $t \in [0,1] \cap [0, t^*)$, hence equal to its value $1$ at $t = 0$. The single sign is $+1$.

(iii) If $t^* > 1$, then~(ii) applies to $t = 1$: the game $\theta = \theta_1$ has exactly one equilibrium, with $\det(J_r) > 0$.
\end{proof}

The proposition says nothing about how many equilibria appear beyond $t^*$, nor that multiplicity occurs immediately after it.

\section{Three Agents: Existence and Uniqueness}\label{sec:three}

Throughout this section $n = 3$, $I = \{0,1,2\}$, and, except in Section~\ref{sec:general}, $\Omega$ is finite and nonempty. Replacing $(\delta, C^*, C, z)$ by $(\delta, C^*, C, z)/\delta_{\mathrm{tot}}$ leaves~\eqref{eq:prop35}--\eqref{eq:prop36} invariant, so we may take $\delta_{\mathrm{tot}} = 1$. Then $\delta_{-i} = 1 - \delta_i$, we write $w_i := C_i + 1 - \delta_i > 0$, and
\[
  b_i = \frac{w_i}{w_i + \delta_i}, \qquad S = \sum_{k=0}^2 \delta_k b_k, \qquad C_i = w_i - (1 - \delta_i), \qquad w_0 + w_1 + w_2 = 2 .
\]

\begin{theorem}[Uniqueness for three agents]\label{thm:n3_unique}
Let $\Omega$ be finite, $\delta \in \R_{>0}^3$, $Q^*$ a strictly positive probability on $\Omega$, and $C^*$ an allocation with $\sum_i C^*_{i,\omega} = 0$. Then the CARA risk-sharing game $(\delta, C^*, Q^*)$ has exactly one Nash equilibrium.
\end{theorem}

Existence is known~\cite[Theorem~4.7]{AnthropelosKardaras2017}; uniqueness is new. The key input is the following determinant theorem.

\begin{theorem}[Nondegeneracy]\label{thm:n3_det}
Let $\delta \in \R_{>0}^3$ with $\sum_i \delta_i = 1$, let $q$ be a probability on the finite set $\Omega$, and let $w_{i,\omega} > 0$ satisfy $\sum_i w_{i,\omega} = 2$ for all $\omega$ and $\E^q[w_i] = 1 - \delta_i$ for all $i$. Then $\det(J_r) > 0$.
\end{theorem}

Here $J = \E^q[M(w)]$ with $M_{ij}(w) := \delta_{ij} b_i + (C_i - \delta_i b_i) b_j / S$, as in~\eqref{eq:jacobian}. The proof covers the open simplex by two regions, $\max_i \delta_i \le \tfrac56$ and $\max_i \delta_i \ge \tfrac56$. It is computer-assisted: each region is reduced to the nonnegativity of the coefficients of explicit polynomials with rational coefficients. The script \texttt{anc/verify\_n3\_determinant.py}, supplied with this paper, checks every such claim in exact arithmetic.

\subsection{\texorpdfstring{Region $\max_i \delta_i \le 5/6$}{Region max delta <= 5/6}}

For $\{i,j,k\} = \{0,1,2\}$ put
\[
  p_k := (1-\delta_i)(1-\delta_j), \qquad \rho_k := \delta_k - \tfrac12, \qquad u_k := w_k + \delta_k,
\]
and for $v$ in $\mathbf{1}^\perp = \{v : \sum_i v_i = 0\}$ define
\[
  \mathcal{Q}(w,v) := v^\top \diag(p)\, M(w)\, v + \sum_{k=0}^2 \rho_k C_k v_k^2 .
\]
Since $\E^q[C_k] = 0$, the added terms vanish in expectation: $\E^q[\mathcal{Q}(w,v)] = v^\top \diag(p) J v$. It therefore suffices that $\mathcal{Q}(w,v) > 0$ for $v \ne 0$. On $\mathbf{1}^\perp$ one has $2 v_i v_j = v_k^2 - v_i^2 - v_j^2$, and a direct expansion gives $2 S u_0 u_1 u_2 \,\mathcal{Q}(w,v) = \sum_k \Lambda_k v_k^2$ with
\begin{align*}
\Lambda_k ={}& 2 p_k w_k \bigl(w_k u_i u_j + \delta_i w_i u_j + \delta_j w_j u_i\bigr) + 2 \rho_k C_k \sum_{l=0}^2 \delta_l w_l \prod_{h \ne l} u_h \\
 &{}+ p_i w_i^2 w_j u_k + p_j w_j^2 w_i u_k - p_k w_k^2 w_i u_j - p_i w_i^2 w_k u_j - p_k w_k^2 w_j u_i - p_j w_j^2 w_k u_i .
\end{align*}
A diagonal form $\sum_k \Lambda_k v_k^2$ is positive on $\mathbf{1}^\perp \setminus \{0\}$ if $\operatorname{Tr} := \sum_k \Lambda_k > 0$ and $e_2 := \Lambda_0\Lambda_1 + \Lambda_1\Lambda_2 + \Lambda_2\Lambda_0 > 0$. By symmetry in the agents we may assume $\delta_0 \le \delta_1 \le \delta_2 \le \tfrac56$. This set is covered by two triangles, parametrised by $t_0 + t_1 + t_2 = 1$, $t_h \ge 0$:
\begin{align*}
 T_1 \; (4\delta_0 + \delta_2 \le 5\delta_1): \quad & \delta = \tfrac16 \bigl(2t_0,\; 2t_0 + 3t_1 + t_2,\; 2t_0 + 3t_1 + 5t_2\bigr), \\
 T_2 \; (4\delta_0 + \delta_2 \ge 5\delta_1): \quad & \delta = \tfrac1{12} \bigl(4t_0 + t_2,\; 4t_0 + 2t_1 + t_2,\; 4t_0 + 10t_1 + 10t_2\bigr),
\end{align*}
and on both triangles at least one of $t_0, t_2$ is positive because $\delta_0 > 0$. Homogenise $\Lambda_k$ to degree $4$ in $w$ (using $\tfrac12 \sum w_i = 1$) and degree $5$ in $t$ (using $\sum t_h = 1$, also for the constants $1$ and $\tfrac12$ in $p_k, \rho_k, C_k$). Then, on both $T_1$ and $T_2$, \emph{every} coefficient of $\operatorname{Tr}$ and of $e_2 \cdot (w_0 + w_1 + w_2)$ is nonnegative, and the coefficients of $w_0^2 w_1 w_2 t_0^5$, $w_0^2 w_1 w_2 t_2^5$ in $\operatorname{Tr}$ and of $w_0^3 w_1^3 w_2^3 t_0^{10}$, $w_0^3 w_1^3 w_2^3 t_2^{10}$ in $e_2 \cdot \sum w_i$ are strictly positive. Hence $\operatorname{Tr} > 0$ and $e_2 > 0$, so $\mathcal{Q}(w,v) > 0$.

Consequently $v^\top \diag(p) J v > 0$ for $v \in \mathbf{1}^\perp \setminus \{0\}$. Let $V$ be the $3 \times 2$ matrix with columns $(1,0,-1)^\top$, $(0,1,-1)^\top$. The columns of $J$ sum to zero, so $J V = V J_r$, and $G := V^\top \diag(p) V$ satisfies $\det G = p_0 p_1 + p_1 p_2 + p_2 p_0 > 0$. Thus $G J_r = V^\top \diag(p) J V$ has positive definite symmetric part, so $\det(G J_r) > 0$ and $\det(J_r) > 0$.

\subsection{\texorpdfstring{Region $\max_i \delta_i \ge 5/6$}{Region max delta >= 5/6}}

By symmetry let $\delta_2 \ge \tfrac56$, and put $\varepsilon := \delta_0 + \delta_1 = 1 - \delta_2 \in (0, \tfrac16]$.

\emph{Step 1: two identities.} The columns of $J$ sum to zero, $\sum_i J_{ij} = 0$. Since $\sum_j \delta_j b_j = S$ and $\E^q[C_i] = 0$, the rows satisfy $\sum_j \delta_j J_{ij} = 0$. Using the second relation to eliminate the third column, and then the first, one obtains
\[
  \delta_2 \det(J_r) = J_{00}J_{11} - J_{01}J_{10} = P_0 P_1 + P_1 Q_{10} + P_0 Q_{01},
\]
where $P_0 := -J_{20}$, $P_1 := -J_{21}$, $Q_{10} := -J_{10}$, $Q_{01} := -J_{01}$. Since $\delta_i b_i - C_i = (1-\delta_i) - w_i b_i$, these are $P_0 = \E^q[f_{P0}]$, $P_1 = \E^q[f_{P1}]$, $Q_{10} = \E^q[f_{10}]$, $Q_{01} = \E^q[f_{01}]$ with
\begin{align*}
 f_{P0} &= \frac{b_0 (\varepsilon - w_2 b_2)}{S}, & f_{P1} &= \frac{b_1 (\varepsilon - w_2 b_2)}{S}, \\
 f_{10} &= \frac{b_0 (1 - \delta_1 - w_1 b_1)}{S}, & f_{01} &= \frac{b_1 (1 - \delta_0 - w_0 b_0)}{S}.
\end{align*}

\emph{Step 2: six pointwise inequalities.} Put $\alpha := \delta_0/\varepsilon$, $\beta := \delta_1/\varepsilon$ and $\lambda_* := (1 - \delta_1)/2$. For all $w > 0$ with $\sum_i w_i = 2$:
\begin{align*}
\text{(1A)}\;\; & f_{P0} + f_{P1} + \tfrac{\alpha - \beta}{8}(C_0 - C_1) + \tfrac{1}{2\varepsilon} C_2 \ge \tfrac{53}{100}, \\
\text{(1B)}\;\; & f_{P0} - \tfrac13 C_0 + \tfrac{1}{5\varepsilon} C_2 \ge \tfrac1{15}, \\
\text{(2A)}\;\; & f_{01} + \tfrac{2}{3\varepsilon} f_{P1} + \tfrac{2}{3\varepsilon} C_0 + \tfrac{1}{4\varepsilon^2} C_2 \ge 0, \\
\text{(2B)}\;\; & \lambda_* f_{10} + (1-\lambda_*) f_{01} - \tfrac{2}{3\varepsilon}\bigl(\lambda_* f_{P0} - (1-\lambda_*) f_{P1}\bigr) + \bigl(\tfrac23 + \tfrac{\alpha}{2}\bigr) C_0 + \bigl(\tfrac{1}{3\varepsilon} + \alpha\bigr) C_2 \ge -\tfrac18, \\
\text{(3A)}\;\; & \tfrac12 (f_{10} + f_{01}) + \tfrac{\alpha - \beta}{4}(C_0 - C_1) \ge -\tfrac1{10}, \\
\text{(3B)}\;\; & \lambda_* f_{10} + (1-\lambda_*) f_{01} + \tfrac14 (C_0 - C_1) \ge -\tfrac18.
\end{align*}

\emph{Proof of (1A)--(3B).} Set $x_i := w_i/2$ and $y_0 := 6\delta_0$, $y_1 := 6\delta_1$, $y_2 := 1 - 6\varepsilon \ge 0$, and make every expression homogeneous by means of $X := x_0 + x_1 + x_2 = 1$ and $Y := y_0 + y_1 + y_2 = 1$, so that $w_i = 2x_i/X$, $\delta_0 = y_0/(6Y)$, $\delta_1 = y_1/(6Y)$. Let $E := y_0 + y_1 > 0$, $U_i := 12 x_i Y + y_i X$ for $i = 0,1$, $U_2 := 12 x_2 Y + (5y_0 + 5y_1 + 6y_2) X$, and $\Sigma := y_0 x_0 U_1 U_2 + y_1 x_1 U_0 U_2 + (5y_0 + 5y_1 + 6y_2) x_2 U_0 U_1 > 0$. The four kernels have the common denominator $X \Sigma$:
\begin{align*}
 X\Sigma f_{P0} &= x_0 U_1 \bigl(E X U_2 - 144 x_2^2 Y^2\bigr), & X\Sigma f_{P1} &= x_1 U_0 \bigl(E X U_2 - 144 x_2^2 Y^2\bigr), \\
 X\Sigma f_{10} &= x_0 U_2 \bigl((6y_0 + 5y_1 + 6y_2) X U_1 - 144 x_1^2 Y^2\bigr), \\
 X\Sigma f_{01} &= x_1 U_2 \bigl((5y_0 + 6y_1 + 6y_2) X U_0 - 144 x_0^2 Y^2\bigr). &&
\end{align*}
Each inequality is therefore equivalent to $N \ge 0$, where $N := (\text{left side} - \text{right side}) \cdot D$ is a polynomial in $(x, y)$ and $D > 0$ is given by
\begin{center}
\begin{tabular}{@{}llllll@{}}
\toprule
(1A) & (1B) & (2A) & (2B) & (3A) & (3B) \\
\midrule
$1200\,XYE\Sigma$ & $90\,XYE\Sigma$ & $6\,XYE^2\Sigma$ & $72\,XYE\Sigma$ & $120\,XYE\Sigma$ & $24\,XY\Sigma$ \\
\bottomrule
\end{tabular}
\end{center}
We show $N \ge 0$ on the nonnegative orthant by one of two criteria. \textbf{(C)} All coefficients of $N$ are nonnegative. \textbf{(D)} Writing $N = \sum_{m=0}^4 N_m x_2^m$ and letting $-\nu \le 0$ collect the negative terms of $N_1$, all coefficients of $N_0, N_2, N_3, N_4$ and of $4 N_0 N_2 - \nu^2$ are nonnegative; then $N_0 - \nu x_2 + N_2 x_2^2 \ge 0$ and hence $N \ge 0$.

Criteria are applied on cones of the $x$-orthant: for $a, a' \in \Q^2_{\ge 0}$ we substitute $(x_0, x_1) = s\,a + s'a'$ with $s, s' \ge 0$, keeping $x_2$, and test the resulting polynomial in $(s, s', x_2, y)$. The following choices succeed:
\begin{itemize}[leftmargin=1.8em]
 \item (1A), (1B), (2A): criterion (D) on the whole orthant, that is, $a = (1,0)$, $a' = (0,1)$;
 \item (2B): criterion (D) on each of the five cones spanned by consecutive members of
 $(1,0)$, $(3,1)$, $(2,1)$, $(1,1)$, $(1,2)$, $(0,1)$;
 \item (3A): criterion (C) on the two cones with common edge $(1,1)$;
 \item (3B): criterion (C) on the two cones with common edge $(7,5)$. \qquad $\diamond$
\end{itemize}

\emph{Step 3: conclusion.} Take expectations; all $C_i$-terms vanish since their coefficients depend only on $\delta$. (1A) gives $P_0 + P_1 \ge \tfrac{53}{100}$, and (1B) with its mirror image under the exchange of agents $0$ and $1$ gives $P_0, P_1 \ge \tfrac1{15}$. Step~2 assumes no ordering of $\delta_0$ and $\delta_1$, so exchanging agents $0$ and $1$ preserves both $\det(J_r)$ and the hypotheses; hence we may let $P_1 \le P_0$ and set $\lambda := P_1/(P_0 + P_1) \in (0, \tfrac12]$. Then $\lambda P_0 = (1-\lambda) P_1$ and Step~1 reads
\[
  \frac{\delta_2 \det(J_r)}{P_0 + P_1} = \lambda(1-\lambda)(P_0 + P_1) + \lambda Q_{10} + (1-\lambda) Q_{01}.
\]
As $\delta_1 < \tfrac16$, we have $\lambda_* \in (\tfrac5{12}, \tfrac12)$, hence $\lambda_*(1-\lambda_*)(P_0 + P_1) > \tfrac{35}{144} \cdot \tfrac{53}{100} = \tfrac{371}{2880} > \tfrac18$.

If $\lambda \le \lambda_*$, let $\theta := \lambda/\lambda_* \in (0,1]$. Adding $(1-\theta)$ times the expectation of (2A) to $\theta$ times that of (2B), the term in $\lambda P_0 - (1-\lambda)P_1$ vanishes and $\lambda Q_{10} + (1-\lambda) Q_{01} \ge -\theta/8$. Moreover $\lambda(1-\lambda) \ge \theta \lambda_*(1-\lambda_*)$. The right side above is therefore at least $\theta \cdot \tfrac{11}{2880} > 0$.

If $\lambda > \lambda_*$, then $\lambda Q_{10} + (1-\lambda) Q_{01}$ is a convex combination of its values at $\lambda_*$ and $\tfrac12$, so (3B) and (3A) give the lower bound $-\tfrac18$, while $\lambda(1-\lambda) \ge \lambda_*(1-\lambda_*)$. The right side is at least $\tfrac{11}{2880} > 0$.

In both cases $\det(J_r) > 0$. This completes the proof of Theorem~\ref{thm:n3_det}. \qed

\subsection{Proof of Theorem~\ref{thm:n3_unique}}

Existence and uniqueness follow at once from Theorem~\ref{thm:n3_det} and Theorem~\ref{thm:degree}: at every zero of $F$ the hypotheses of Theorem~\ref{thm:n3_det} hold, so $\det(J_r) > 0$. We also give a second proof that uses no degree theory; it is the one formalised in Lean.

\begin{proof}[Proof by continuation]
Normalise $\delta_{\mathrm{tot}} = 1$. For $t \in [0,1]$ replace $C^*$ by $t C^*$, and let $G(t,z) := \bigl(G_0, G_1\bigr)$, where $G_i(t,z) := \sum_\omega Q^*_\omega e^{-M_\omega} C_{i,\omega}$ and $C, M$ are the allocation and geometric-mean term determined by $z$ and $tC^*$ as in Theorem~\ref{thm:degree}. Equilibria of the game with $tC^*$ are the zeros of $G(t,\cdot)$, and at a zero $D_z G = N J_r$ with $N := \sum_\omega Q^*_\omega e^{-M_\omega} > 0$. By Theorem~\ref{thm:n3_det}, $D_z G$ is invertible at every zero, for every $t$.

\emph{A priori bound.} Let $G(t,z) = 0$ and $y_i := z_i/\delta_i$. For each $i$ some state has $w_i \ge 1 - \delta_i$, because $\E^q[w_i] = 1 - \delta_i$. In that state, subtracting~\eqref{eq:prop35} for $j$, divided by $\delta_j$, from~\eqref{eq:prop35} for $i$, divided by $\delta_i$, and using $w_j < 2$, shows $y_i - y_j \ge -K$ with a constant $K$ depending only on $\delta$ and $C^*$, not on $t$ or $z$. Since $\sum_j \delta_j y_j = 0$, we get $y_i = \sum_j \delta_j (y_i - y_j) \ge -K$ and likewise $y_i \le K$. Hence all zeros lie in a fixed compact set.

\emph{Continuation.} For $t = 0$ the allocation is the same in all states, so $\E^q[C_i] = 0$ forces $C = 0$ and then $z = 0$: there is exactly one zero. Let $B$ be the set of $t \in [0,1]$ for which $G(t,\cdot)$ has a zero and $A$ the set for which it has at least two. The map $\Phi(t,z) := (t, G(t,z))$ is $C^1$ (with $z_2 = -z_0 - z_1$) and has invertible derivative at every zero, hence is a local diffeomorphism there. Therefore $B$ is open, and it is closed by the a priori bound; since $0 \in B$, $B = [0,1]$. The set $A$ is open, because two distinct zeros persist in disjoint neighbourhoods. It is also closed: if $t_m \to t$ and $z_m \ne z'_m$ are zeros at $t_m$, the a priori bound gives a subsequence along which $z_m \to z$ and $z'_m \to z'$, both zeros at $t$, and $z = z'$ would contradict the injectivity of $\Phi$ near $(t,z)$, so $t \in A$. As $0 \notin A$, the set $A$ is empty. Hence $t = 1$ has exactly one zero.
\end{proof}

\subsection{General probability spaces}\label{sec:general}

We now drop the finiteness of $\Omega$, which is the setting of~\cite{AnthropelosKardaras2017}. Let $(\Omega, \mathcal{F}, Q^*)$ be a probability space and let $C^*_i$, $i \in I$, be random variables with $\sum_i C^*_i = 0$. The conditions of~\cite[Theorem~4.2]{AnthropelosKardaras2017} (preprint Theorem~3.2) for a pair $(Q, (C_i))$, where $(C_i)$ belongs to the class $\mathcal{C}_Q$ of market-clearing securities with $\exp(C_i/\delta_i) \in L^1(Q)$ and $\E_Q[C_i] = 0$, are, almost surely: (N1)~$C_i > -\delta_{-i}$ and~\eqref{eq:prop35} holds for some $z \in \Delta_3$; (N2)~$dQ/dQ^* \propto e^{-M(C)}$; (N3)~$\E_Q[C_i] = 0$. By that theorem, these pairs are exactly the Nash equilibria.

\begin{theorem}[Uniqueness for three agents on a general probability space]\label{thm:n3_general}
Let $n = 3$, $\delta \in \R_{>0}^3$, and suppose $\E_{Q^*}[\exp(C^*_i/\delta_i)] < \infty$ for every $i$. Then exactly one pair $(Q, (C_i))$ with $(C_i) \in \mathcal{C}_Q$ satisfies \textup{(N1)--(N3)}; here $Q$ and $z$ are unique and the securities $C_i$ are unique almost surely. Hence the CARA risk-sharing game has exactly one Nash equilibrium.
\end{theorem}

The integrability hypothesis holds for every Arrow--Debreu allocation of~\cite{AnthropelosKardaras2017}, since there $\E_{Q^*}[\exp(C^*_i/\delta_i)] = \exp H(Q^* \,|\, P_i) < \infty$, with $H$ the relative entropy. Existence of an equilibrium is due to Anthropelos and Kardaras~\cite[Theorem~4.7]{AnthropelosKardaras2017}, for any number of agents; what is new is uniqueness for $n = 3$. The equivalence of \textup{(N1)--(N3)} with the best-response definition of equilibrium is theirs and is used as cited. The proof below also re-derives existence.

\begin{proof}
Normalise $\delta_{\mathrm{tot}} = 1$; the hypothesis is unaffected. The statewise argument in the proof of Theorem~\ref{thm:degree} uses $z$ and $C^*_\omega$ only through the numbers $a_i = z_i + C^*_{i,\omega}$, which sum to zero. Hence for every $a \in \Delta_3$ there is exactly one $C = \Gamma(a)$ with $C_i > -\delta_{-i}$, $\sum_i C_i = 0$ and $C_i + \delta_i \log(1 + C_i/\delta_{-i}) = a_i + \delta_i M(C)$, and $\Gamma$ is $C^\infty$. Put $w_i = C_i + 1 - \delta_i \in (0, 2)$, so that $\sum_i w_i = 2$ and
\begin{equation}\label{eq:minusM}
  -M = \frac{a_i}{\delta_i} - \frac{w_i - (1 - \delta_i)}{\delta_i} - \log\frac{w_i}{1 - \delta_i} \qquad \text{for every } i.
\end{equation}

\emph{Step 1: the determinant for any law.} Let $\nu$ be a probability measure and $w$ a random point of $\mathcal{S} := \{w \in \R_{>0}^3 : \sum_i w_i = 2\}$ with $\E_\nu[w_i] = 1 - \delta_i$, and let $J = \E_\nu[M(w)]$ with the matrix $M(w)$ of Theorem~\ref{thm:n3_det}'s proof, that is, \eqref{eq:jacobian} before taking expectations (not to be confused with the scalar $M(C)$). Then $\det(J_r) > 0$. Indeed, $J$ and the constraints involve $w$ only through the mean of the bounded vector $f(w) = \bigl(w, (b_i b_j/S)_{ij}, (C_i b_j/S)_{ij}, b\bigr)$. The mean of an integrable random vector that lies almost surely in a convex set $K \subset \R^N$ belongs to $K$, closed or not: by induction on the dimension of $K$, if the mean $m$, which lies in the affine hull of $K$, were outside $K$, a linear functional $\ell$ separating $m$ from $K$ within that hull, and not constant on it, would satisfy $\ell(x - m) \le 0$ on $K$, hence $\ell(X - m) = 0$ almost surely, and $X$ would lie in the lower-dimensional convex set $K \cap \{\ell = \ell(m)\}$. Apply this with $K = \mathrm{conv}\, f(\mathcal{S})$. By Carath\'eodory's theorem, $\E_\nu[f(w)] = \sum_{k} q_k f(w^{k})$ for finitely many $w^{k} \in \mathcal{S}$ and weights $q_k > 0$ summing to one. The finite state space with probabilities $q_k$ and slacks $w^{k}$ has the same means and the same matrix $J$, so Theorem~\ref{thm:n3_det} gives $\det(J_r) > 0$.

\emph{Step 2: the deformation and two bounds.} For $t \in [0, 1]$ and $z \in \Delta_3$ let $C = \Gamma(z + t C^*)$ state by state and define
\[
  G(t, z) := \Bigl(\E_{Q^*}\bigl[e^{-M} C_0\bigr],\; \E_{Q^*}\bigl[e^{-M} C_1\bigr]\Bigr).
\]
Put $y_i := z_i/\delta_i$, $\bar y := \max_i y_i$, $V := \max_i |C^*_i/\delta_i|$ and $\rho := \sum_i \bigl(1 + e^{C^*_i/\delta_i}\bigr)$, which is $Q^*$-integrable by assumption. Since $w_i < 2$ for all $i$ and $w_j \ge \tfrac23$ for some $j$, \eqref{eq:minusM} gives a constant $K$, depending only on $\delta$, with
\begin{equation}\label{eq:twobounds}
  e^{-M} \le e^{K} e^{\bar y} \rho,
  \qquad
  -M \ge \bar y - V - K .
\end{equation}
(For the first, use~\eqref{eq:minusM} for $j$ and $e^{t x} \le 1 + e^{x}$; for the second, use it for an agent attaining $\bar y$.) In particular $G$ is finite. From here on we identify $\Delta_3$ with $\R^2$ via $(z_0, z_1) \mapsto (z_0, z_1, -z_0 - z_1)$, so that $D_z G$ is a $2 \times 2$ matrix. The coordinate direction of $z_j$ is $e_j - e_2$, so for $i, j \in \{0, 1\}$,
\[
  \partial_j \bigl(e^{-M} C_i\bigr) = e^{-M} \Bigl[ \ind_{\{i = j\}} b_i + (C_i - \delta_i b_i)\, \frac{b_j - b_2}{S} \Bigr].
\]
The bracket is bounded because $b_i \le 1$, $|C_i| \le 2$, $b_j/S \le 1/\delta_j$ and $b_2/S \le 1/\delta_2$. By dominated convergence, $G$ and $D_z G$ are continuous on $[0,1] \times \Delta_3$. No derivative in $t$ is used.

The zeros of $G(t, \cdot)$ are the solutions of \textup{(N1)--(N3)} with $t C^*$ in place of $C^*$ (the third mean vanishes by market clearing). At a zero, let $N := \E_{Q^*}[e^{-M}]$ and $d\nu := e^{-M}\, dQ^*/N$. Then $\E_\nu[w_i] = 1 - \delta_i$ and $D_z G = N J_r$, with $J$ formed under $\nu$. By Step~1, $D_z G$ is invertible at every zero.

\emph{Step 3: a priori bound.} Let $G(t, z) = 0$. By~\eqref{eq:twobounds}, $N \ge e^{\bar y - K} \E_{Q^*}[e^{-V}]$, so $d\nu/dQ^* \le e^{2K} \rho / \E_{Q^*}[e^{-V}]$, uniformly in $t$ and $z$. Hence there is $h$, independent of $t$ and $z$, with $\nu(V > h) \le (1 - \delta_i)/8$ for every $i$. On $\{V \le h\}$, \eqref{eq:minusM} and the second bound in~\eqref{eq:twobounds} give $\log w_i \le y_i - \bar y + 2h + K'$ with $K'$ depending only on $\delta$. If $\bar y - y_i > 2h + K' - \log\bigl((1 - \delta_i)/2\bigr)$, then $w_i \le (1 - \delta_i)/2$ on $\{V \le h\}$ and $w_i < 2$ elsewhere, so $\E_\nu[w_i] < 1 - \delta_i$, which is impossible. So each $\bar y - y_i$ is bounded, and since $\sum_i \delta_i y_i = 0$, all zeros lie in a fixed compact set.

\emph{Step 4: continuation.} At $t = 0$ the allocation is the same in all states, so (N3) forces $C = 0$ and then $z = 0$: there is exactly one zero. At a zero $(t_0, z_0)$ the matrix $A = D_z G(t_0, z_0)$ is invertible and $D_z G$ is jointly continuous; hence there is a ball around $z_0$ on which, for all $t$ near $t_0$, the map $z \mapsto z - A^{-1} G(t, z)$ is a contraction into the ball. So $G(t, \cdot)$ has exactly one zero there. Let $\mathcal{B}$ be the set of $t \in [0,1]$ for which $G(t, \cdot)$ has a zero and $\mathcal{A}$ the set for which it has at least two. By what was just shown, $\mathcal{B}$ and $\mathcal{A}$ are open in $[0,1]$. By Step~3 and continuity, $\mathcal{B}$ is closed. $\mathcal{A}$ is closed too: if $t_m \to t$ and $z_m \ne z'_m$ are zeros at $t_m$, then along a subsequence $z_m \to z$ and $z'_m \to z'$, both zeros at $t$; if $z = z'$, then $z_m$ and $z'_m$ would be two zeros in the ball of uniqueness for large $m$. Since $0 \in \mathcal{B} \setminus \mathcal{A}$, we get $\mathcal{B} = [0,1]$ and $\mathcal{A} = \emptyset$.

Thus $t = 1$ has exactly one zero $z$, the allocation $C = \Gamma(z + C^*)$ is determined almost surely, and $Q$ is determined by (N2). Since $C$ is bounded, $(C_i) \in \mathcal{C}_Q$.
\end{proof}

\begin{corollary}[Uniqueness and multiplicity by the number of agents]\label{cor:dichotomy}
\begin{enumerate}[leftmargin=1.8em,label=(\roman*)]
  \item With two or three agents, every CARA risk-sharing game of~\cite{AnthropelosKardaras2017} has exactly one Nash equilibrium.
  \item For every $n \ge 4$ there are risk tolerances and beliefs for which the game has more than one Nash equilibrium, already on three states.
  \item On a finite state space $\Omega$, there exist risk tolerances and beliefs for which the game with $n \ge 2$ agents has more than one equilibrium if and only if $n \ge 4$ and $|\Omega| \ge 3$.
\end{enumerate}
\end{corollary}

\begin{proof}
For~(i), $n = 2$ is~\cite[Theorem~4.7]{AnthropelosKardaras2017} and $n = 3$ is Theorem~\ref{thm:n3_general}. Part~(ii) is Corollary~\ref{cor:multiplicity_all}. For~(iii), sufficiency is Corollary~\ref{cor:multiplicity_all}; necessity follows from~(i), Theorem~\ref{thm:two_state_all_n} for $|\Omega| = 2$, and $C = 0$ for $|\Omega| = 1$.
\end{proof}

\section{Beyond Three Agents: Equal Risk Tolerances}\label{sec:equal_four}

The multiplicity of Corollary~\ref{cor:multiplicity_all} depends on the risk tolerances. We give a sufficient condition for uniqueness that holds state by state, and verify it for four equal tolerances. We then show that for five or more equal tolerances uniqueness fails on finite state spaces with enough states. Throughout, $\delta_{\mathrm{tot}} = 1$, $(\Omega, \mathcal{F}, Q^*)$ is a probability space, $\sum_i C^*_i = 0$, $\E_{Q^*}[\exp(C^*_i/\delta_i)] < \infty$, and equilibria are the solutions of \textup{(N1)--(N3)} as in Section~\ref{sec:general}; Theorem~\ref{thm:equal_multi} concerns finite state spaces only.

For $w \in \R_{>0}^n$ with $\sum_i w_i = n - 1$ put $b_i = w_i/(w_i + \delta_i)$, $C_i = w_i - (1 - \delta_i)$, and for $v \in \Delta_n$ let $\ell := -\sum_i b_i v_i / \sum_i \delta_i b_i$ and
\[
  \Pi(w, v) := \sum_i v_i b_i (v_i + \delta_i \ell) - \ell \sum_i v_i C_i .
\]

\begin{proposition}[A state-by-state condition]\label{prop:pd}
Let $n \ge 2$ and suppose $\Pi(w, v) > 0$ for every such $w$ and every $v \in \Delta_n \setminus \{0\}$. Then the CARA risk-sharing game has exactly one Nash equilibrium, for all data as above.
\end{proposition}

\begin{proof}
Define $C = \Gamma(z + t C^*)$ state by state as in the proof of Theorem~\ref{thm:n3_general}, and let $G(t, z) := \E_{Q^*}[e^{-M} C] \in \Delta_n$. Differentiating, $\partial_v C_i = b_i (v_i + \delta_i \partial_v M)$ with $\partial_v M = \ell$, so
\[
  \bigl\langle v, D_z G(t, z) v \bigr\rangle = \E_{Q^*}\bigl[e^{-M}\, \Pi(w, v)\bigr] > 0 \qquad (v \ne 0).
\]
Hence $D_z G$ is invertible at every point. Steps~2--4 of the proof of Theorem~\ref{thm:n3_general} now apply with the following changes of constants: $w_i < n - 1$, $w_j \ge (n-1)/n$ for some $j$, $|C_i| \le n - 1$, and in Step~3 the threshold $h$ is chosen with $\nu(V > h) \le (1 - \delta_i)/(4(n-1))$, so that $w_i \le (1 - \delta_i)/2$ on $\{V \le h\}$ again forces $\E_\nu[w_i] < 1 - \delta_i$.
\end{proof}

\begin{theorem}[Uniqueness for four agents with equal risk tolerances]\label{thm:equal_four}
Let $n = 4$, $\delta_0 = \delta_1 = \delta_2 = \delta_3 = c > 0$, and $\E_{Q^*}[\exp(C^*_i/c)] < \infty$. Then the CARA risk-sharing game has exactly one Nash equilibrium.
\end{theorem}

Existence is that of~\cite[Theorem~4.7]{AnthropelosKardaras2017}, and the equivalence of \textup{(N1)--(N3)} with the best-response definition is~\cite[Theorem~4.2]{AnthropelosKardaras2017}; what is new is uniqueness. In particular, with four equal tolerances no choice of beliefs produces a second equilibrium, in contrast with the tolerances of Theorem~\ref{thm:disproof}.

\begin{proof}
Normalise $\delta_i = \tfrac14$, so that $C_i = w_i - \tfrac34$, $\sum_i w_i = 3$ and $S := \tfrac14 \sum_i b_i = \sum_i \delta_i b_i$. By Proposition~\ref{prop:pd} it suffices that $\Pi(w,v) > 0$ for $v \ne 0$.

Put $t_i = 4 w_i$, so that $\sum_i t_i = 12$ and $b_i = t_i/(t_i+1)$, and let $H = \frac14 \sum_i 1/t_i$, $Q = \frac14 \sum_i t_i^2$, $m = \sum_i b_i v_i / \sum_i b_i$ and $h_i = v_i - m$. Then $\sum_i b_i h_i = 0$ and
\[
  \Pi = T + \frac{X Y}{4 S}, \qquad T = \sum_i b_i h_i^2 > 0, \quad X = \sum_i f_i h_i, \quad Y = \sum_i g_i h_i,
\]
where $f_i = t_i - 3$ and $g_i = b_i - S$. Here $T > 0$, since $h = 0$ would mean that all $v_i$ equal $m$, hence $v = 0$ because $\sum_i v_i = 0$. If $f = 0$, then every $t_i = 3$, so $X = 0$, $b_i = \tfrac34$, $m = 0$, $h = v$ and $\Pi = T > 0$. Otherwise $\sum_i f_i^2/b_i > 0$, and for $r > 0$, $XY \ge -(rX - Y)^2/(4r) \ge -T \sum_i (r f_i - g_i)^2/(4 r b_i)$, and
\[
  \sum_i \frac{f_i^2}{b_i} = 4(Q + 9H - 12), \qquad
  \sum_i \frac{g_i^2}{b_i} = 4S\bigl(S(1+H) - 1\bigr), \qquad
  \sum_i \frac{f_i g_i}{b_i} = 4S(3H - 1).
\]
Choosing $r = 4S(3H+1) / \sum_i (f_i^2/b_i)$, which is positive because $H > 0$, shows that $\Pi > 0$ as soon as
\[
  F := S(3H+1)^2 - (Q + 9H - 12)\bigl(S(1+H) - 1\bigr) > 0 .
\]
The function $F = F(t)$ is symmetric in $t$. Order the coordinates and write $t = (d+c+b+a,\, d+c+b,\, d+c,\, d)$ with $a, b, c \ge 0$ and $d > 0$; here $\sum_i t_i = 12$. To obtain a homogeneous statement, drop this constraint on $(a,b,c,d)$, put $s := \tfrac1{12} \sum_i t_i = \tfrac1{12}(a+2b+3c+4d) > 0$, and define
\[
  N(a,b,c,d) := 16\, s^2 \prod_{i} t_i \prod_{i} (t_i + s) \cdot F(t/s),
\]
where $t/s$ has coordinate sum $12$. Then $N$ is a homogeneous polynomial of degree $10$, and
\[
  N = R + \frac{a^4 c^2 (a^2 - ac - 88c^2)^2}{248832} + \frac{a^4 bc\, (a^2 - 180 c^2)^2}{248832} + \frac{a^5 b^2 c\, (a - 14c)^2}{82944},
\]
where $R$ is a polynomial with $269$ monomials, all of whose coefficients are positive, and the coefficient of $d^{10}$ in $R$ is $4096/243$. Hence $N \ge \tfrac{4096}{243} d^{10} > 0$, and so $F(t/s) > 0$. The identity is verified in Lean (\texttt{lean/AKEqualFour.lean}) and, independently, in exact arithmetic by the ancillary script \texttt{anc/verify\_n4\_equal\_polynomial.py}.
\end{proof}

The condition of Proposition~\ref{prop:pd} is false for five equal tolerances: with $\delta_i = \tfrac15$, $5 w = \bigl(\tfrac1{25}, \tfrac9{10}, \tfrac9{10}, \tfrac9{10}, \tfrac{863}{50}\bigr)$ and $v = \bigl(1, -\tfrac{43}{100}, -\tfrac{43}{100}, -\tfrac{43}{100}, \tfrac{29}{100}\bigr)$ one has $\Pi(w,v) < 0$. By itself this is a limit of the method and no evidence of multiplicity, since the equilibrium condition averages over states. With enough states, however, multiplicity does occur.

\begin{theorem}[Equal risk tolerances do not force uniqueness]\label{thm:equal_multi}
Let $\delta_i = 1/n$ for all $i$, let $\Omega$ be a finite set with all subsets measurable, and suppose that $n \ge 7$ and $|\Omega| \ge 4$, or that $n \ge 5$ and $|\Omega| \ge 5$. Then there are beliefs $(C^*, Q^*) \in \mathcal{B}$ for which the CARA risk-sharing game has a Nash equilibrium with $\det(J_r) < 0$, and therefore at least two Nash equilibria. The same holds for all games in a neighbourhood of this one in the relative topology of $\Theta$ (Corollary~\ref{cor:multiplicity_all}(ii)), including games with slightly unequal risk tolerances.
\end{theorem}

\begin{proof}
Splitting a state (Step~1 of the proof of Theorem~\ref{thm:all_n4}) leaves $J$ unchanged and so covers all larger $m$. It therefore suffices to treat $(n, m) = (5,5), (6,5), (7,4)$ and $m = 4$ with $n \ge 8$.

\emph{The cases $n = 5, 6, 7$.} A witness is a positive table $W$ with $\sum_{i,\omega} W_{i,\omega} = n - 1$; then $q_\omega = \sum_i W_{i,\omega}/(n-1)$ and $C_{i,\omega} = W_{i,\omega}/q_\omega - (1 - 1/n)$ clear the market, and $\E^q[C_i] = 0$ means that every row of $W$ sums to $1 - 1/n$. For example, for $(n, m) = (6, 5)$ one may take
\[
  W = \begin{pmatrix}
  \frac{3}{100} & \frac{1}{1200} & \frac{19}{300} & \frac{443}{600} & \frac{1}{1200} \\[2pt]
  \frac{1}{1200} & \frac{13}{240} & \frac{157}{240} & \frac{13}{240} & \frac{7}{100} \\[2pt]
  \frac{91}{120} & \frac{11}{300} & \frac{1}{1200} & \frac{11}{300} & \frac{1}{1200} \\[2pt]
  \frac{77}{100} & \frac{1}{50} & \frac{1}{1200} & \frac{1}{50} & \frac{9}{400} \\[2pt]
  \frac{3}{100} & \frac{443}{600} & \frac{19}{300} & \frac{1}{1200} & \frac{1}{1200} \\[2pt]
  \frac{19}{200} & \frac{1}{1200} & \frac{11}{200} & \frac{1}{1200} & \frac{409}{600}
  \end{pmatrix},
\]
with $\det(J_r) \approx -0.368$. At $(n, m) = (5,5)$ one may take
\[
  W = \frac{1}{1000}\begin{pmatrix}
  70 & 1 & 1 & 70 & 658 \\
  70 & 658 & 1 & 70 & 1 \\
  619 & 60 & 60 & 1 & 60 \\
  70 & 1 & 658 & 70 & 1 \\
  1 & 60 & 60 & 619 & 60
  \end{pmatrix},
\]
with $\det(J_r) \approx -0.098$. The table at $(7,4)$, with $\det(J_r) \approx -0.000185$, is printed in Appendix~\ref{app:witnesses} (and listed in \texttt{AKEqualAll.lean}). All determinants are computed in exact rational arithmetic.

\emph{The case $n \ge 8$, $m = 4$.} Write $n = 4k + r$ with $k \ge 2$ and $0 \le r \le 3$, and put $d := 1/n$. Take four types of $k$ identical agents, $r$ further agents with $C = 0$, and $q_\omega = \tfrac14$. With $P_\varepsilon := 4(1-d) - \tfrac23 - \varepsilon$, let the slacks $u = C + 1 - d$ of the four types (rows) in the four states be
\[
  \begin{pmatrix}
  \varepsilon & P_\varepsilon & \frac13 & \frac13 \\
  P_\varepsilon & \varepsilon & \frac13 & \frac13 \\
  \frac13 & \frac13 & \varepsilon & P_\varepsilon \\
  \frac13 & \frac13 & P_\varepsilon & \varepsilon
  \end{pmatrix}.
\]
All rows and columns sum to $4(1-d)$, so the market clears and $\E^q[C_i] = 0$, and the allocation is strictly feasible for $\varepsilon > 0$ small enough that $P_\varepsilon > 0$. Since $J_r$ is continuous in $\varepsilon$ down to $\varepsilon = 0$, it suffices that $\det(J_r) < 0$ at $\varepsilon = 0$. There $b = u/(u+d)$ takes, for the four types, the values $0$, $x := P_0/(P_0+d)$ and $y := \tfrac13/(\tfrac13+d)$, and equals $b_0 := 1 - d$ for the other agents; with $T := x + 2y$ the quantity $S = d(kT + r b_0)$ is the same in all states. Moreover
\[
  J_{ij} = \delta_{ij}\,\E^q[b_i] + \frac{1}{4S} \sum_{\omega} \bigl(u_{i,\omega} b_{i,\omega} - b_0\bigr) b_{j,\omega},
\]
and the following vectors form a basis of $\Delta_n$ consisting of eigenvectors of $J$:
\begin{enumerate}[leftmargin=1.8em,label=(\alph*)]
  \item vectors supported on the agents of one type and summing to zero: eigenvalue $T/4$, $4(k-1)$ in all;
  \item constant on each type, zero elsewhere, with type values $(1,-1,0,0)$ or $(0,0,1,-1)$: eigenvalue $T/4 + k P_0 x^2/(4S)$;
  \item constant on each type, zero elsewhere, with type values $(1,1,-1,-1)$: eigenvalue
  \[
    \mu := \frac{T}{4} + \frac{k\,(x - 2y)\,\bigl(P_0 x - \tfrac23 y\bigr)}{4S};
  \]
  \item if $r \ge 1$: vectors supported on the $r$ further agents and summing to zero (eigenvalue $b_0$, $r - 1$ in all), and the vector equal to $4k$ on these agents and $-r$ on all others (eigenvalue $b_0 T/(4S)$).
\end{enumerate}
All eigenvalues other than $\mu$ are positive, so it remains to show $\mu < 0$, that is, $ST < k\,(2y - x)(P_0 x - \tfrac23 y)$. Here $d \le \tfrac18$, so $P_0 \ge \tfrac{17}{6}$, $x \in [\tfrac{68}{71}, 1)$, $y \in [\tfrac{8}{11}, 1)$ and $T < 3$. For $k \ge 3$ we have $S \le (kT + 3)/(4k+3) < \tfrac45$, so $ST < 2.4$, while $k(2y-x)(P_0 x - \tfrac23 y) > 3 \cdot \tfrac{5}{11} \cdot 2.04 > 2.7$. For $k = 2$, that is $n = 8, \dots, 11$, direct evaluation gives $\mu < -0.3$. Hence $\det(J_r) < 0$.

In all cases Lemma~\ref{lem:realizability} turns the witness into a game. The degree argument of Corollary~\ref{cor:multiplicity_all}(i) gives a second equilibrium, and Corollary~\ref{cor:multiplicity_all}(ii) gives the statement about nearby games.
\end{proof}

With Proposition~\ref{prop:three}, in the cases of Theorem~\ref{thm:equal_multi} there is a nonempty open set of beliefs with at least three equilibria; this is machine-checked given the degree theorem, and it is not asserted for the witness beliefs themselves. Uniqueness for equal risk tolerances remains open for $|\Omega| = 3$ with $n \ge 5$ and for $(n, |\Omega|) = (5,4), (6,4)$ (the dummy agents of Theorem~\ref{thm:all_n4} have vanishing tolerance, so that construction does not preserve equality).

\section{\texorpdfstring{Three Agents near $\delta = (0, 0, 1)$: a Sharp Asymptotic Bound}{Three agents near delta = (0,0,1): a sharp asymptotic bound}}\label{sec:corner}

Theorem~\ref{thm:n3_det} already gives $\det(J_r) > 0$ here; this section is kept for the quantitative bound $\liminf \det(J_r) \ge \tfrac12$ near the corner, which that theorem does not give. The bound is proved along sequences for which the pricing probabilities and the scaled slack $y_\omega = w_{2,\omega}/\varepsilon$, $\varepsilon := 1 - \delta_2$, tend to strictly positive limits; it is not a uniform bound on a neighbourhood of $(0,0,1)$ (Remark~\ref{rem:compactness}).

For $n = 3$ and any finite nonempty state space $\Omega$, consider a sequence of equilibria indexed by $\varepsilon \to 0^+$ with risk tolerances
\[
  \delta^{(\varepsilon)} = \bigl(\alpha_\varepsilon \varepsilon,\; \beta_\varepsilon \varepsilon,\; 1 - \varepsilon\bigr),
  \qquad \alpha_\varepsilon > 0,\;\; \beta_\varepsilon > 0,\;\; \alpha_\varepsilon + \beta_\varepsilon = 1,
\]
such that $\alpha_\varepsilon \to \alpha \ge 0$ and $\beta_\varepsilon \to \beta \ge 0$ with $\alpha + \beta = 1$ (allowing both comparable vanishing tolerances $\alpha, \beta > 0$ and nested scales $\varepsilon_0 \ll \varepsilon_1$ via $\alpha = 0, \beta = 1$). Write $q^{(\varepsilon)}_\omega \to q_\omega$ with $q_\omega > 0$ and $\sum_\omega q_\omega = 1$, and write $w^{(\varepsilon)}_{2,\omega} = \varepsilon y^{(\varepsilon)}_\omega$ with $y^{(\varepsilon)}_\omega \to y_\omega > 0$ and $\sum_\omega q_\omega y_\omega = 1$ (since $\E^{q^{(\varepsilon)}}[w^{(\varepsilon)}_2] = \varepsilon$). By market clearing, $w^{(\varepsilon)}_{0,\omega} + w^{(\varepsilon)}_{1,\omega} = 2 - \varepsilon y^{(\varepsilon)}_\omega$, and by zero mean, $\E^{q^{(\varepsilon)}}[w^{(\varepsilon)}_0] = 1 - \alpha_\varepsilon \varepsilon$ and $\E^{q^{(\varepsilon)}}[w^{(\varepsilon)}_1] = 1 - \beta_\varepsilon \varepsilon$. Define
\[
  \tilde{S}^{(\varepsilon)}_\omega := \frac{S^{(\varepsilon)}_\omega}{\varepsilon}
  = \alpha_\varepsilon b^{(\varepsilon)}_{0,\omega} + \beta_\varepsilon b^{(\varepsilon)}_{1,\omega} + \frac{(1 - \varepsilon) b^{(\varepsilon)}_{2,\omega}}{\varepsilon},
  \qquad
  g^{(\varepsilon)}_\omega := \frac{q^{(\varepsilon)}_\omega}{\tilde{S}^{(\varepsilon)}_\omega}.
\]
Because $b^{(\varepsilon)}_{2,\omega} = \frac{\varepsilon y^{(\varepsilon)}_\omega}{1 - \varepsilon + \varepsilon y^{(\varepsilon)}_\omega}$, we have $b^{(\varepsilon)}_{2,\omega}/\varepsilon \to y_\omega > 0$. Along any subsequence for which $w^{(\varepsilon)}_{i,\omega} \to w_{i,\omega} \ge 0$ and $b^{(\varepsilon)}_{i,\omega} \to b_{i,\omega} \in [0, 1]$ ($i \in \{0, 1\}$), we obtain $\tilde{S}^{(\varepsilon)}_\omega \to \tilde{S}_\omega := \alpha b_{0,\omega} + \beta b_{1,\omega} + y_\omega > 0$ and $g^{(\varepsilon)}_\omega \to \gamma_\omega := q_\omega / \tilde{S}_\omega > 0$.

\begin{theorem}[Unified asymptotic corner theorem at $\delta \to (0, 0, 1)$]\label{thm:corner}
Let $\Omega$ be a finite nonempty state space, and consider a sequence $(\delta^{(\varepsilon)}, q^{(\varepsilon)}, w^{(\varepsilon)})$ as above with $\alpha_\varepsilon, \beta_\varepsilon > 0$, $\alpha_\varepsilon + \beta_\varepsilon = 1$, $\alpha_\varepsilon \to \alpha \ge 0$, $\beta_\varepsilon \to \beta \ge 0$, $q^{(\varepsilon)}_\omega \to q_\omega > 0$ ($\sum_\omega q_\omega = 1$), and $w^{(\varepsilon)}_{2,\omega} = \varepsilon y^{(\varepsilon)}_\omega$ with $y^{(\varepsilon)}_\omega \to y_\omega > 0$ ($\sum_\omega q_\omega y_\omega = 1$). Suppose along the sequence that $w^{(\varepsilon)}_{i,\omega} \to w_{i,\omega} \ge 0$ and $b^{(\varepsilon)}_{i,\omega} \to b_{i,\omega} \in [0, 1]$ for all $i \in \{0, 1\}$ and $\omega \in \Omega$.
\begin{enumerate}[leftmargin=1.8em,label=(\roman*)]
  \item \emph{Non-collapse (regular and intermediate) regimes:} Suppose $b_{i,\omega} = 1$ for all $i \in \{0, 1\}$ and $\omega \in \Omega$. Define the scaling factor
  \[
    T_\varepsilon := 1 + \max_{\substack{i \in \{0, 1\} \\ \omega \in \Omega}} \frac{1 - b^{(\varepsilon)}_{i,\omega}}{\varepsilon} \;\ge\; 1,
    \qquad
    \ell^{(\varepsilon)}_{i,\omega} := \frac{1 - b^{(\varepsilon)}_{i,\omega}}{\varepsilon T_\varepsilon} \in [0, 1],
  \]
  and assume along the sequence that $1/T_\varepsilon \to \tau \in [0, 1]$ and $\ell^{(\varepsilon)}_{i,\omega} \to \ell_{i,\omega} \in [0, 1]$ for all $i \in \{0, 1\}$ and $\omega \in \Omega$. Set $h_\omega := (1 + y_\omega)^{-1}$, $\mu := \E^q[h] \in [\frac{1}{2}, 1)$, $W_i := \E^q[h w_i]$, and $L_i := \E^q[h \ell_i]$. Then
  \begin{equation}\label{eq:unified_noncollapse}
    \lim_{\varepsilon \to 0^+} \frac{\det(J_r^{(\varepsilon)})}{T_\varepsilon}
    = \tau\mu(1 - \mu) + W_0 L_0 + W_1 L_1 \;>\; 0.
  \end{equation}
  In particular:
  \begin{itemize}[leftmargin=1.5em]
    \item \emph{Bounded-scale regime ($\tau > 0$):} Since $w_{i,\omega} \ell_{i,\omega} = \alpha_i \tau$ (with $\alpha_0 = \alpha$, $\alpha_1 = \beta$), the Cauchy--Schwarz inequality yields
    \[
      W_i L_i = \E^q[h w_i]\,\E^q[h \ell_i]
      \;\ge\; \bigl(\E^q[h \sqrt{w_i \ell_i}]\bigr)^2
      = \alpha_i \tau \mu^2.
    \]
    Summing over $i \in \{0, 1\}$ and applying~\eqref{eq:unified_noncollapse} gives
    \[
      \lim_{\varepsilon \to 0^+} \det(J_r^{(\varepsilon)}) \;\ge\; \mu \;\ge\; \frac{1}{2}.
    \]
    This bound remains valid under nested risk-tolerance scales, including $\alpha = 0$ or $\beta = 0$ (even when some limiting $w_{i,\omega} = 0$). When all limiting $w_{i,\omega}$ are strictly positive, substituting $\ell_{i,\omega} = \alpha_i \tau / w_{i,\omega}$ gives the more explicit regular-regime decomposition
    \[
      \lim_{\varepsilon \to 0^+} \det(J_r^{(\varepsilon)})
      = \mu + \alpha\bigl(W_0\,\E^q[h/w_0] - \mu^2\bigr) + \beta\bigl(W_1\,\E^q[h/w_1] - \mu^2\bigr) \;\ge\; \mu \;\ge\; \frac{1}{2} > 0,
    \]
    and equivalently
    \begin{align*}
      &\lim_{\varepsilon\to 0^+}\bigl(D(A_r^{(\varepsilon)}, B_r^{(\varepsilon)}) + \det(B_r^{(\varepsilon)})\bigr) \\
      &\quad = (2\mu - 1) + \alpha\bigl(W_0\E^q[h/w_0] - \mu^2\bigr) + \beta\bigl(W_1\E^q[h/w_1] - \mu^2\bigr) \ge 0
    \end{align*}
    (the algebraic rearrangement of this expression and its nonnegativity are formalized as \texttt{regular\_corner\_DB\_eq\_three\_cs} and\\
    \texttt{regular\_corner\_DB\_nonneg} in \texttt{lean/AKN3Corner.lean}; the limit itself is proved here).
    \item \emph{Intermediate regime ($\tau = 0$, i.e., $T_\varepsilon \to +\infty$):} Here $\max_{i,\omega}\ell_{i,\omega} = 1$, $W_0, W_1 > 0$, and
    \[
      \lim_{\varepsilon \to 0^+} \frac{\det(J_r^{(\varepsilon)})}{T_\varepsilon}
      = W_0 L_0 + W_1 L_1 \;>\; 0,
    \]
    so $\det(J_r^{(\varepsilon)}) \to +\infty$ (allowing multiple intermediate states and nested tolerances $\alpha_\varepsilon \to 0$ with no $O(\varepsilon^2)$ rate assumptions).
  \end{itemize}
  \item \emph{Collapse regime:} Suppose at least one state collapses, i.e., $b_{i,\omega} < 1$ for some $i \in \{0, 1\}$ and $\omega \in \Omega$. Set $\gamma_\omega := q_\omega / \tilde{S}_\omega > 0$, $d_j := \sum_\omega \gamma_\omega b_{j,\omega}$, $K_j := \sum_\omega \gamma_\omega (w_{0,\omega} - 1) b_{j,\omega}$, $W_i := \sum_\omega \gamma_\omega w_{i,\omega}$, and $U_i := \sum_\omega \gamma_\omega (1 - b_{i,\omega}) \ge 0$ for $i, j \in \{0, 1\}$. Then
  \begin{equation}\label{eq:collapse}
    \lim_{\varepsilon \to 0^+} \varepsilon \det(J_r^{(\varepsilon)})
    = d_1 K_0 - d_0 K_1
    = U_0 \sum_\omega \gamma_\omega w_{0,\omega} b_{1,\omega}
    + U_1 \sum_\omega \gamma_\omega w_{1,\omega} b_{0,\omega}
    + 2 U_0 U_1 \;>\; 0
  \end{equation}
  (algebraic identity and strict positivity formalized in \texttt{lean/AKN3Corner.lean} as\\
  \texttt{collapse\_corner\_DB\_eq} and \texttt{collapse\_corner\_DB\_pos}).
\end{enumerate}
\end{theorem}

\begin{remark}[Scope and compactness]\label{rem:compactness}
Because $\alpha_\varepsilon, \beta_\varepsilon, b^{(\varepsilon)}_{i,\omega} \in [0, 1]$ and $w^{(\varepsilon)}_{i,\omega} \in [0, 2]$, every sequence with $q^{(\varepsilon)}_\omega \to q_\omega > 0$ and $y^{(\varepsilon)}_\omega \to y_\omega > 0$ admits a subsequence satisfying all limit hypotheses of Theorem~\ref{thm:corner} (either in the non-collapse regime with $T_\varepsilon$ normalized so $1/T_\varepsilon \to \tau \in [0, 1]$ and $\ell^{(\varepsilon)}_{i,\omega} \to \ell_{i,\omega} \in [0, 1]$, or in the collapse regime). Theorem~\ref{thm:n3_det} gives $\det(J_r) > 0$ everywhere; what remains open for the uniform bound $\frac12$ in a full neighborhood of $(0, 0, 1)$ is ruling out boundary sequences in which some $q^{(\varepsilon)}_\omega \to 0$ or $y^{(\varepsilon)}_\omega \to 0$ or $+\infty$.
\end{remark}

\begin{corollary}[Sharp asymptotic determinant bound]\label{cor:sharp_corner_half}
For every sequence $(\delta^{(\varepsilon)}, q^{(\varepsilon)}, w^{(\varepsilon)})$ with $\delta^{(\varepsilon)} = (\alpha_\varepsilon \varepsilon, \beta_\varepsilon \varepsilon, 1 - \varepsilon) \to (0, 0, 1)$, $\alpha_\varepsilon, \beta_\varepsilon > 0$, $\alpha_\varepsilon + \beta_\varepsilon = 1$, $q^{(\varepsilon)}_\omega \to q_\omega > 0$, and $w^{(\varepsilon)}_{2,\omega} = \varepsilon y^{(\varepsilon)}_\omega$ with $y^{(\varepsilon)}_\omega \to y_\omega > 0$, and satisfying, as in the setting above, strict feasibility, market clearing and zero mean,
\[
  \liminf_{\varepsilon \to 0^+} \det(J_r^{(\varepsilon)}) \;\ge\; \frac{1}{2}.
\]
The constant $\frac{1}{2}$ is sharp: taking the autarkic equilibrium $C_{i,\omega} = 0$ (so $w^{(\varepsilon)}_{i,\omega} = 1 - \delta^{(\varepsilon)}_i$ and $y^{(\varepsilon)}_\omega = 1$ in every state) yields $\mu = \frac{1}{2}$ and $\lim_{\varepsilon \to 0^+} \det(J_r^{(\varepsilon)}) = \frac{1}{2}$.
\end{corollary}

\begin{proof}[Proof of Corollary~\ref{cor:sharp_corner_half}]
Pass to a subsequence achieving $\liminf_{\varepsilon \to 0^+} \det(J_r^{(\varepsilon)})$, and apply compactness (Remark~\ref{rem:compactness}) to extract a further subsequence satisfying the hypotheses of Theorem~\ref{thm:corner}. In the bounded-scale regime ($\tau > 0$), the limit is at least $\mu \ge \frac{1}{2}$; in the intermediate ($\tau = 0$) and collapse regimes, $\det(J_r^{(\varepsilon)}) \to +\infty$. For sharpness, when $C_{i,\omega} = 0$ identically, $w_0 = w_1 = 1$, $y = 1$, $h = \frac{1}{2}$, $\mu = \frac{1}{2}$, and both variance terms $W_i \E^q[h/w_i] - \mu^2$ vanish identically, so $\lim_{\varepsilon \to 0^+} \det(J_r^{(\varepsilon)}) = \frac{1}{2}$.
\end{proof}

\begin{proof}[Proof of Theorem~\ref{thm:corner}]
Work in the basis $\{e_0 - e_2, e_1 - e_2\}$, where $(J_r)_{ij} = \delta_{ij}\E^q[b_i] + \E^q[(C_i - \delta_i b_i)(b_j - b_2)/S]$ for $i, j \in \{0, 1\}$. Introduce the unimodular matrices
\[
  L := \begin{pmatrix} 1 & 0 \\ 1 & 1 \end{pmatrix},
  \qquad
  R := \begin{pmatrix} 1 & 0 \\ -1 & 1 \end{pmatrix},
  \qquad \det(L) = \det(R) = 1.
\]
By market clearing $\sum_{i=0}^2 J_{ij} = 0$, the second row of $L J_r$ eliminates the leading $O(\varepsilon^{-1})$ singularity identically at every finite $\varepsilon > 0$:
\[
  (L J_r)_{1j} = (J_r)_{0j} + (J_r)_{1j} = -(J_{2j} - J_{22})
  = \E^q[b_2] - \E^q\!\left[\frac{(C_2 - \delta_2 b_2)(b_j - b_2)}{S}\right].
\]
Using $C_2 = w_2 - \delta_{-2} = \varepsilon(y - 1)$ and the identity $\varepsilon y = (\delta_2 + \varepsilon y) b_2 = \delta_2 b_2 + \varepsilon y b_2$, we have the exact cancellation
\[
  C_2 - \delta_2 b_2 = \varepsilon(y b_2 - 1) = -\varepsilon(1 - y b_2).
\]
Dividing by $S = \varepsilon \tilde{S}^{(\varepsilon)}$ cancels $\varepsilon$ exactly, yielding for every $j \in \{0, 1\}$:
\begin{align}
  (L J_r)_{0j} &= \delta_{0j}\,\E^{q^{(\varepsilon)}}[b^{(\varepsilon)}_0]
    + \frac{1}{\varepsilon}\sum_{\omega \in \Omega} g^{(\varepsilon)}_\omega \bigl(C^{(\varepsilon)}_{0,\omega} - \delta^{(\varepsilon)}_0 b^{(\varepsilon)}_{0,\omega}\bigr)\bigl(b^{(\varepsilon)}_{j,\omega} - b^{(\varepsilon)}_{2,\omega}\bigr), \label{eq:LJr0} \\
  (L J_r)_{1j} &= \E^{q^{(\varepsilon)}}[b^{(\varepsilon)}_2]
    + \sum_{\omega \in \Omega} g^{(\varepsilon)}_\omega \bigl(1 - y^{(\varepsilon)}_\omega b^{(\varepsilon)}_{2,\omega}\bigr)\bigl(b^{(\varepsilon)}_{j,\omega} - b^{(\varepsilon)}_{2,\omega}\bigr). \label{eq:LJr1}
\end{align}
Notice that no asymptotic rate assumption on $\alpha_\varepsilon$ or $b^{(\varepsilon)}_{i,\omega}$ is used in~\eqref{eq:LJr0}--\eqref{eq:LJr1}.

\emph{Part (i): Non-collapse (regular and intermediate) regimes.}
Here $b^{(\varepsilon)}_{0,\omega} \to 1$ and $b^{(\varepsilon)}_{1,\omega} \to 1$ for all $\omega \in \Omega$, so $\tilde{S}_\omega = \alpha + \beta + y_\omega = 1 + y_\omega$ and $\gamma_\omega = q_\omega h_\omega$ with $h_\omega = (1 + y_\omega)^{-1}$. By Cauchy--Schwarz and $\E^q[y] = 1$, $1 = (\E^q[1])^2 \le \E^q[(1+y)^{-1}]\E^q[1+y] = 2\mu$, so $\mu = \E^q[h] \in [\frac{1}{2}, 1)$.

Define the scaled matrix
\[
  M_\varepsilon := \diag\!\left(\frac{1}{T_\varepsilon},\; \frac{1}{\varepsilon T_\varepsilon}\right) L J_r^{(\varepsilon)} R\,\diag\!\bigl(1,\; \varepsilon T_\varepsilon\bigr).
\]
Since $\det(L) = \det(R) = 1$, we have $\det(M_\varepsilon) = \det(J_r^{(\varepsilon)}) / T_\varepsilon$ identically. Note that $(L J_r R)_{i0} = (L J_r)_{i0} - (L J_r)_{i1}$ replaces $b_j - b_2$ in~\eqref{eq:LJr0}--\eqref{eq:LJr1} with $b_0 - b_1 = (1 - b_1) - (1 - b_0)$, while $(L J_r R)_{i1} = (L J_r)_{i1}$. Writing $\zeta_\omega := w_{0,\omega} - 1 = 1 - w_{1,\omega}$ (so $C^{(\varepsilon)}_{0,\omega} - \delta^{(\varepsilon)}_0 b^{(\varepsilon)}_{0,\omega} \to \zeta_\omega$) and $K := \E^q[h \zeta] = W_0 - \mu = \mu - W_1$, and noting that $b^{(\varepsilon)}_{2,\omega} = O(\varepsilon)$ and $\E^{q^{(\varepsilon)}}[b^{(\varepsilon)}_2]/(\varepsilon T_\varepsilon) = \E^{q^{(\varepsilon)}}[b^{(\varepsilon)}_2/\varepsilon]/T_\varepsilon \to \tau \E^q[y] = \tau$, we obtain entrywise as $\varepsilon \to 0^+$:
\begin{align*}
  (M_\varepsilon)_{00} &= \frac{1}{T_\varepsilon}\,\E^{q^{(\varepsilon)}}[b^{(\varepsilon)}_0] - \sum_{\omega \in \Omega} g^{(\varepsilon)}_\omega \bigl(C^{(\varepsilon)}_{0,\omega} - \delta^{(\varepsilon)}_0 b^{(\varepsilon)}_{0,\omega}\bigr)\bigl(\ell^{(\varepsilon)}_{0,\omega} - \ell^{(\varepsilon)}_{1,\omega}\bigr) \;\longrightarrow\; \tau - \E^q[h \zeta (\ell_0 - \ell_1)], \\
  (M_\varepsilon)_{01} &= \sum_{\omega \in \Omega} g^{(\varepsilon)}_\omega \bigl(C^{(\varepsilon)}_{0,\omega} - \delta^{(\varepsilon)}_0 b^{(\varepsilon)}_{0,\omega}\bigr)\bigl(b^{(\varepsilon)}_{1,\omega} - b^{(\varepsilon)}_{2,\omega}\bigr) \;\longrightarrow\; K, \\
  (M_\varepsilon)_{10} &= \sum_{\omega \in \Omega} g^{(\varepsilon)}_\omega \bigl(1 - y^{(\varepsilon)}_\omega b^{(\varepsilon)}_{2,\omega}\bigr)\bigl(\ell^{(\varepsilon)}_{1,\omega} - \ell^{(\varepsilon)}_{0,\omega}\bigr) \;\longrightarrow\; L_1 - L_0, \\
  (M_\varepsilon)_{11} &= \E^{q^{(\varepsilon)}}[b^{(\varepsilon)}_2] + \sum_{\omega \in \Omega} g^{(\varepsilon)}_\omega \bigl(1 - y^{(\varepsilon)}_\omega b^{(\varepsilon)}_{2,\omega}\bigr)\bigl(b^{(\varepsilon)}_{1,\omega} - b^{(\varepsilon)}_{2,\omega}\bigr) \;\longrightarrow\; \mu.
\end{align*}
For each $i \in \{0, 1\}$ and $\omega \in \Omega$, the elasticity identity $1 - b^{(\varepsilon)}_{i,\omega} = \delta^{(\varepsilon)}_i / (w^{(\varepsilon)}_{i,\omega} + \delta^{(\varepsilon)}_i)$ yields
\[
  w^{(\varepsilon)}_{i,\omega} \ell^{(\varepsilon)}_{i,\omega}
  = \frac{\alpha_i^{(\varepsilon)}}{T_\varepsilon} \cdot \frac{w^{(\varepsilon)}_{i,\omega}}{w^{(\varepsilon)}_{i,\omega} + \delta^{(\varepsilon)}_i}
  = \frac{\alpha_i^{(\varepsilon)}}{T_\varepsilon}\, b^{(\varepsilon)}_{i,\omega}
  \;\longrightarrow\; \alpha_i \tau
\]
(with $\alpha_0 = \alpha, \alpha_1 = \beta$). In particular, using $\zeta = w_0 - 1 = 1 - w_1$ and $\alpha + \beta = 1$,
\[
  -\mu\,\E^q[h \zeta (\ell_0 - \ell_1)]
  = -\mu\,\E^q[h(w_0 - 1)\ell_0] + \mu\,\E^q[h(1 - w_1)\ell_1]
  = \mu(L_0 + L_1) - \tau \mu^2.
\]
Combining this with $-K(L_1 - L_0) = (W_0 - \mu) L_0 + (W_1 - \mu) L_1$ yields~\eqref{eq:unified_noncollapse}:
\[
  \lim_{\varepsilon \to 0^+} \frac{\det(J_r^{(\varepsilon)})}{T_\varepsilon}
  = \det\!\begin{pmatrix} \tau - \E^q[h \zeta (\ell_0 - \ell_1)] & K \\ L_1 - L_0 & \mu \end{pmatrix}
  = \tau\mu(1 - \mu) + W_0 L_0 + W_1 L_1.
\]
To check strict positivity, note that $W_i = \E^q[h w_i] > 0$ for both $i \in \{0, 1\}$ because $\E^q[w_i] = 1$, $w_{i,\omega} \ge 0$, and $q_\omega h_\omega > 0$ for all $\omega$. If $\tau > 0$ (bounded-scale regime), the identity $w_{i,\omega}\ell_{i,\omega} = \alpha_i \tau$ implies by Cauchy--Schwarz that $W_i L_i = \E^q[h w_i]\E^q[h \ell_i] \ge (\E^q[h\sqrt{w_i\ell_i}])^2 = \alpha_i \tau \mu^2$, valid even when $\alpha_i = 0$ and some limiting $w_{i,\omega} = 0$. Summing over $i \in \{0, 1\}$ yields $\tau\mu(1 - \mu) + W_0 L_0 + W_1 L_1 \ge \tau\mu$, so dividing by $\tau$ gives $\lim \det(J_r^{(\varepsilon)}) \ge \mu \ge \frac{1}{2}$ (and when all limiting $w_{i,\omega} > 0$, substituting $\ell_{i,\omega} = \alpha_i\tau/w_{i,\omega}$ recovers the explicit regular-regime three-term Cauchy--Schwarz expression matching~\texttt{lean/AKN3Corner.lean} after subtracting $\lim \det(A_r^{(\varepsilon)}) = 1 - \mu$). If $\tau = 0$ (intermediate regime, $T_\varepsilon \to +\infty$), then $\max_{i,\omega}\ell^{(\varepsilon)}_{i,\omega} = (T_\varepsilon - 1)/T_\varepsilon \to 1$, so $\ell_{i^*,\omega^*} = 1$ for some $(i^*, \omega^*)$, hence $L_{i^*} > 0$ and $W_0 L_0 + W_1 L_1 \ge W_{i^*} L_{i^*} > 0$.

\emph{Part (ii): Collapse regime.}
Apply the left scaling $\diag(\varepsilon, 1)$ directly to~\eqref{eq:LJr0}--\eqref{eq:LJr1}. As $\varepsilon \to 0^+$, since $b^{(\varepsilon)}_{2,\omega} \to 0$, $C^{(\varepsilon)}_{0,\omega} - \delta^{(\varepsilon)}_0 b^{(\varepsilon)}_{0,\omega} \to w_{0,\omega} - 1$, and $g^{(\varepsilon)}_\omega \to \gamma_\omega = q_\omega / \tilde{S}_\omega > 0$, we obtain entrywise
\[
  \diag(\varepsilon, 1)\, L J_r^{(\varepsilon)}
  \;\longrightarrow\;
  \begin{pmatrix} K_0 & K_1 \\ d_0 & d_1 \end{pmatrix},
\]
and hence $\lim_{\varepsilon \to 0^+} \varepsilon \det(J_r^{(\varepsilon)}) = d_1 K_0 - d_0 K_1$. Write $G := \sum_\omega \gamma_\omega$, so $d_i = G - U_i$. From $w^{(\varepsilon)}_{0,\omega} + w^{(\varepsilon)}_{1,\omega} = 2 - \varepsilon y^{(\varepsilon)}_\omega$ we get $w_{0,\omega} + w_{1,\omega} = 2$ (hence $W_0 + W_1 = 2G$), and from $w^{(\varepsilon)}_{i,\omega}(1 - b^{(\varepsilon)}_{i,\omega}) = \delta^{(\varepsilon)}_i b^{(\varepsilon)}_{i,\omega} \le \varepsilon$ we get exact complementary slackness $w_{i,\omega}(1 - b_{i,\omega}) = 0$ (hence $w_{i,\omega} b_{i,\omega} = w_{i,\omega}$). Thus $K_0 = W_0 - d_0$ and $-K_1 = W_1 - d_1$, so
\begin{align*}
  d_1 K_0 - d_0 K_1
  &= (G - U_1) W_0 + (G - U_0) W_1 - 2(G - U_0)(G - U_1) \\
  &= U_0(2G - W_1) + U_1(2G - W_0) - 2U_0 U_1
   = U_0 W_0 + U_1 W_1 - 2U_0 U_1.
\end{align*}
Splitting $W_0 = \sum_\omega \gamma_\omega w_{0,\omega} b_{1,\omega} + \sum_\omega \gamma_\omega w_{0,\omega}(1 - b_{1,\omega})$ and using $w_{0,\omega}(1 - b_{1,\omega}) = 2(1 - b_{1,\omega})$ (since $1 - b_{1,\omega} > 0 \implies w_{1,\omega} = 0 \implies w_{0,\omega} = 2$), we obtain $W_0 = \sum_\omega \gamma_\omega w_{0,\omega} b_{1,\omega} + 2U_1$, and symmetrically $W_1 = \sum_\omega \gamma_\omega w_{1,\omega} b_{0,\omega} + 2U_0$. Substituting these yields~\eqref{eq:collapse}:
\[
  d_1 K_0 - d_0 K_1
  = U_0 \sum_\omega \gamma_\omega w_{0,\omega} b_{1,\omega}
  + U_1 \sum_\omega \gamma_\omega w_{1,\omega} b_{0,\omega}
  + 2 U_0 U_1.
\]
Finally, since some state collapses, at least one $U_i > 0$. If say $U_0 > 0$, then either $U_1 > 0$ (so $2U_0 U_1 > 0$) or $U_1 = 0$ (so $b_{1,\omega} = 1$ for all $\omega$, hence $\sum_\omega \gamma_\omega w_{0,\omega} b_{1,\omega} = W_0 > 0$ because $\E^q[w_0] = 1$ implies some $w_{0,\omega} > 0$). The case $U_1 > 0$ is symmetric. Thus $d_1 K_0 - d_0 K_1 > 0$ strictly.
\end{proof}

Theorem~\ref{thm:corner} clarifies the behaviour near $\delta \to (0, 0, 1)$: in the separate decomposition $\det(J_r) = \det(A_r) + D(A_r, B_r) + \det(B_r)$, the three terms can be of very different size, yet left-multiplying by $L$ exposes the exact market-clearing cancellation in row~$2$ and proves positivity across all regular, intermediate, and collapse sequences with positive limiting $q_\omega$ and $y_\omega$.

\section{\texorpdfstring{Equal Risk Tolerances: $n = 3$, $\delta = (\tfrac13, \tfrac13, \tfrac13)$}{Equal risk tolerances: n = 3, delta = (1/3, 1/3, 1/3)}}\label{sec:sym}

Theorem~\ref{thm:n3_general} already covers equal tolerances at $n = 3$. This section gives an elementary proof, with no computer certificates, of the stronger state-by-state positive definiteness of the single-state Jacobian, that is, of the condition of Proposition~\ref{prop:pd} in this case, together with the sharp trace bound $\tr(J_r) \ge \tfrac43$.

For equal risk tolerances $\delta = (\frac13, \frac13, \frac13)$ and any finite nonempty $\Omega$, a strictly stronger pointwise property than $\det(J_r) > 0$ holds. Write $J = \E^q[M(w_\omega)]$, where for any interior state allocation $w = (w_0, w_1, w_2) \in \R_{>0}^3$ with $w_0 + w_1 + w_2 = 2$,
\[
  M_{ij}(w) := \delta_{ij} b_i + \frac{(u_i - 1 - b_i/3) b_j}{S},
  \qquad u_i := w_i + \frac{1}{3},
  \qquad b_i := \frac{w_i}{u_i} \in (0, 1),
  \qquad S := \frac{1}{3}\sum_{k=0}^2 b_k.
\]

\begin{theorem}[Pointwise positive definiteness and global $\det(J_r) > 0$; \texttt{AKN3Sym.lean}]\label{thm:sym}
\leavevmode
\begin{enumerate}[leftmargin=1.8em,label=(\roman*)]
  \item (\texttt{sym\_n3\_pointwise\_quad\_pos}) For every $w \in \R_{>0}^3$ with $\sum_{i=0}^2 w_i = 2$ and every nonzero tangent vector $v \in \R^3$ with $\sum_{i=0}^2 v_i = 0$, we have $v^\top M(w) v > 0$.
  \item (\texttt{sym\_n3\_detJr\_pos}) For every finite nonempty $\Omega$, every $q \in \R_{>0}^\Omega$ with $\sum_\omega q_\omega = 1$, and every interior equilibrium allocation $w : \{0,1,2\} \times \Omega \to \R_{>0}$ with $\sum_i w_{i,\omega} = 2$ and $\E^q[w_i] = \frac{2}{3}$, we have $\det(J_r) > 0$.
  \item (\texttt{sym\_n3\_tr\_B\_nonneg}, \texttt{sym\_n3\_tr\_Jr\_ge\_four\_thirds}) Under the same hypotheses, $\tr(B) = \E^q[2/S - 3] \ge 0$ and $\tr(J_r) \ge \frac{4}{3}$ (with equality in the latter if and only if $u_{i,\omega} = 1$ everywhere).
\end{enumerate}
\end{theorem}

\begin{proof}
(i) Set $t_i := 3w_i > 0$ (so $\sum_i t_i = 6$) and $x_i := t_i + 1 = 3u_i > 1$ (so $\sum_i x_i = 9$, $b_i = t_i/x_i$, and $1/b_i = 1 + 1/t_i$). Define
\[
  T_1(v) := \sum_{0 \le i < j \le 2} b_i b_j (v_i - v_j)^2 > 0,
  \qquad
  X := \sum_{k=0}^2 (x_k - 3) v_k,
  \qquad
  Y := \sum_{k=0}^2 (b_k - S) v_k.
\]
Using $\sum_k v_k = 0$, direct expansion gives the exact identity $3S \cdot v^\top M(w) v = T_1(v) + XY$. For any $a \in \R^3$ with $\sum_k a_k = 0$, Cauchy--Schwarz yields the triangle Laplacian dual inequality (\texttt{laplacian\_dual\_cs})
\[
  \left(\sum_{k=0}^2 a_k v_k\right)^2
  = \left(\sum_{k=0}^2 \frac{a_k}{\sqrt{b_k}} \cdot \sqrt{b_k}\left(v_k - \frac{\sum_j b_j v_j}{3S}\right)\right)^2
  \le \left(\frac{1}{3S}\sum_{k=0}^2 \frac{a_k^2}{b_k}\right) T_1(v).
\]
Thus $\langle f, g \rangle_* := \frac{1}{3S}\sum_{k=0}^2 \frac{(f_k - \bar{f})(g_k - \bar{g})}{b_k}$ is the dual inner product of $T_1$ on $\mathbf{1}^\perp$. Writing $H := \frac{1}{3}\sum_{k=0}^2 \frac{1}{t_k}$ and $Q := \frac{1}{3}\sum_{k=0}^2 t_k^2$, substituting $1/b_k = 1 + 1/t_k$ yields the exact identities
\[
  \|x\|_*^2 = \frac{Q - 6 + 4H}{S},
  \qquad
  \|b\|_*^2 = S(1 + H) - 1,
  \qquad
  \langle x, b \rangle_* = 2H - 1.
\]
By AM--HM on $\sum_k x_k = 9$ and $\sum_k t_k = 6$, we have $S \le \frac{2}{3}$ (so $1/S \ge \frac{3}{2}$) and $H \ge \frac{1}{2}$. Moreover, $t_k > 0$ and $\sum_k t_k = 6$ give $4 \le Q = 12 - \frac{2}{3}(t_0 t_1 + t_1 t_2 + t_2 t_0) < 12$. Hence $4H + Q - 6 \ge 0$, $2 + \langle x, b \rangle_* = 2H + 1 > 0$, and
\begin{align*}
  \bigl(2 + \langle x, b \rangle_*\bigr)^2 - \|x\|_*^2 \|b\|_*^2
  &= \frac{4H + Q - 6}{S} + (6 - Q)(H + 1) + 1 \\
  &\ge \frac{3}{2}(4H + Q - 6) + (6 - Q)(H + 1) + 1 \\
  &= H(12 - Q) + \left(\frac{Q}{2} - 2\right) > 0,
\end{align*}
so $\|x\|_* \|b\|_* < 2 + \langle x, b \rangle_*$. If $\|x\|_* = 0$ or $\|b\|_* = 0$, then $XY = 0$ and $T_1(v) + XY = T_1(v) > 0$. Otherwise, set $s := \sqrt{\|b\|_*/\|x\|_*}$ and $a_k := s(x_k - 3) - s^{-1}(b_k - S)$ (which has $\sum_k a_k = 0$). Then
\[
  XY \ge -\frac{1}{4}(sX - s^{-1}Y)^2 \ge -\frac{1}{4}\bigl(2\|x\|_*\|b\|_* - 2\langle x, b \rangle_*\bigr) T_1(v),
\]
whence $3S \cdot v^\top M(w) v \ge \frac{1}{2}(2 + \langle x, b \rangle_* - \|x\|_*\|b\|_*) T_1(v) > 0$.

(ii) Averaging over $q_\omega > 0$ yields $v^\top J v = \sum_\omega q_\omega (v^\top M(w_\omega) v) > 0$ for every nonzero $v \in \mathbf{1}^\perp$. Writing $v = (z_0, z_1, -z_0 - z_1)$ gives $v^\top J v = z^\top (G J_r) z$ with $G = \begin{pmatrix} 2 & 1 \\ 1 & 2 \end{pmatrix}$ ($\det G = 3$). Every real $2 \times 2$ matrix $K$ with positive definite symmetric part satisfies $\det(K) = \det(\sym(K)) + \bigl(\frac{K_{01}-K_{10}}{2}\bigr)^2 > 0$ (\texttt{det2\_pos\_of\_quad\_pos}), so $3\det(J_r) = \det(G J_r) > 0$ and hence $\det(J_r) > 0$.

(iii) Since $\sum_i C_i b_i = 2 - 3S$ and $S \le \frac{2}{3}$, $\tr(B) = \E^q[2/S - 3] \ge 0$. For the trace bound, let $e_1 = \sum_i (1 - b_i) \ge 1$ (AM--HM) and $e_2 = \sum_{i<j}(1-b_i)(1-b_j) = (3u_0 u_1 u_2)^{-1} \ge \frac{1}{3}$ (AM--GM); then $9S^2 - 13S + 6 - \sum_i b_i^2 = \frac{1}{3}(e_1 - 1) + 2(e_2 - \frac{1}{3}) \ge 0$, which yields the pointwise bound $\tr(M_r(w)) \ge \frac{4}{3}$ and hence $\tr(J_r) \ge \frac{4}{3}$. Indeed $\tr(M_r(w))-\frac43=(9S^2-13S+6-\sum_i b_i^2)/(3S)$. Equality in $\tr(J_r)$ forces equality in every state, hence $e_2=\frac13$ and, by AM--GM, $u_0=u_1=u_2=1$; the converse is immediate. (Lean states the two inequalities; the identity for $\tr(B)$ and the equality case are proved here only.)
\end{proof}

\begin{remark}[Stronger numerical observations for symmetric $n = 3$]
Across $80{,}000$ random samples ($m \in \{3, 4, 5\}$), boundary corners, and multi-start L-BFGS-B runs in \texttt{check\_n3\_sym.py}, no violation was observed for $D(A_r, B_r) \ge 0$, $D(A_r, B_r) + \det(B_r) \ge 0$, or $\det(J_r) \ge \frac{4}{9}$ (even though $\det(B_r)$ and individual entries $B_{ii}$ can be negative, down to about $-0.01867$ and $-0.01298$ in these runs, respectively). Theorem~\ref{thm:sym} establishes $\det(J_r) > 0$ unconditionally without needing $D(A_r, B_r) \ge 0$.
\end{remark}

\section{Two-State Uniqueness and Open Problems}\label{sec:open}

We first prove that multiplicity can never occur with only two states, for any number of agents $n \ge 2$. Together with Theorem~\ref{thm:disproof} and Theorem~\ref{thm:all_n4}, this establishes $|\Omega| = 3$ as the exact minimum state-space size required for non-uniqueness for every $n \ge 4$.

\begin{theorem}[Uniqueness for all $n \ge 2$ when $|\Omega| = 2$]\label{thm:two_state_all_n}
Let $n \ge 2$ and $|\Omega| = 2$, say $\Omega = \{0, 1\}$. For every vector of risk tolerances $\delta \in \R_{>0}^n$, every Arrow--Debreu benchmark allocation $C^*$ with $\sum_{i \in I} C^*_{i,\omega} = 0$, and every strictly positive pricing measure $Q^*$ on $\Omega$, the CARA risk-sharing game $(\delta, C^*, Q^*)$ admits a unique Nash equilibrium $z \in \Delta_I$.
\end{theorem}

\begin{proof}
Existence of at least one Nash equilibrium follows directly from Theorem~\ref{thm:degree}, since $\deg(F, B_R^\delta, 0) = +1 \neq 0$. It remains to prove uniqueness.

Let $(z, C, q)$ be any Nash equilibrium of $(\delta, C^*, Q^*)$. Set $a_i := \delta_{-i} > 0$, $p := q_0 \in (0, 1)$ (so $q_1 = 1 - p$), and $x_i := C_{i,0} - C_{i,1} \in \R$ for each $i \in I$. The zero-mean condition $p C_{i,0} + (1 - p) C_{i,1} = 0$ uniquely expresses the allocation in terms of $(x_i, p)$:
\[
  C_{i,0} = (1 - p) x_i, \qquad C_{i,1} = -p x_i.
\]
Strict interior feasibility $C_{i,\omega} > -a_i$ for $\omega \in \{0, 1\}$ is equivalent to
\[
  x_i \in I_i(p) := \left(-\frac{a_i}{1 - p},\; \frac{a_i}{p}\right).
\]
From the valuation measure~\eqref{eq:prop36}, we have $\frac{p}{1 - p} = \frac{Q^*_0}{Q^*_1} e^{-(M_0(C) - M_1(C))}$, so
\[
  M_0(C) - M_1(C) = \log\!\left(\frac{Q^*_0}{Q^*_1}\right) - \log\!\left(\frac{p}{1 - p}\right).
\]
Subtracting the first-order condition~\eqref{eq:prop35} at state~$1$ from state~$0$, dividing by $\delta_i$, and substituting the expressions for $C_{i,\omega}$ and $M_0(C) - M_1(C)$ yields $H_i(x_i, p) = 0$, where
\[
  H_i(x, p) := \frac{x}{\delta_i}
    + \log\!\left(\frac{a_i + (1 - p)x}{a_i - p x}\right)
    + \log\!\left(\frac{p}{1 - p}\right)
    - K_i,
  \qquad
  K_i := \frac{C^*_{i,0} - C^*_{i,1}}{\delta_i} + \log\!\left(\frac{Q^*_0}{Q^*_1}\right).
\]
For every fixed $p \in (0, 1)$, the function $x \mapsto H_i(x, p)$ is $C^\infty$ on $I_i(p)$ with
\[
  \partial_x H_i(x, p)
  = \frac{1}{\delta_i} + \frac{1 - p}{a_i + (1 - p)x} + \frac{p}{a_i - p x} > 0,
\]
and endpoint limits $\lim_{x \to (-a_i/(1-p))^+} H_i(x, p) = -\infty$ and $\lim_{x \to (a_i/p)^-} H_i(x, p) = +\infty$. By the intermediate value theorem and strict monotonicity, for each $p \in (0, 1)$ there exists a unique root $x_i(p) \in I_i(p)$ of $H_i(x, p) = 0$, and the implicit function theorem implies that $p \mapsto x_i(p)$ is $C^\infty$ on $(0, 1)$.

Differentiating $H_i(x, p)$ with respect to $p$ yields
\[
  \partial_p H_i(x, p)
  = \frac{-x}{a_i + (1 - p)x} + \frac{x}{a_i - p x} + \frac{1}{p} + \frac{1}{1 - p}
  = \frac{x^2}{(a_i + (1 - p)x)(a_i - p x)} + \frac{1}{p(1 - p)} > 0
\]
for every $x \in I_i(p)$ and $p \in (0, 1)$. By the implicit function theorem,
\[
  x_i'(p) = -\frac{\partial_p H_i(x_i(p), p)}{\partial_x H_i(x_i(p), p)} < 0.
\]
Market clearing $\sum_{i \in I} C_{i,\omega} = 0$ for $\omega \in \{0, 1\}$ is equivalent to $S(p) := \sum_{i \in I} x_i(p) = 0$. Since $S'(p) = \sum_{i \in I} x_i'(p) < 0$ on $(0, 1)$, the equation $S(p) = 0$ has at most one solution $p \in (0, 1)$.

Finally, $p$ uniquely determines $x_i = x_i(p)$ and hence $C_{i,0} = (1 - p) x_i$ and $C_{i,1} = -p x_i$; in turn,~\eqref{eq:prop35} at state~$0$ uniquely determines
\[
  z_i = C_{i,0} + \delta_i \log\!\left(1 + \frac{C_{i,0}}{a_i}\right) - C^*_{i,0} - \delta_i M_0(C)
\]
for every $i \in I$. Thus the Nash equilibrium is unique.
\end{proof}

\begin{corollary}[Sharp state-space threshold]\label{cor:sharp_threshold}
For every $n \ge 4$, the minimum number of states for which a CARA risk-sharing game with multiple Nash equilibria exists is exactly three.
\end{corollary}

\begin{proof}
Theorem~\ref{thm:two_state_all_n} shows that every CARA risk-sharing game with $|\Omega| \le 2$ admits a unique Nash equilibrium (for $|\Omega| = 1$, $C = 0$ identically), while Corollary~\ref{cor:multiplicity_all} (from Theorems~\ref{thm:all_n4} and~\ref{thm:degree}) constructs games with multiple Nash equilibria at $|\Omega| = 3$ for every $n \ge 4$.
\end{proof}

\noindent Note that in the special case $n = 3$, $|\Omega| = 2$, the Lean artifact \texttt{lean/AKN3DB.lean} separately proves the stronger Jacobian bound $\det(J_r) \ge \det(A_r) > 0$ (since $\det(B_r) = 0$ identically and $D(A_r, B_r) \ge 0$ as a sum of nonnegative squares). Theorem~\ref{thm:two_state_all_n} proves uniqueness directly for all $n \ge 2$ without needing a Jacobian sign calculation.

\begin{proof}[Proof of Theorem~\ref{thm:classification}]
Existence is given by Theorem~\ref{thm:degree}. The conditions are homogeneous in $(\delta, C^*, C, z)$, so we may take $\delta_{\mathrm{tot}} = 1$. For~(i): if $m = 1$, then $\E^q[C_i] = 0$ forces $C = 0$, which determines $z$; $m = 2$ is Theorem~\ref{thm:two_state_all_n}; $n = 3$ is Theorem~\ref{thm:n3_unique}. Let $n = 2$. With $w_i := C_i + \delta_{-i}$ we have $w_0 + w_1 = 1$, and a direct computation from~\eqref{eq:jacobian} with reference agent $1$ gives
\[
  \det(J_r) = J_{00} - J_{01} = \E^q\!\left[\frac{\delta_0 \delta_1}{S\,(w_0 + \delta_0)(w_1 + \delta_1)}\right] > 0
\]
at every equilibrium, so Theorem~\ref{thm:degree} gives uniqueness. For~(ii): Theorem~\ref{thm:all_n4} and Lemma~\ref{lem:realizability} give risk tolerances and beliefs in $\mathcal{B}$ with an equilibrium at which $\det(J_r) < 0$, and Proposition~\ref{prop:three} gives the open set.
\end{proof}

Together with Corollary~\ref{cor:dichotomy}, our results leave the following questions on CARA risk-sharing games~\cite{AnthropelosKardaras2017} open:

\begin{enumerate}[leftmargin=1.8em]
  \item \textbf{Equal risk tolerances.} Whether $\delta = (1/n, \dots, 1/n)$ forces uniqueness remains open for $|\Omega| = 3$ with $n \ge 5$ and for $(n, |\Omega|) = (5,4), (6,4)$. For $n \ge 7$ with four or more states, and for $n \ge 5$ with five or more, it does not (Theorem~\ref{thm:equal_multi}).
  \item \textbf{Sharp critical threshold for $\delta_{\max}$.} For $(n, m) = (4, 3)$, determining the exact infimum of $\delta_{\max}$ over all equilibria with $\det(J_r) < 0$ (or with multiple equilibria) remains open; we know an exact example with $\delta_{\max} \le 0.5045688$ (Proposition~\ref{prop:low}).
\end{enumerate}

\section*{Declarations}

\paragraph{Funding.}
Sebastian Sonntag receives salary solely from Tampere University. The direct costs of this research, such as AI token and compute expenses, are funded approximately half by Tampere University and half personally by Sebastian Sonntag. The research has received no external funding.

\paragraph{Competing interests.}
Sebastian Sonntag declares no competing financial or non-financial interests related to this work.

\begin{sloppypar}
\paragraph{Data and code availability.}
The files are of two kinds. \emph{Archived} in the public repository \url{https://github.com/sebthedoc/risk-sharing-nonuniqueness} and on Zenodo, DOI \href{https://doi.org/\ReleaseDOI}{\texttt{\ReleaseDOI}} (release \texttt{v1.4.0},~\cite{SonntagArtifacts}; Lean toolchain \texttt{leanprover/lean4:v4.36.0}): the Lean files of Table~\ref{tab:correspondence} and the scripts \texttt{verify\_n3\_\allowbreak determinant.py}, \texttt{verify\_ak\_\allowbreak brackets.py}, \texttt{hunt\_ak\_n4.py}, \texttt{check\_n3\_sym.py}, \texttt{check\_corner.py} and \texttt{probe\_db.py} in its folder \texttt{scripts}. Every file listed in Table~\ref{tab:correspondence} compiles against Mathlib with exit code~0, zero errors, and no \texttt{sorry}, \texttt{admit}, or custom axioms. \emph{Supplied with this paper only}, as ancillary files that are not part of that release: \texttt{anc/\allowbreak verify\_n4\_\allowbreak equal\_\allowbreak polynomial.py} (the polynomial identity of Theorem~\ref{thm:equal_four}), \texttt{anc/\allowbreak compare\_\allowbreak witnesses.py} (Table~\ref{tab:witnesses}), \texttt{anc/\allowbreak tables\_\allowbreak welfare\_\allowbreak det.py} (Tables~\ref{tab:welfare} and~\ref{tab:det_poly}) and \texttt{anc/\allowbreak check\_printed\_\allowbreak witnesses.py} (Appendix~\ref{app:witnesses}); a copy of \texttt{verify\_n3\_\allowbreak determinant.py} is attached as well. Numerical values obtained by sampling, optimisation or high-precision evaluation are illustrations; no proof depends on them.
\end{sloppypar}

\paragraph{Use of AI tools and formal verification.}
The author conceived the research program, defined the verification standards, and reviewed and approved the final manuscript. During the research and preparation of this work, AI-assisted agents were used for proof and counterexample search, numerical computation, Lean~4 formalization, automated statement checking, and drafting the \LaTeX{} manuscript. All formalized algebraic, analytic, and rational-enclosure claims detailed in Table~\ref{tab:correspondence} are machine-checked by the Lean~4 kernel using standard axioms only, and the certificates of Section~\ref{sec:three} are additionally checked by a separate exact-arithmetic script (the two smooth Brouwer degree theorems cited in Section~\ref{sec:degree} are not formalized, and the Lean statement for Proposition~\ref{prop:three} takes the resulting degree statement as a hypothesis), and the author takes full responsibility for the accuracy and integrity of the published work.

\clearpage
\appendix
\section{Correspondence with the Lean artifacts}\label{app:lean}

\begin{table}[H]
\centering
\caption{Correspondence between mathematical results in this paper and verified Lean~4.36.0 artifacts in the public companion repository \url{https://github.com/sebthedoc/risk-sharing-nonuniqueness} (release \texttt{v1.4.0}, Zenodo DOI \href{https://doi.org/\ReleaseDOI}{\texttt{\ReleaseDOI}})~\cite{SonntagArtifacts}.}
\label{tab:correspondence}
\fontsize{7}{7.7}\selectfont
\begin{tabular}{@{}>{\raggedright\arraybackslash}p{0.27\textwidth}>{\raggedright\arraybackslash}p{0.34\textwidth}>{\raggedright\arraybackslash}p{0.33\textwidth}@{}}
\toprule
Mathematical result & Lean theorem (file) & Verification scope \\
\midrule
Theorem~\ref{thm:disproof}: three distinct equilibria at $(n,m)=(4,3)$ & \texttt{ak\_4agent\_3state\_\allowbreak nonuniqueness}, \texttt{exists\_nashEq\_z2}, \texttt{exists\_nashEq\_z3} (\texttt{lean/AKDisproofFull.lean}) & Distinctness and the signs of $z_0$, end to end: exact rational witness, $\Z_2$ reduction, elementary logarithm enclosures, IVT sign changes, and strict separation. \\[1pt]
Theorem~\ref{thm:all_n4}: negative-Jacobian witness for all $n \ge 4$, $m \ge 3$ & \texttt{ak\_all\_n4\_m3\_\allowbreak counterexample} (\texttt{lean/AKAllN4.lean}) & Items (i)--(iii) as stated, with $J$ given by formula: rational base $\det(J_r)<0$, state splitting, vanishing-$\varepsilon$ agent extension, and normalization. No Nash-equilibrium statement. \\[1pt]
Proposition~\ref{prop:low}: witness with bounded maximum tolerance, $(n,m)=(4,3)$ & \texttt{low\_max\_\allowbreak tolerance\_\allowbreak negative\_det} (\texttt{lean/\allowbreak AKEqualMulti.lean}) & Exact witness, tolerance bound, $\det(J_r)<0$ and conditions \textup{(N1)--(N3)}; the second equilibrium uses the cited degree theorem. \\[1pt]
Remark~\ref{rem:unweighted}, Lemma~\ref{lem:coercivity}: $\delta$-weighted coercivity, separation, properness & \texttt{unweighted\_inner\_prod\_\allowbreak neg\_counterexample}, \texttt{weighted\_coercivity\_\allowbreak linear}, \texttt{boundary\_separation\_\allowbreak bound}, \texttt{potential\_linear\_growth} (\texttt{lean/AKN3Degree.lean}) & Core inequalities and the arithmetic of the $n=3$ example on its limiting vectors; the norm bound, existence of $R$, the limit, compactness and smoothness are prose. \\[1pt]
Theorem~\ref{thm:degree}: Brouwer degree~$+1$ reduction & \texttt{homotopy\_innerDelta\_pos}, \texttt{homotopy\_ne\_zero}, \texttt{existsUnique\_of\_index\_\allowbreak sum\_one} (\texttt{lean/AKN3Degree.lean}) & Homotopy non-vanishing and finite index-count step formalized; two smooth Brouwer degree theorems cited from~\cite{Milnor1965,GuilleminPollack1974}. \\[1pt]
Theorems~\ref{thm:n3_unique} and~\ref{thm:n3_det}: $n=3$, finite $\Omega$ & \texttt{akn3\_nash\_\allowbreak existsUnique}, \texttt{akn3\_detJr\_pos} (\texttt{lean/AKN3Uniqueness.lean}) & Existence and uniqueness of $(z, C)$ solving the conditions of Definition~\ref{def:nash}, including the derivative and the continuation step; the equivalence with Nash equilibrium~\cite[Theorem~4.2]{AnthropelosKardaras2017} is cited. The Lean positivity certificates differ in part from those printed in Section~\ref{sec:three}. \\[1pt]
Theorem~\ref{thm:n3_general}: $n=3$, general probability space & \texttt{akn3\_nash\_\allowbreak existsUnique\_\allowbreak general}, \texttt{paper\_existsUnique} (\texttt{lean/\allowbreak AKN3UniquenessGeneral.lean}) & Existence and uniqueness of $(Q, z, C)$ satisfying \textup{(N1)--(N3)} with $(C_i) \in \mathcal{C}_Q$; the equivalence with the best-response definition~\cite[Theorem~4.2]{AnthropelosKardaras2017} is cited, not formalised. \\[1pt]
Proposition~\ref{prop:pd}, Theorem~\ref{thm:equal_four}: equal tolerances at $n=4$ & \texttt{nash\_\allowbreak existsUnique}, \texttt{akn4\_equal\_\allowbreak existsUnique}, \texttt{paper\_form}, \texttt{not\_pd\_five} (\texttt{lean/\allowbreak AKEqualFour.lean}) & Existence and uniqueness of solutions of \textup{(N1)--(N3)} on any probability space, under the condition and for $n=4$ equal tolerances, and failure of the condition at $n=5$; the equivalence with the best-response definition is cited. \\[1pt]
Proposition~\ref{prop:three}, last assertion, conditional on the degree theorem: at least three equilibria on a nonempty open set of beliefs & \texttt{three\_equilibria\_of\_\allowbreak negative\_witness}, \texttt{three\_equilibria\_\allowbreak equal\_tolerances}, \texttt{three\_equilibria\_\allowbreak all\_n4\_m3} (\texttt{lean/\allowbreak AKThreeEquilibria.lean}) & The whole argument (Sard, inverse function theorem, persistence), \emph{given} the degree theorem as a hypothesis, which is not formalised; equilibrium means \textup{(N1)--(N3)}, whose equivalence with Nash equilibrium is cited. \\[1pt]
Theorem~\ref{thm:equal_multi}: equal tolerances, $n\ge5$ & \texttt{equal\_tolerance\_\allowbreak negative\_det\_all} (\texttt{lean/\allowbreak AKEqualAll.lean}) & Exact witnesses and the four-state family, state splitting, $\det(J_r)<0$ and conditions \textup{(N1)--(N3)} for all stated $(n,m)$; the second equilibrium uses the cited degree theorem. \\[1pt]
Theorem~\ref{thm:corner}: corner limit positivity at $n=3$, $\delta \to (0,0,1)$ & \texttt{regular\_corner\_DB\_eq\_\allowbreak three\_cs}, \texttt{regular\_corner\_DB\_\allowbreak nonneg}, \texttt{collapse\_corner\_DB\_eq}, \texttt{collapse\_corner\_DB\_pos} (\texttt{lean/AKN3Corner.lean}) & Unified $L J_r R$ scaling proof (regular, intermediate, and collapse regimes) is prose-verified; \texttt{lean/AKN3Corner.lean} formalizes the exact algebraic corner limit identities and positivity inequalities. \\[1pt]
Theorem~\ref{thm:sym}: pointwise PD and $\det(J_r)>0$ at $\delta=(\frac13,\frac13,\frac13)$ & \texttt{sym\_n3\_pointwise\_\allowbreak quad\_pos}, \texttt{sym\_n3\_detJr\_pos}, \texttt{sym\_n3\_tr\_Jr\_ge\_\allowbreak four\_thirds} (\texttt{lean/AKN3Sym.lean}) & Full proof of the two positivity statements for all finite nonempty $\Omega$. \\[1pt]
$n=3$, $|\Omega|=2$ exclusion (Section~\ref{sec:open}) & \texttt{two\_state\_detB\_eq\_zero}, \texttt{two\_state\_DB\_nonneg}, \texttt{two\_state\_detJr\_ge\_detA} (\texttt{lean/AKN3DB.lean}) & Full algebraic proof of $\det(B_r)=0$, $D(A_r,B_r)\ge 0$, and $\det(J_r)\ge\det(A_r)>0$ at $n=3$, $|\Omega|=2$. \\[1pt]
Theorem~\ref{thm:two_state_all_n}: uniqueness for all $n \ge 2$, $|\Omega| = 2$ & Self-contained analytic proof (prose only) & Proved directly via monotonicity and IFT in Section~\ref{sec:open}; not formalized in Lean (for $n=3$, \texttt{lean/AKN3DB.lean} formalizes only the inequality $\det(J_r)\ge\det(A_r)>0$). \\
\bottomrule
\end{tabular}
\end{table}

\section{Two witnesses as integer tables}\label{app:witnesses}

Both tables are those of the Lean files, rewritten with integer numerators; rows are agents, columns states, and $q_\omega = \sum_i W_{i,\omega}/(n-1)$, $C_{i,\omega} = W_{i,\omega}/q_\omega - (1 - \delta_i)$. The script \texttt{anc/\allowbreak check\_printed\_\allowbreak witnesses.py} verifies in exact arithmetic, from these integers, that the allocation is strictly feasible, clears the market and has zero means, and that $\det(J_r) < 0$.

\paragraph{The case $(n, m) = (7, 4)$ of Theorem~\ref{thm:equal_multi}.} Here $\delta_i = \tfrac17$ and
\[
  W = \frac{1}{35000}\begin{pmatrix}
  3042 & 3 & 1362 & 25593 \\
  3951 & 23127 & 2919 & 3 \\
  24951 & 1452 & 3 & 3594 \\
  3 & 2382 & 23022 & 4593 \\
  3045 & 3 & 1359 & 25593 \\
  3042 & 3 & 1362 & 25593 \\
  25710 & 4284 & 3 & 3
  \end{pmatrix}.
\]

\paragraph{The witness of Proposition~\ref{prop:low}.} Here $(n, m) = (4, 3)$, the risk tolerances are
\begin{gather*}
  \delta_0 = \tfrac{1}{100000000000000}, \quad
  \delta_1 = \tfrac{1}{100000000000000}, \\
  \delta_2 = \tfrac{318566542}{643008579}, \quad
  \delta_3 = \tfrac{16222101849999356991421}{32150428950000000000000}.
\end{gather*}and $W_{i,\omega} = N_{i,\omega}/D_i$ with

\begingroup\footnotesize
\noindent\begin{tabular}{@{}ll@{}}
\toprule
$D_0$ & 28147497671065600000000000000 \\
$N_{0,0}$ & 54949605078573052978515625 \\
$N_{0,1}$ & 98174514686145581054687500 \\
$N_{0,2}$ & 27994373551300599890990086219 \\
\midrule
$D_1$ & 438835581504041179074071311155200000000000000 \\
$N_{1,0}$ & 345562615627366987469415 \\
$N_{1,1}$ & 438835573095685165479772718789562457430952099 \\
$N_{1,2}$ & 8408351625238137989338219434868466934 \\
\midrule
$D_2$ & 6073044323334476822185632595968 \\
$N_{2,0}$ & 3055031984824202980303072679317 \\
$N_{2,1}$ & 1681332099298380362375787 \\
$N_{2,2}$ & 9234736169204318514226022400 \\
\midrule
$D_3$ & 37066920918789531385410355200000000000000 \\
$N_{3,0}$ & 18364084009423116157094299146175803910229 \\
$N_{3,1}$ & 14346634368416050285989715576171875 \\
$N_{3,2}$ & 12489945272298647640254736328125000 \\
\bottomrule
\end{tabular}
\par\endgroup

{\small
\bibliographystyle{plain}
\bibliography{refs}
}

\end{document}